\documentclass[11pt,letterpaper]{article}

\usepackage[margin=0.9in,top=0.78in,bottom=0.82in]{geometry}
\usepackage[T1]{fontenc}
\usepackage{amsmath,amssymb,amsthm}
\usepackage{mathpazo}
\usepackage{microtype,xcolor}
\usepackage{tikz}
\usetikzlibrary{arrows.meta,positioning,calc,fit}
\definecolor{paperlink}{RGB}{0,0,139}
\definecolor{phaseblue}{RGB}{38,77,113}
\definecolor{phaseorange}{RGB}{164,88,29}
\usepackage[numbers,sort&compress]{natbib}

\usepackage[colorlinks=true,linkcolor=paperlink,citecolor=paperlink,urlcolor=paperlink]{hyperref}
\usepackage{bookmark}
\definecolor{paperref}{RGB}{190,0,0}
\definecolor{papercite}{RGB}{35,105,200}
\hypersetup{
  linkcolor=paperref,
  citecolor=papercite,
  urlcolor=paperlink
}
\makeatletter
\let\paper@maketag@@@\maketag@@@
\renewcommand{\maketag@@@}[1]{\paper@maketag@@@{\textcolor{paperref}{#1}}}
\DeclareRobustCommand{\namedref}[2]{\hyperref[#2]{#1~\ref*{#2}}}
\DeclareRobustCommand{\namedeqref}[2]{\hyperref[#2]{#1~\textup{\tagform@{\ref*{#2}}}}}
\makeatother

\tikzset{
 channel box/.style={draw=black!65,fill=black!2,rounded corners=2pt,
  minimum height=10mm,minimum width=24mm,align=center,inner sep=4pt},
 quantum wire/.style={-{Latex[length=2mm]},draw=black!80,line width=.6pt},
 graph edge/.style={draw=black!55,line width=.65pt},
 left vertex/.style={circle,draw=phaseblue,fill=phaseblue!10,
  minimum size=6mm,inner sep=0pt,font=\small},
 right vertex/.style={circle,draw=phaseorange,fill=phaseorange!10,
  minimum size=6mm,inner sep=0pt,font=\small}
}
\makeatletter
\renewcommand\paragraph{\@startsection{paragraph}{4}{\z@}{1.3ex plus .3ex minus .2ex}{-.7em}{\normalfont\normalsize\itshape}}
\makeatother
\makeatletter
\renewcommand{\l@section}{\@dottedtocline{1}{0em}{2.9em}}
\renewcommand{\l@subsection}{\@dottedtocline{2}{2.9em}{3.5em}}
\makeatother
\hypersetup{pdftitle={Optimal signaling and the regularization of classical capacity},pdfauthor={Siddhartha Das},pdfsubject={Holevo information, optimal alphabets, entanglement cost, and classical capacity; 17 December 2026}}
\newtheorem{theorem}{Theorem}
\newtheorem{lemma}[theorem]{Lemma}
\newtheorem{proposition}[theorem]{Proposition}
\newtheorem{corollary}[theorem]{Corollary}
\newtheorem{fact}[theorem]{Fact}
\theoremstyle{remark}
\newtheorem{remark}[theorem]{Remark}
\DeclareMathOperator{\Tr}{Tr}
\DeclareMathOperator{\supp}{supp}
\DeclareMathOperator{\Herm}{Herm}
\DeclareMathOperator{\id}{id}

\newcommand{\EF}{E_{\mathrm F}}
\newcommand{\EC}{E_{\mathrm C}}
\newcommand{\ket}[1]{\lvert#1\rangle}
\newcommand{\bra}[1]{\langle#1\rvert}
\allowdisplaybreaks[2]
\title{Classical capacity of quantum channels: Optimal signals and regularization}
\author{Siddhartha Das\thanks{
\href{mailto:das.seed@iiit.ac.in}{das.seed@iiit.ac.in}}\\[3pt]
\small q4i, Centre for Quantum Science and Technology,\\[-2pt]
\small Center for Security, Theory and Algorithmic Research,\\[-2pt]
\small International Institute of Information Technology Hyderabad,\\[-2pt]
\small Gachibowli 500032, Telangana, India}
\date{}
\makeatletter
\renewcommand{\maketitle}{\begingroup
  \renewcommand{\thefootnote}{\fnsymbol{footnote}}\centering
  {\fontsize{14}{16}\selectfont\bfseries\@title\par}
  \vskip 8pt
  {\normalsize\@author\par}
  \vskip 8pt
  \@thanks
  \endgroup
  \setcounter{footnote}{0}}
\renewenvironment{abstract}{\begin{list}{}{\setlength{\leftmargin}{.045\textwidth}\setlength{\rightmargin}{.045\textwidth}\setlength{\topsep}{3pt}\setlength{\partopsep}{0pt}}\item\relax\small\noindent
}{\end{list}\vspace{4pt}}
\renewcommand{\fnum@figure}{FIG.\ \thefigure.}
\renewcommand{\fnum@table}{TABLE\ \thetable.}
\long\def\@makecaption#1#2{\vskip\abovecaptionskip
  \sbox\@tempboxa{\small #1\ #2}\ifdim\wd\@tempboxa>\hsize
    {\small #1\ #2\par}\else
    \global\@minipagefalse
    \hb@xt@\hsize{\hfil\box\@tempboxa\hfil}\fi
  \vskip\belowcaptionskip
}
\makeatother

\newcommand{\mainheading}[1]{\paragraph*{#1.---}\addcontentsline{toc}{section}{#1}\ignorespaces
}

\begin{document}
\maketitle
\begin{abstract}
The classical capacity of a quantum channel may exceed its one-use
Holevo information because the sender can entangle inputs across
channel uses. We study what the states in a one-use optimal ensemble
can reveal about this increase. If the average input is full rank, we
bound the increase using the difference between entanglement of
formation and entanglement cost of its Stinespring output. The bound
depends on the smallest input eigenvalue. Examples in fixed dimensions
show that the state defect alone does not control the channel gain. We also construct channels
whose Holevo information is additive with that of every partner
channel, although every optimal ensemble requires a prescribed number
of nonorthogonal states that grows quadratically with the input
dimension. The same channels have positive quantum capacity on a
noise interval independent of dimension. Conversely, a unique
orthogonal optimal ensemble can coexist with a strict gain from
entangled inputs. For multilevel decay, we determine exactly when
basis states achieve capacity and when the optimal average loses
rank. In a substantial parameter region, the same input subspace
achieves both classical and quantum capacity. Further results give
local constraints on the average outputs of good codes, channels
whose capacity is not attained at any finite Holevo block, and finite
semidefinite bounds on Holevo information. These results specify which
properties of optimal signals constrain regularization and which do not.
These distinctions may guide capacity certification and protocol design
by clarifying the roles of entangled encoding and collective decoding
in attaining optimal communication rates.
\end{abstract}

\mainheading{Introduction}

The classical capacity of a quantum channel is the largest rate at
which a sender can transmit classical messages with error tending to
zero. The problem involves several distinct choices. The sender chooses
quantum signal states and may entangle inputs across different channel
uses. The receiver chooses a measurement and may measure many outputs
jointly. Even when a capacity formula is known, it need not identify
which of these choices are essential.

For a memoryless channel $\mathcal N_{A\to B}$, the
Holevo--Schumacher--Westmoreland theorem gives the rate
$\chi(\mathcal N)$ when the input codewords are product states and
collective measurements are allowed at the receiver
\cite{Holevo1998,SchumacherWestmoreland1997}. General input codewords
give the classical capacity
$C(\mathcal N)=\lim_{n\to\infty}\chi(\mathcal N^{\otimes n})/n$.
When $C(\mathcal N)=\chi(\mathcal N)$, the capacity is called
\emph{single-letter}: an optimization over one-use ensembles determines
the asymptotic rate. This equality still requires long classical codes
to achieve small error. More generally, a finite number $k$ of channel
uses suffices to evaluate the capacity if
$C(\mathcal N)=\chi(\mathcal N^{\otimes k})/k$. Such an equality is
also an asymptotic coding statement, with the $k$-use channel treated
as one larger channel.

Hastings proved that Holevo information is not additive for all channels
\cite{Hastings2009}. A strict gain at two or more uses, however, leaves
several questions open. Does some later finite block attain capacity?
Can a one-use optimal ensemble detect the gain? Does an additive
capacity require orthogonal signals, or can it coexist with quantum
transmission? These questions concern different resources. Resolving
one does not automatically resolve the others.

Recent results provide useful tools for studying these questions.
Marginal inequalities for entanglement cost lead to a variational
formula for classical capacity over one input state
\cite{Schmitt2026,MRS2026}. The formula still contains the regularized
state quantity $E_{\mathrm C}$. Other entropy inequalities establish
universal Holevo additivity for decay channels and for channels with
a qubit output or a qubit environment
\cite{Tang2026,Wu2026,AdessoFang2026,Goel2026}. An explicit
$25\to30$ counterexample supplies a concrete nonadditive channel
\cite{Fang2026}. Together, these results allow quantitative tests of
what can be inferred from a particular optimum.

We first prove that one full-rank Holevo-optimal average input controls
the entire regularization gain. The relevant state quantity is the
difference between entanglement of formation and entanglement cost
of the average state after the Stinespring isometry. We give an
explicit bound involving the smallest input eigenvalue, as well as
exact zero-gap equivalences at finite and asymptotic blocklengths.
We then construct fixed-dimensional examples showing why a
spectral qualification cannot be omitted. Their formation defects approach
zero while their channel gains stay positive. At the limiting channel,
even a unique orthogonal optimal ensemble fails to reveal the gain.

A second construction shows how much structure can remain in the
optimal signals of an additive channel. For every $d\ge2$, we give a
$(2d-1)\to d$ channel whose every optimal ensemble contains the same
$d(d+1)/2$ pure states with the same probabilities. The alphabet is
nonorthogonal, the average input is full rank, and quantum capacity
is positive on a noise interval independent of $d$. Moreover, output
processing preserves its Holevo information only if the whole output
system can be recovered. Thus the classical capacity is single-letter,
while its optimal encoding and decoding still use specifically
quantum features.

We also determine optimal signals for partially recorded multilevel
decay. A scalar entropy inequality gives exact conditions for
computational-basis optimality and for full rank of the optimal average.
For ordinary amplitude damping, it identifies a common optimal-subspace
boundary for classical and quantum capacity, with simple exact intervals
in dimensions nine and ten. An independent direct-sum argument turns
any nonadditive channel into one whose capacity is not attained at any
finite Holevo block. We complement these analytic results with finite
semidefinite bounds on the one-use optimization. Finally, we prove that
capacity-approaching ensembles have a universal local form for their
average outputs on sampled positions, even when regularization remains
strict at every finite block.

\mainheading{Relation to previous work}
\label{sec:prior}

Matsumoto, Shimono, and Winter related Holevo information at a fixed
average input to entanglement of formation \cite{MSW2004}.
Pomeransky, Audenaert--Braunstein, Shor, and Holevo--Shirokov developed
the associated additivity and convex-dual methods
\cite{Pomeransky2003,AudenaertBraunstein2004,Shor2004,Shor2004Erratum,
HolevoShirokov2004}. Our asymptotic quantitative bound uses Schmitt's
capacity formula and the marginal-cost inequality proved independently
by Mazzola--Renner--Sutter \cite{Schmitt2026,MRS2026}.
Related marginal-cost inequalities were also obtained by Wyderka
\emph{et al.}\ and Parentin--Ganardi
\cite{WyderkaEtAl2026,ParentinGanardi2026}.
The additional step here is a quantitative estimate from one full-rank
state in the Holevo contact set, defined below, and an example showing
that the estimate must depend on its spectrum. The finite-block and
zero-gap arguments can also be proved directly from entanglement of
formation, without the recent capacity formula.

Optimal nonorthogonal alphabets, including alphabets larger than the
input dimension, are well established
\cite{Fuchs1997Nonorthogonal,KingNathansonRuskai2002,
HayashiImaiMatsumotoRuskaiShimono2005}. Amplitude damping already
combines nonorthogonal optimal signaling, additive classical capacity,
and positive quantum capacity \cite{Tang2026}.
Dall'Arno, D'Ariano, and Sacchi identify measurement informational power
with the capacity of a quantum--classical channel, prove its additivity,
and solve the tetrahedral qubit example
\cite[Propositions~1, 2, and~11]{DallArnoDArianoSacchi2011}.
An equality argument for its $k$-fold tensor power gives a unique uniform
optimal ensemble of $4^k$ antipodal product states on an input of
dimension $2^k$ (\namedref{Sec.}{sg:tetrahedral-comparison}). Thus uniqueness
and quadratic compulsory alphabet size already occur in measurement
channels. Our contribution is their simultaneous realization in a
$(2d-1)\to d$ channel for every $d\ge2$, with a positive-definite
Choi matrix, positive quantum capacity on an explicit noise interval,
and recovery of the full output whenever its Holevo value is preserved.
It uses the product-vector geometry of Chen--{\DJ}okovi{\'c}
\cite{ChenDjokovic2013ExtremePPT} and King's arbitrary-partner
additivity theorem for depolarizing channels \cite{KingDepolarizing2003}.
Fukuda's related preprocessing method transfers minimum-output-entropy
and output-norm properties \cite{Fukuda2005Extending}. Here a tight-frame
identity supplies the additional equality needed to retain the parent
channel's Holevo value.

The recorded-decay model with a qubit input occurs in the spin-chain
analysis of Giovannetti and Fazio \cite{GiovannettiFazio2005}.
Ouyang introduced the uniform amplitude-damping family in arbitrary
finite dimension and proved its degradability for damping probability
$0\le\gamma\le1/2$
\cite[Sec.~V.A and Proposition~V.1]{Ouyang2014}.
Multilevel damping and detected-jump coding also have earlier analyses
\cite{ChessaGiovannetti2021,GrasslJiWeiZeng2010}; recent exact series
for qubit capacities are given by Pirandola \cite{Pirandola2026Series}.
We use the additivity theorems of Tang \emph{et al.}\ and Wu
\cite{Tang2026,Wu2026}. Our results determine the sharp signaling and
rank boundaries, show when the same subspace is optimal for classical
and quantum transmission, and quantify the loss caused by requiring
all signals to have the same excitation probability. Bounds based on
basis encodings \cite{MacchiavelloSacchi2019,MacchiavelloSacchiSacchi2020}
do not by themselves establish optimality over all quantum ensembles.

The semidefinite construction adapts the reference-state and positive-
matrix decomposition method of Adesso--Fang
\cite[Appendix~I]{AdessoFang2026}. Sutter \emph{et al.}\ already gave
certified upper and lower bounds for Holevo optimization
\cite{SutterEtAl2016}. Matrix-logarithm approximations and algorithms
for relative entropy provide further methods
\cite{FawziSaundersonParrilo2019,FawziFawzi2018,FawziFawziErratum2018,
RamakrishnanEtAl2021}. We give an explicit primal and dual formulation,
a uniform entropy error bound that includes singular states, and a
reference-grid estimate for any fixed reference-system dimension.
The resulting bounds apply to classical capacity when an independent
additivity theorem is available. For a qubit output or environment,
we use Adesso--Fang and Goel; the related norm-compression approach is
due to Vuong, following Audenaert
\cite{AdessoFang2026,Goel2026,AudenaertNormCompression2008,Vuong2026}.

The finite-block nonattainment theorem follows from the direct-sum
identity of Fukuda--Wolf \cite{FukudaWolf2007}. Fang's channel
\cite{Fang2026} provides an explicit seed. We state separately the
additional assumptions needed to compare entanglement depth with a
fixed partition of the channel uses. Coding with a specified error
and a specified number of uses is a different optimization, for which
hypothesis-testing and second-order methods are available
\cite{WangRenner2012,TomamichelTan2015,SongFang2026v2}.

\mainheading{Preliminaries}
\label{sec:preliminaries}

All systems are finite dimensional, $d_A=\dim A$, and information is
measured in bits. A Stinespring isometry $V_{A\to BE}$ defines a
channel and a complementary channel by
\begin{equation}
 \mathcal N(\rho_A)=\operatorname{Tr}_E(V\rho_AV^\dagger),\qquad
 \mathcal N^c(\rho_A)=\operatorname{Tr}_B(V\rho_AV^\dagger).
 \label{main:stinespring}
\end{equation}
We use $\mathbb{1}_A$ for the identity operator, $\id_A$ for the
identity channel, $X^\dagger$ for an adjoint, and $\overline X$ for
entrywise conjugation in a specified basis. An asterisk in a
subscript labels a distinguished state or parameter.
The von Neumann, Shannon, and binary entropies
are $S(\rho)=-\operatorname{Tr}(\rho\log_2\rho)$,
$H(p)=-\sum_xp_x\log_2p_x$, and $h_2(t)=H(t,1-t)$, with
$0\log_2 0=0$. Natural logarithms are written $\ln$.
Relative entropy is
$D(\rho\Vert\sigma)=\operatorname{Tr}(\rho[\log_2\rho-\log_2\sigma])$
when $\supp(\rho)\subseteq\supp(\sigma)$, and is $+\infty$ otherwise.

For an ensemble $\{p_x,\rho_{x,A}\}$ with average
$\overline\rho_A=\sum_xp_x\rho_{x,A}$, define
\begin{align}
 \chi(\mathcal N)&=\max_{\{p_x,\rho_{x,A}\}}
 \left[S(\mathcal N(\overline\rho_A))-
       \sum_xp_xS(\mathcal N(\rho_{x,A}))\right],
 \label{main:chi}\\
 C(\mathcal N)&=\sup_{n\ge1}\frac1n\chi(\mathcal N^{\otimes n})
              =\lim_{n\to\infty}\frac1n\chi(\mathcal N^{\otimes n}).
 \label{main:capacity}
\end{align}
Pure signal states suffice in the first optimization. The capacity is
unassisted: shared entanglement, feedback, and auxiliary communication
are not available. Universal Holevo additivity means
$\chi(\mathcal N\otimes\mathcal M)=\chi(\mathcal N)+\chi(\mathcal M)$
for every partner channel $\mathcal M$. It implies
$C(\mathcal N)=\chi(\mathcal N)$.
We say that a finite Holevo block attains capacity when
$\chi(\mathcal N^{\otimes k})=kC(\mathcal N)$ for some finite $k$.
\label{new:operational-distinction}

For a bipartite state, entanglement of formation and entanglement
cost are
\begin{equation}
 \EF(\omega_{BE})=\min_{\omega_{BE}=\sum_xp_x\psi_{x,BE}}
                    \sum_xp_xS(\psi_{x,B}),\qquad
 \EC(\omega_{BE})=\lim_{n\to\infty}\frac1n
                         \EF(\omega_{BE}^{\otimes n}),
 \label{main:ef}
\end{equation}
where the decomposition uses pure states and
$\psi_{x,B}=\operatorname{Tr}_E(\psi_{x,BE})$
\cite{BennettDiVincenzoSmolinWootters1996}.
Operationally, $\EC$ is the infimum asymptotic number of Bell pairs
per copy required to prepare the state by local operations and
classical communication (LOCC), with error tending to zero
\cite{HaydenHorodeckiTerhal2001}. The bipartition for a tensor power
is $B^n:E^n$.

Let $\chi_{\mathcal N}(\rho_A)$ denote the maximum Holevo information
among ensembles with the specified average input $\rho_A$. The MSW
identity and Schmitt's capacity formula are
\begin{align}
 \chi_{\mathcal N}(\rho_A)
  &=S(\mathcal N(\rho_A))-\EF(V\rho_AV^\dagger),
    \quad \chi(\mathcal N)=\max_{\rho_A}\chi_{\mathcal N}(\rho_A),
 \label{main:msw}\\
 C(\mathcal N)&=\max_{\rho_A}
       \left[S(\mathcal N(\rho_A))-\EC(V\rho_AV^\dagger)\right].
 \label{main:cost-capacity}
\end{align}
\namedref{Section}{supp:preliminaries} gives the proofs from the relevant
prior results \cite{MSW2004,Schmitt2026,MRS2026}.
A state is \emph{faithful} if it is full rank on the specified space.
For an average input, that space is the full input system $A$.
Its Stinespring image can be full rank only on $V(A)$, which may be a
proper subspace of $B\otimes E$. Full rank of the average output is
a separate condition.

\mainheading{Full-rank optimal averages}

A Holevo-optimal average input is a state $\rho_{\ast,A}$ for which
$\chi_{\mathcal N}(\rho_{\ast,A})=\chi(\mathcal N)$. It is full rank
precisely when the positive-probability vectors in any pure-state
decomposition span the whole input space $A$. Neither the average nor
the optimal ensemble is assumed to be unique. Individual signal outputs
may be singular. The theorem below uses the full rank of the average
input to control the regularization gain in every input direction.

Fix a Stinespring isometry $V_{A\to BE}$ and write
$\omega_{\ast,BE}=V\rho_{\ast,A}V^\dagger$,
$\mu_\ast=\lambda_{\min}(\rho_{\ast,A})$, and
$R=\chi(\mathcal N)$. Define the state defect and channel gain by
$\delta=\EF(\omega_\ast)-\EC(\omega_\ast)$ and
$\Delta=C(\mathcal N)-R$. The entanglement bipartition is $B:E$.

\begin{theorem}[Quantitative control from a full-rank optimal average]
\label{main:quantitative}
Suppose $\rho_{\ast,A}>0$. If $0<\delta\le\mu_\ast$, then
\begin{equation}
 \delta\le\Delta\le
 \frac{4}{\sqrt{\mu_\ast}}
 \sqrt{\delta\left[R+
       \log_2\!\left(\frac{2}{\delta\ln2}\right)\right]}.
 \label{main:quantitative-bound}
\end{equation}
At zero defect,
\begin{equation}
 C(\mathcal N)=\chi(\mathcal N)
 \quad\Longleftrightarrow\quad
 \EF(\omega_\ast)=\EC(\omega_\ast).
 \label{main:contact-criterion}
\end{equation}
For a positive integer $n$, set
$\delta_n=n\EF(\omega_\ast)-\EF(\omega_\ast^{\otimes n})$ and
$\Delta_n=\chi(\mathcal N^{\otimes n})-nR$. Then
$0\le\delta_n\le\Delta_n$, and
\begin{equation}
 \Delta_n=0\quad\Longleftrightarrow\quad\delta_n=0.
 \label{main:finite-block-contact}
\end{equation}
If $0<\delta_n\le\mu_\ast^n$, then
\begin{equation}
 \delta_n\le\Delta_n\le\frac4{\mu_\ast^{n/2}}
 \sqrt{n\delta_n\left[R+
       \log_2\!\left(\frac{2n}{\delta_n\ln2}\right)\right]}.
 \label{main:finite-quantitative}
\end{equation}
The bipartition in $\EF(\omega_\ast^{\otimes n})$ is $B^n:E^n$.
\namedref{Theorem}{geo:capacity} gives bounds outside the displayed
small-defect ranges.
\end{theorem}

If $\mu_\ast$ has a fixed positive lower bound, the asymptotic upper
bound tends to zero as $\sqrt{\delta\log(1/\delta)}$. Thus a small
formation-cost difference at this one state implies a small channel
gain, provided the average input stays away from rank deficiency.
We do not assert optimality of the rate or constants. The unrestricted
bound also contains a term proportional to $\delta/\mu_\ast$; the
condition $\delta\le\mu_\ast$ allows that term to be absorbed in
\namedeqref{Eq.}{main:quantitative-bound}. At finite blocklength the factor
$\mu_\ast^{-n/2}$ worsens with $n$. The theorem therefore gives a
conditioned estimate, rather than a uniform estimate over all full-rank
states. Evaluating or bounding $\EC$ remains a separate problem.

Here is the proof idea. Every one-use optimal ensemble has the same
average output $\sigma_{\ast,B}$, and
$D(\mathcal N(\rho_A)\Vert\sigma_{\ast,B})\le R$ for every input state
\cite{SchumacherWestmoreland2001,Shirokov2005Optimal}.
On the effective output support
$\operatorname{supp}\mathcal N(\mathbb{1}_A)$, the state $\sigma_{\ast,B}$
is full rank. Define
$H_A=-\mathcal N^\dagger(\log_2\sigma_{\ast,B})-R\mathbb{1}_A$.
The linear function $\operatorname{Tr}(H_A\rho_A)$ is a lower bound
on $f(\rho_A)=\EF(V\rho_AV^\dagger)$.
A pure input projector $\psi_A$ is a \emph{contact state} if
$D(\mathcal N(\psi_A)\Vert\sigma_{\ast,B})=R$. Every pure signal of a
Holevo-optimal ensemble satisfies this equality.

Fix a contact state and an arbitrary input $\rho_A$, and put
$q=1-\operatorname{Tr}(\psi_A\rho_A)$. Pinching the input into the
contact ray and its orthogonal complement, followed by the binary
Holevo bound, gives
\begin{equation}
 0\le R-D(\mathcal N(\rho_A)\Vert\sigma_{\ast,B})
       \le2\bigl[qR+h_2(q)\bigr],\qquad 0\le q\le1.
 \label{main:contact-slack}
\end{equation}
This estimate does not require individual signal outputs to be full rank.
Since $\rho_{\ast,A}$ is an interior point of the input state space,
the convex function $e(\rho_A)=\EC(V\rho_AV^\dagger)$ has a
supporting linear functional there. Choose $G_A$ so that
$e(\rho_A)\ge\operatorname{Tr}(G_A\rho_A)$ for every input,
with equality at $\rho_{\ast,A}$, and let $T_A=H_A-G_A$.
This supporting functional is defined on input states; no interior
point in the full bipartite state space is assumed.

For $s\ge0$, the inequality
$h_2(q)\le sq+\log_2(1+2^{-s})$ implies
$T_A+\epsilon\mathbb{1}_A+c(\mathbb{1}_A-\psi_A)\succeq0$,
where $\epsilon=2\log_2(1+2^{-s})$ and $c=2(R+s)$.
The mean of $T_A$ in the optimal contact ensemble is $\delta$.
Set $\nu=\lambda_{\max}(T_A)$. Squaring the positive operators
above, evaluating them at their contact states, and averaging yields
\begin{equation}
 \mu_\ast\nu^2\le\operatorname{Tr}(\rho_{\ast,A}T_A^2)
       \le(\nu+c)(\delta+\epsilon)-\epsilon\delta.
 \label{main:contact-square}
\end{equation}
The first inequality is where the smallest input eigenvalue enters.
Schmitt's capacity formula, based on the marginal-cost bound
\cite[Theorem~2.1]{Schmitt2026}, gives $\Delta\le\nu$:
subtracting the supporting functional from the output entropy bounds
the capacity by $R+\lambda_{\max}(T_A)$. Optimizing the resulting
quadratic bound proves \namedeqref{Eq.}{main:quantitative-bound}.
The independent marginal-cost results are
Refs.~\cite{MRS2026,WyderkaEtAl2026,ParentinGanardi2026}.

For a finite block, use a supporting functional of the ordinary
formation roof at $\rho_{\ast,A}^{\otimes n}$ and the product contact
ensemble. The reference state is $\sigma_{\ast,B}^{\otimes n}$; it is not
assumed to be the optimal output average of the block channel.
The upper pinching estimate needed by the proof still holds, and
\namedeqref{Eq.}{main:finite-quantitative} follows. At zero defect its
unrestricted form tends to zero; the converse follows from
$\delta_n\le\Delta_n$. Regularizing these finite-block statements
proves \namedeqref{Eq.}{main:contact-criterion} independently of Schmitt's
formula. The argument uses the established convex-dual method
\cite{AudenaertBraunstein2004,Shor2004,Pomeransky2003}; the square
estimate provides the quantitative control.

There is a useful extension. Let $\mathcal L$ be the convex hull of
all pure contact states. The upper bounds and zero-defect equivalences
remain valid for any full-rank $\rho_{0,A}\in\mathcal L$, using its
own smallest eigenvalue and Stinespring state. This is Shirokov's
optimal set \cite[Definition~1 and Proposition~3]{Shirokov2005Optimal}.
A state in $\mathcal L$ need not itself be a Holevo-optimal average.
The lower bounds $\delta\le\Delta$ and $\delta_n\le\Delta_n$
require that additional property. A full-rank state exists in
$\mathcal L$ exactly when the contact vectors span $A$; their
projectors need not span all Hermitian operators.

\mainheading{Why the smallest input eigenvalue matters}

\namedref{Section}{bm:section} constructs a $28\to30$ channel
$\mathcal M_\eta$ from two input sectors: a noisy version of Fang's
nonadditive $25\to30$ channel \cite{Fang2026}, and a three-letter
classical channel. Both sectors feed the same output space, and the
receiver has no record of which sector was used. The classical letters
have a slightly larger one-use information radius and are the only
optimal signal rays. Their unique optimal average is
$\rho_{\ast,A}=0_{25}\oplus\mathbb{1}_3/3$.
Every output state and the normalized Choi state are full rank.
Nevertheless, encoding in the other input sector gives a two-use
Holevo gain greater than $0.00375909$ bits. The Stinespring state of
the optimal classical average is a mixture of pure states with a
locally readable label, so its entanglement of formation is additive
on all tensor powers.

This example shows why the declared input space matters. The span of
all one-use optimal signals is Shirokov's $\chi$-essential subspace
\cite{Shirokov2012Essential}. Restriction to this subspace preserves
one-use Holevo information. In the example, it removes the sector
responsible for the regularization gain. The rank-three optimal
average is full rank on the restricted subspace, but applying the
theorem there gives a conclusion only about the restricted channel.
Full rank of the optimal output or Choi state cannot replace full
rank of the optimal input.

To obtain full-rank optimal inputs while retaining the obstruction,
add an identity branch whose occurrence is recorded at the output:
$\mathcal F_\varepsilon=(1-\varepsilon)\mathcal M_\eta
\oplus\varepsilon\id$, with $0<\varepsilon<1$.
Its constrained Holevo function is
$(1-\varepsilon)\chi_{\mathcal M_\eta}(\rho_A)
+\varepsilon S(\rho_A)$. This function has a unique full-rank
maximizer $\rho_{\varepsilon,A}$. Define
$\omega_{\varepsilon}=V_\varepsilon\rho_{\varepsilon,A}V_\varepsilon^\dagger$
and the corresponding state defects and channel gains as above.
\namedref{Section}{bm:no-modulus-section} proves
\begin{equation}
 \begin{aligned}
 \delta_\varepsilon&\longrightarrow0,
 &\liminf_{\varepsilon\downarrow0}\Delta_\varepsilon&>0.00187954,\\
 \delta_{2,\varepsilon}&\longrightarrow0,
 &\liminf_{\varepsilon\downarrow0}\Delta_{2,\varepsilon}&>0.00375909.
 \end{aligned}
 \label{main:conditioning-obstruction}
\end{equation}
All channels in this sequence have dimensions $28\to58$, and the
smallest eigenvalue of their optimal input tends to zero. Hence no
bound depending only on the dimensions and the state defect can
force the channel gain to vanish with that defect, even if the
optimal average is unique and full rank at every point of the sequence.
The proof uses a coherent-information lower bound on entanglement
cost and an explicit two-use ensemble. It does not require continuity
of $\EC$ or the recent capacity formula.

\mainheading{Channels with a prescribed optimal alphabet}

Single-letter capacity does not imply that orthogonal signals are
optimal. We now construct channels for which every optimal ensemble
must use the same nonorthogonal pure states with the same probabilities.
The number of required states grows quadratically with the input
dimension. These channels are universally Holevo additive and can
also transmit quantum information. Their outputs contain no record
of the selected signal or an input branch.

Fix $d\ge2$. Let $e_1,\ldots,e_{d+1}$ be the coordinate vectors of
$\mathbb C^{d+1}$, let $B$ be its $d$-dimensional zero-sum subspace,
and choose distinct positive numbers $a_1,\ldots,a_{d+1}$.
Set $E=\mathbb C^3$. Write vectors in $B\otimes E$ as arrays
$z=(z_{i\alpha})$, and define
\begin{equation}
 \mathcal S=\left\{z\in B\otimes E:
 a_i^2z_{i0}-a_i z_{i1}+z_{i2}=0\quad(1\leq i\leq d+1)\right\}.
 \label{main:segre-subspace}
\end{equation}
This subspace has dimension $2d-1$. Choose an isometry
$V_{A\to BE}$ onto $\mathcal S$ and let
$\mathcal L_{A\to B}(\rho_A)=\operatorname{Tr}_E(V\rho_AV^\dagger)$.
The desired channel is
$\mathcal N_{t,d;A\to B}=\mathcal D_{t,d}\circ\mathcal L$, where
$\mathcal D_{t,d}(\sigma_B)=t\sigma_B+(1-t)\mathbb{1}_B/d$
is depolarization on states.
Up to multiplication by a nonzero scalar, the product vectors in
$\mathcal S$ are exactly $u_{ij}\otimes v_{ij}$, with
\begin{equation}
 \begin{aligned}
 u_{ij}&=(e_i-e_j)/\sqrt2,&
 b_{ij}&=(1,a_i+a_j,a_i a_j),\\
 v_{ij}&=b_{ij}/\|b_{ij}\|,&
 \psi_{ij}&=V^\dagger(u_{ij}\otimes v_{ij}),\qquad i<j.
 \end{aligned}
 \label{main:root-frame}
\end{equation}
These $L=d(d+1)/2$ product vectors span $\mathcal S$.
The environment $E$ of dimension three belongs to $\mathcal L$;
implementing the additional depolarization generally needs a larger
environment.

\begin{theorem}[A unique nonorthogonal optimal ensemble]
\label{main:root-family}
For every $d\ge2$ and $0<t<1$, the channel $\mathcal N_{t,d}$ is
universally Holevo additive and
\begin{equation}
 C(\mathcal N_{t,d})=\chi(\mathcal N_{t,d})
 =\log_2d-H\!\left(t+\frac{1-t}{d},
       \underbrace{\frac{1-t}{d},\ldots,\frac{1-t}{d}}_{d-1}\right).
 \label{main:root-capacity}
\end{equation}
After zero-probability letters are removed and repeated states are
merged, every one-use optimal ensemble consists of
$|\psi_{ij}\rangle\langle\psi_{ij}|$, each with probability $1/L$.
Its average
$\rho_{\ast,A}=L^{-1}\sum_{i<j}|\psi_{ij}\rangle\langle\psi_{ij}|$
is full rank. The Choi matrix is positive definite. No nontrivial
input pinching leaves the channel unchanged, and no nontrivial output
projector commutes with every output state.
For $a_i=i$, the quantum capacity satisfies
$Q(\mathcal N_{t,d})>0.28$ qubits per use for $0.9\le t<1$.
\end{theorem}

The proof first finds an ensemble attaining the depolarizing channel's
upper bound, then characterizes every equality case. If
$u\otimes v\in\mathcal S$, each $a_i$ with $u_i\ne0$ is a root
of $v_0x^2-v_1x+v_2$. The zero-sum condition on $u$ requires at
least two such indices, whereas a nonzero quadratic permits at most
two. This gives precisely \namedeqref{Eq.}{main:root-frame}. The output
vectors satisfy the tight-frame identity
$L^{-1}\sum_{i<j}|u_{ij}\rangle\langle u_{ij}|=\mathbb{1}_B/d$.
Their uniform ensemble attains the Holevo information of
$\mathcal D_{t,d}$. King's additivity theorem
\cite[Theorem~2]{KingDepolarizing2003} therefore gives, for every
partner channel $\mathcal M$,
\begin{equation}
 \begin{aligned}
 \chi(\mathcal N_{t,d}\otimes\mathcal M)
 &\le\chi(\mathcal D_{t,d}\otimes\mathcal M)\\
 &=\chi(\mathcal D_{t,d})+\chi(\mathcal M)
  =\chi(\mathcal N_{t,d})+\chi(\mathcal M).
 \end{aligned}
 \label{main:root-additivity-bound}
\end{equation}
Independent optimal ensembles attain the reverse inequality.

Equality in the one-use entropy bound requires a maximally mixed
average output and a pure $\mathcal L$-output for every letter of
positive probability. The product-vector classification then fixes
every input state, even if mixed signals were allowed initially.
The off-diagonal entries of the weighted sum of the root projectors
force every merged weight to be $1/L$. The input vectors span $A$,
so their average is full rank. Vectors indexed by edges sharing a
vertex have nonzero overlap, whereas those on disjoint edges are
orthogonal. Their overlap graph is connected. This excludes a
decomposition of the optimal alphabet into orthogonal sectors and
proves the stated restrictions on input pinching and output projectors.

For $d\ge3$, the required number of letters exceeds the input
dimension. The $7\to4$ member requires ten letters, and the
$19\to10$ member requires fifty-five. The channel's full output image
is nevertheless not a polytope, that is, not the convex hull of
finitely many states. Before depolarization, overlapping pure inputs
have distinct pure outputs. These would be distinct vertices of a
polytopic image, which must have orthogonal pure input preimages
\cite[Lemma~3.2]{FukudaNechitaWolf2015Images}. Depolarization with
$t>0$ is affine invertible, so it preserves the failure to be a
polytope. In particular, the finite optimal alphabet does not describe
all accessible output states.

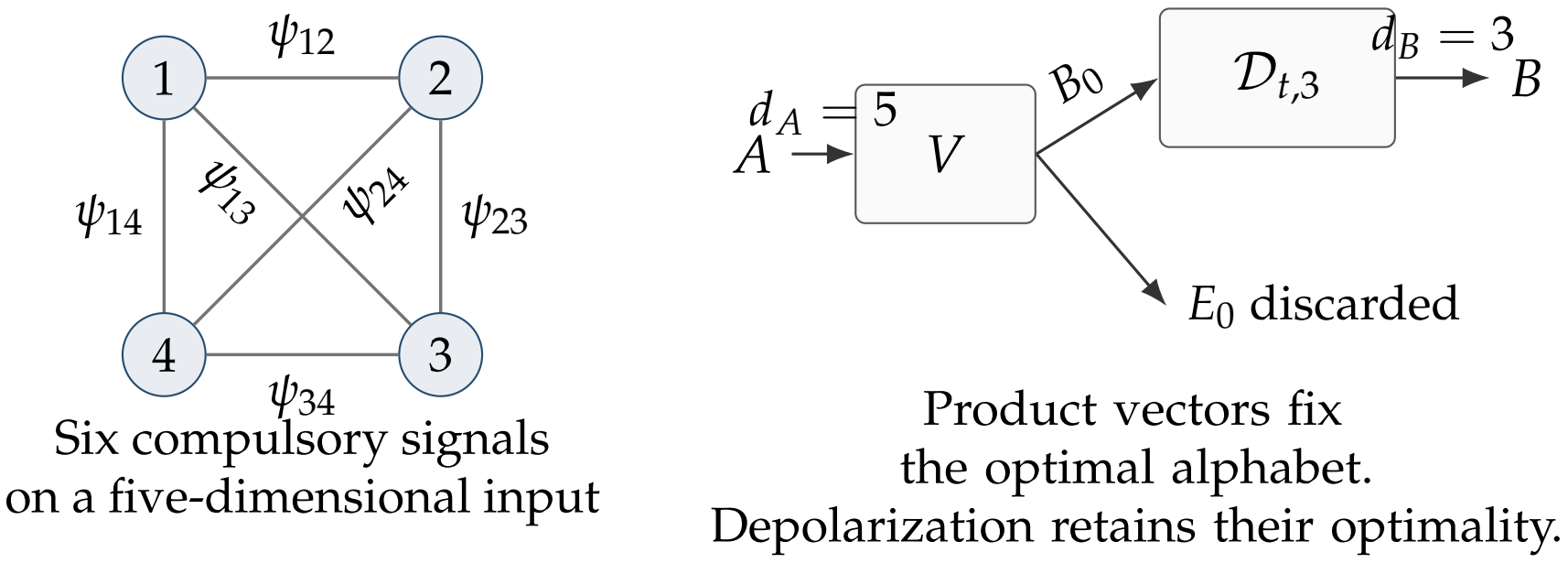
\begin{figure}[tb]
\centering
\begin{tikzpicture}[x=1cm,y=1cm]
 \node[left vertex] (v1) at (0,1) {$1$};
 \node[left vertex] (v2) at (2,1) {$2$};
 \node[left vertex] (v3) at (2,-1) {$3$};
 \node[left vertex] (v4) at (0,-1) {$4$};
 \draw[graph edge] (v1)--node[above,font=\small] {$\psi_{12}$}(v2);
 \draw[graph edge] (v2)--node[right,font=\small] {$\psi_{23}$}(v3);
 \draw[graph edge] (v3)--node[below,font=\small] {$\psi_{34}$}(v4);
 \draw[graph edge] (v4)--node[left,font=\small] {$\psi_{14}$}(v1);
 \draw[graph edge] (v1)--node[pos=.28,below=1.5pt,sloped,fill=white,inner sep=.5pt,font=\small] {$\psi_{13}$}(v3);
 \draw[graph edge] (v2)--node[pos=.28,below=1.5pt,sloped,fill=white,inner sep=.5pt,font=\small] {$\psi_{24}$}(v4);
 \node[font=\small,align=center] at (1,-1.85)
  {Six compulsory signals\\on a five-dimensional input};
 \node (ain) at (4.25,.45) {$A$};
 \node[channel box,minimum width=13mm] (v) at (5.65,.45) {$V$};
 \node[channel box,minimum width=17mm] (dep) at (8.05,1) {$\mathcal D_{t,3}$};
 \node (bout) at (9.85,1) {$B$};
 \draw[quantum wire] (ain)--node[above,font=\small] {$d_A=5$}(v);
 \draw[quantum wire] (v.east)--node[above,sloped,font=\small] {$B_0$}(dep.west);
 \draw[quantum wire] (dep)--node[above,font=\small] {$d_B=3$}(bout);
 \draw[quantum wire] (v.east)--(7.25,-.65)
  node[right,font=\small] {$E_0$ discarded};
 \node[font=\small,align=center,text width=6.1cm] at (7,-1.85)
  {Product vectors fix the optimal alphabet.\\Depolarization retains their optimality.};
\end{tikzpicture}
\caption{The compulsory alphabet at $d=3$. Each edge of $K_4$ labels
one of the six required input rays. Signals on adjacent edges overlap;
those on disjoint edges are orthogonal. Their connected overlap graph
prevents a decomposition into orthogonal signal sectors. The channel
first embeds the five-dimensional input in the constrained subspace
of $B_0\otimes E_0$, then discards $E_0$ and depolarizes $B_0$.
Both $B_0$ and $E_0$ have dimension three. The receiver gets no signal
label; a Stinespring environment for the complete noisy channel is
larger than $E_0$.}
\label{fig:compulsory-alphabet}
\end{figure}

\mainheading{Quantum transmission and recovery}

The supplement proves that this family is nondegradable and has no
two-dimensional input subspace on which one use acts as an isometry.
Its complements are not entanglement breaking. For $a_i=i$, an
explicit witness gives a negative eigenvalue of the partially
transposed Choi matrix at $t=1/2$ in every dimension.
Positive quantum capacity is established on the separate interval
$0.9\le t<1$ by coding across many uses.

The quantum lower bound uses the two-dimensional subspace
$\operatorname{span}\{\psi_{12},\psi_{13}\}$. Before depolarization,
its maximally mixed input has coherent information
$q_0=0.9669639382\ldots$. With $\epsilon=1-t$, continuity of
conditional entropy on a two-dimensional reference gives
\begin{equation}
 Q(\mathcal N_{t,d})\ge
 \max\left\{0,q_0-2\epsilon
 -(1+\epsilon)h_2\!\left(\frac{\epsilon}{1+\epsilon}\right)\right\}.
 \label{main:root-quantum}
\end{equation}
At $\epsilon=0.1$ the lower bound exceeds $0.2835$, uniformly in
$d$ \cite{Winter2016,Devetak2005}. This is an achievable-rate bound;
the exact quantum capacity is not evaluated.

The unique optimal ensemble also determines when subsequent output
processing can preserve the Holevo information. For any channel
$\mathcal T_{B\to B'}$,
\begin{equation}
 \begin{aligned}
 &\chi(\mathcal T\circ\mathcal N_{t,d})=\chi(\mathcal N_{t,d})\\
 &\quad\Longleftrightarrow\quad
 \exists\text{ a channel }\mathcal R_{B'\to B}:
 \mathcal R\circ\mathcal T=\id_B.
 \end{aligned}
 \label{main:root-rigidity}
\end{equation}
Equality first gives one Petz recovery map for all states in the
optimal output ensemble \cite{Petz1988Sufficiency,HaydenJozsaPetzWinter2004}.
Subtracting their common depolarizing part shows that the same map
recovers every pure root projector. The root vectors span $B$ and
have a connected overlap graph; recovery therefore extends to every
state on $B$ \cite{Shirokov2013Reversibility}.

A measurement cannot have a quantum left inverse on $B$. In addition,
the optimization over separate measurements attains its maximum, as
proved in the supplement. It follows that
$C_{\mathrm{meas}}(\mathcal N_{t,d})<C(\mathcal N_{t,d})$, where
$C_{\mathrm{meas}}$ optimizes one fixed measurement applied separately
to each output, followed by classical coding. This comparison is
specific to that receiver model. The capacity-achieving scheme uses
product input codewords and joint output measurements.

The compulsory alphabet has size $L=(d_A+1)(d_A+3)/8$.
Since some optimal ensemble can always be chosen with at most
$d_B^2$ output states, this construction achieves quadratic growth
in both input and output dimension. We do not claim an optimal leading
constant. Tensor powers of the tetrahedral measurement already give
$D^2$ compulsory letters for input dimension $D=2^k$
\cite{DallArnoDArianoSacchi2011}; their outputs are classical, of
dimension $D^2$, and their quantum capacity is zero. The present family
combines a smaller output dimension with the transmission and recovery
properties above. \namedref{Section}{sg:tetrahedral-comparison} proves this
comparison, including uniqueness of the measurement channel's ensemble.
Changing probabilities, allowing mixed letters, or choosing another
ensemble decomposition cannot remove any prescribed state while
retaining the optimum. \namedref{Section}{sg:section} gives the complete
proofs and the quantitative transmission bounds.

\mainheading{Failure of finite-block attainment}
An ensemble that beats the one-use Holevo rate proves that entangled
inputs can help. It does not show whether a larger finite block attains
the full capacity. The following direct-sum construction converts any
strict gain into nonattainment at every finite block. The proof uses
Fukuda and Wolf's direct-sum identity
\cite[Proposition~1]{FukudaWolf2007}.
\label{new:finite-main}

For a channel $\mathcal N_{A\to B}$, add one orthogonal input symbol
and one orthogonal output symbol. The sender can freely choose this
additional sector, and the receiver can distinguish it without error.
Writing $\mathcal T=\mathcal N\oplus\id_1$, its action is
\begin{equation}
 \mathcal T\!\begin{pmatrix}X&y\\y^\dagger&t\end{pmatrix}
 =\mathcal N(X)\oplus t.
 \label{new:scalar-sum-channel}
\end{equation}
The map adds one dimension to each register and removes coherence
between the two input sectors. It is a memoryless channel: the same map
acts independently on every use.

\begin{theorem}[Nonattainment at every finite block]
\label{new:nonattainment-theorem}
Put $a_s=\chi(\mathcal N^{\otimes s})$, $a_0=0$, and
$C_0=C(\mathcal N)$. Then, for every positive integer $n$,
\begin{align}
 2^{\chi(\mathcal T^{\otimes n})}
 &=\sum_{s=0}^n\binom ns2^{a_s},
 \label{new:binomial-sequence}\\
 C(\mathcal T)&=\log_2(1+2^{C_0}).
 \label{new:transformed-capacity}
\end{align}
If $C_0>a_1$, then
\begin{equation}
 \frac1n\chi(\mathcal T^{\otimes n})<C(\mathcal T)
 \qquad\text{for every finite }n\ge1.
 \label{new:strict-nonattainment}
\end{equation}
If $C_0=a_1$, the transformed channel is already single-letter.
Whenever a first strict gain over product inputs exists, its
blocklength is the same for $\mathcal N$ and $\mathcal T$.
\end{theorem}

To prove the binomial identity, label each use according to the chosen
input sector. A binary word with $s$ positions assigned to $\mathcal N$
selects
$\mathcal N^{\otimes s}$, and there are $\binom ns$ such words.
The direct-sum formula optimizes both the information within each
sector and that carried by its label. Since $a_s\le sC_0$, replacing
each seed value by its capacity bound gives $(1+2^{C_0})^n$.
For every finite $n$, the sum includes $n$ words with exactly one
$\mathcal N$ position. The term $a_1<C_0$ makes their contribution
strictly smaller than the capacity bound. Longer blocks cannot remove
this deficit.
In particular,
\begin{equation}
 C(\mathcal T)-\frac{\chi(\mathcal T^{\otimes n})}{n}
 \ge-\frac1n\log_2\!\left[
 1-\frac{n(2^{C_0}-2^{a_1})}{(1+2^{C_0})^n}\right]>0.
 \label{new:finite-positive-gap}
\end{equation}
Repeating any nearly optimal seed block supplies the matching
asymptotic rate. \namedref{Section}{new:finite-supplement} proves these
claims, gives a version using certified seed bounds, and shows that
a two-use seed violation makes the transformed Holevo information
strictly superadditive across every pair of positive blocklengths.
Thus certified one-use and finite-block bounds can prove nonattainment
for every finite block of the transformed channel, even when the
seed's exact capacity is unknown.

Fang's explicit $25\to30$ channel has a strict two-use Holevo gain
\cite{Fang2026}. Thus adding one symbol produces a $26\to31$ channel
whose first gain occurs at two uses and whose capacity is attained
by no finite Holevo block. Both declared register spaces embed in five-qubit registers.
The capacity identity expresses its value in terms of the seed
capacity; that numerical capacity remains undetermined.

The qualitative statement of nonattainment does not determine how fast
the normalized Holevo information approaches capacity. It also does
not determine the entanglement depth needed to approach capacity. Bounded-depth signals
may use different partitions of channel uses for different messages;
the supplement proves that this freedom can outperform every common
partition with the same maximum group size. If the seed's Holevo-optimal output averages are tensor powers of one
state at every order, a separate theorem relates the required depth
to finite attainment of the seed. Whether Fang's seed attains its
capacity at a finite block is unknown. Finally, converting a finite Holevo
ensemble into reliable communication uses a coding theorem that
permits collective decoding. Its Holevo information is an
asymptotically achievable rate under repetition, rather than a
finite-error message count \cite{Holevo1998,SchumacherWestmoreland1997}.

\mainheading{Optimal signals for decay channels}
\label{sec:decay-main}

We next study channels whose additivity is already known and determine
which signals attain their capacity. The result also gives explicit
noise ranges in every input dimension for which the optimal average
is full rank.

Let $m\ge1$ be an integer, and let the input have one ground level
and $m$ excited levels. Define
$\mathcal D^{(m)}_{a,b;A\to B}$ by
\begin{align}
 V|0\rangle_A&=|0,0\rangle_{BE},\nonumber\\
 V|i\rangle_A&=\sqrt b\,|i,0\rangle_{BE}
              +\sqrt a\,|0,i\rangle_{BE}
              +\sqrt r\,|f_i,f_i\rangle_{BE},\quad 1\le i\le m,
 \label{main:decay-isometry}
\end{align}
where $a,b>0$, $r=1-a-b\ge0$, and the record states $|f_i\rangle$
are orthogonal to one another and to all ordinary levels.
The terms describe survival, unrecorded decay, and a record identifying
the excited level. Thus $d_A=m+1$ and $d_B=d_E=2m+1$ when $r>0$;
the unused records are removed when $r=0$.
The $m=1$ member is the Giovannetti--Fazio spin-chain channel after
reversible compression of its fixed output sector
\cite{GiovannettiFazio2005}. For $a,b>0$, both the channel and its
complement have Choi states with a negative eigenvalue after partial
transpose. Thus neither is entanglement breaking, and the channel is
not Hadamard.
Wu's entropy inequality gives universal Holevo additivity after
restriction to the stated input coordinates \cite{Wu2026}. For $r=0$, Tang
\emph{et al.}'s triangular-support theorem also applies
\cite{Tang2026}. \namedref{Section}{subsec:monitored-wu} proves the
restriction step, which cannot be inferred from additivity alone.

The ensemble optimization reduces to one excitation probability and
a convex envelope. Write a pure input as
$|\psi\rangle_A=\sqrt{1-q}|0\rangle_A+
\sqrt q\sum_i v_i|i\rangle_A$, with $0\le q\le1$ and
$\sum_i|v_i|^2=1$. Put $u_i=|v_i|^2$ and $\beta=1-a$.
Then
\begin{align}
 S(\mathcal D^{(m)}_{a,b}(\psi_A))&=g_{a,b}(q)+rqH(u),\nonumber\\
 g_{a,b}(q)&=H(\lambda_+(q),\lambda_-(q),rq),\qquad
 \lambda_\pm(q)=\frac12\left(1-rq\pm
       \sqrt{(1-rq)^2-4abq^2}\right),
 \label{main:pure-entropy}\\
 C(\mathcal D^{(m)}_{a,b})
 &=\max_{0\le q\le1}
   \left\{s_m(q)-(\operatorname{co}g_{a,b})(q)\right\},\qquad
 s_m(q)=H(1-\beta q,bq,rq)+\beta q\log_2m.
 \label{main:all-parameter-capacity}
\end{align}
Here $\operatorname{co}g$ is the largest convex function below $g$
on $[0,1]$. If an ensemble has mean excitation $q$, averaging over
phases and permutations bounds the entropy of its average output by
$s_m(q)$. Its mean signal entropy is at least
$(\operatorname{co}g_{a,b})(q)$. Conversely, at most two excitation
values realize the convex envelope at $q$. For each value, use the
$2m$ states $\sqrt{1-q}|0\rangle_A\pm\sqrt q\,|i\rangle_A$,
uniformly over the sign and level. This constructs an ensemble of at
most $4m$ signals attaining the bound. The optimization therefore
allows different excitation probabilities within one ensemble.

\begin{theorem}[Basis signaling and the rank of the optimum]
\label{main:phase-theorem}
Put
\begin{equation}
 \kappa(a,b)=\begin{cases}
  \dfrac{a\ln a-b\ln b}{a-b},&a\ne b,\\[2pt]
  1+\ln a,&a=b,
 \end{cases}
 \qquad L_m(a)=\ln a+(1-a)\ln m.
 \label{main:thresholds}
\end{equation}
Computational-basis signals attain capacity if and only if
\begin{equation}
 \kappa(a,b)\le\max\{0,L_m(a)\}.
 \label{main:phase-criterion}
\end{equation}
In that region,
\begin{equation}
 C(\mathcal D^{(m)}_{a,b})=
 \begin{cases}
  \log_2\!\left(1+m\beta a^{a/\beta}\right),&L_m(a)\le0,\\
  \beta\log_2m,&L_m(a)\ge0.
 \end{cases}
 \label{main:plateau-capacity}
\end{equation}
For every allowed $a,b$, the optimal average is unique, has the form
$\rho_{\ast,A}=\rho_{q_\ast,A}=(1-q_\ast)|0\rangle\langle0|_A+
\frac{q_\ast}{m}\sum_i|i\rangle\langle i|_A$, and satisfies
\begin{equation}
 \rho_{\ast,A}>0
 \quad\Longleftrightarrow\quad
 L_m(a)<\max\{0,\kappa(a,b)\}.
 \label{main:faithful-criterion}
\end{equation}
If this strict inequality fails, $q_\ast=1$ and the input rank is $m$.
\end{theorem}

The converse uses the following uniform entropy bound. For each $s_{\mathrm{ent}}\ge0$,
\begin{equation}
 \left[g_{a,b}(q)\ge qH(a,b,r)-\frac{s_{\mathrm{ent}}}{\ln2}(1-q)
 \quad\text{for all }q\in[0,1]\right]
 \quad\Longleftrightarrow\quad \kappa(a,b)\le s_{\mathrm{ent}}.
 \label{main:entropy-line}
\end{equation}
The proof divides by $q>0$ and compares the two nonzero eigenvalues
of the rescaled output block, whose product is fixed. A derivative
estimate for their entropy proves the bound
(\namedref{Sec.}{subsec:monitored-scalar}). The basis objective is
$f_m(q)=h_2(\beta q)+\beta q\log_2m-qh_2(a)$, with
$f_m'(1)=L_m(a)/\ln2$. Choosing $s_{\mathrm{ent}}=0$ or $s_{\mathrm{ent}}=L_m(a)$
in the corresponding parameter region gives the desired upper bound.
If the criterion fails, adding small weights to opposite-phase
ground--excited pairs strictly improves the best computational-basis
ensemble. The comparison is with that fixed basis, rather than with
every possible orthogonal alphabet.

For $b>0$, the output determines the input, so the channel is
injective. Strict concavity of the constrained Holevo function then
gives a unique optimal average. In the basis-optimal region, the
maximizer of $f_m$ determines its rank. Outside that region, neither
endpoint $q=0$ nor $q=1$ can attain the improved rate. These cases
give \namedeqref{Eq.}{main:faithful-criterion}.
The average output remains full rank on the effective output space
even when the input rank drops. The open region
$0<a<\min\{e^{-1},1/(m+1)\}$, $a<b<e^{-1}$ gives faithful optimal
inputs in every dimension. These channels also have $Q>0$: the
complement exchanges $a,b$, and the coherent information of
$\rho_{q,A}$, for sufficiently small $q>0$, is
$(b-a)q\log_2(1/q)+O(q)>0$
\cite{Devetak2005}. Hence the faithful-average hypothesis has
nontrivial noisy examples of arbitrary finite input dimension.

\mainheading{A common optimal subspace}

Consider Ouyang's uniform amplitude-damping family
\cite[Sec.~V.A]{Ouyang2014}. For $0<\gamma<1$, write $a=\gamma$,
$b=1-\gamma$, $r=0$, and $d=m+1$. The channel
$\mathcal A_{\gamma,d;A\to B}$ has $d_A=d_B=d$. Its restriction to the excited
subspace is a quantum erasure channel. \namedref{Theorem}{main:phase-theorem}
determines exactly when restricting to that subspace loses no classical
capacity:
\begin{equation}
 \ln(d-1)\ge
       \frac{\ln(\gamma/(1-\gamma))}{2\gamma-1},\qquad
 C(\mathcal A_{\gamma,d})=(1-\gamma)\log_2(d-1),
 \label{main:amplitude-threshold}
\end{equation}
where the quotient is $2$ at $\gamma=1/2$. The unique optimal input
average is the uniform state on the excited subspace.

For ordinary amplitude damping, the threshold has a shorter proof. Define
$G(c)=h_2(\frac12(1+\sqrt{1-c^2}))$. The classical objective
$J(q)=h_2((1-\gamma)q)+(1-\gamma)q\log_2m-
G(2\sqrt{\gamma(1-\gamma)}\,q)$ is strictly concave. In the
degradable regime $0<\gamma<1/2$
\cite[Proposition~V.1]{Ouyang2014}, the quantum-capacity objective
$I(q)=h_2((1-\gamma)q)-h_2(\gamma q)+(1-2\gamma)q\log_2m$
is strictly concave as well. Its reduction to one variable uses the
single-letter coherent-information formula and covariance
\cite{DevetakShor2005,Ouyang2014,ChessaGiovannetti2021}.
Their endpoint derivatives are
\begin{equation}
 \frac{J'(1)}{1-\gamma}
 =\frac{I'(1)}{1-2\gamma}
 =\frac1{\ln2}\left[
  \ln m-\frac{\ln(\gamma/(1-\gamma))}{2\gamma-1}\right].
 \label{main:matched-derivatives}
\end{equation}
Strict concavity places the maximizer at $q=1$ precisely when the
corresponding endpoint derivative is nonnegative. Hence the excited
subspace attains the unrestricted classical and quantum capacities
on exactly the same parameter region for $0<\gamma<1/2$.
This matching boundary is the additional conclusion for the
established damping family.
Outside that region, the two optimizing excitation probabilities
can differ. On
the region in \namedeqref{Eq.}{main:amplitude-threshold},
$Q(\mathcal A_{\gamma,d})=\max\{1-2\gamma,0\}\log_2(d-1)$;
the value for $\gamma\ge1/2$ follows from antidegradability.
These are separate coding tasks, not a simultaneous trade-off claim.

The quotient in \namedeqref{Eq.}{main:amplitude-threshold} has minimum $2$.
The first integer dimension with a nonempty basis-optimal noise
interval is consequently nine. The intervals are exactly
$[1/3,2/3]$ for $d=9$ and $[1/4,3/4]$ for $d=10$.
For $2\le d\le8$, coherent signals improve the computational-basis
rate throughout $0<\gamma<1$. Throughout these parameter ranges the channel remains universally
additive. The transition changes the optimal signals and their
average support; it does not change whether regularization is needed.

\begin{figure}[tb]
\centering
\begin{tikzpicture}[x=11cm,y=.48cm]
 \begin{scope}
  \clip (0.1,7.7) rectangle (.9,13.4);
  \fill[phaseorange!7] (.1,7.7) rectangle (.9,13.4);
  \fill[phaseblue!12] (.13,13.4) -- plot coordinates {(0.130000,14.050980)
(0.133083,13.854178)
(0.136167,13.666207)
(0.139250,13.486494)
(0.142333,13.314517)
(0.145417,13.149798)
(0.148500,12.991897)
(0.151583,12.840411)
(0.154667,12.694965)
(0.157750,12.555218)
(0.160833,12.420852)
(0.163917,12.291573)
(0.167000,12.167109)
(0.170083,12.047205)
(0.173167,11.931629)
(0.176250,11.820160)
(0.179333,11.712594)
(0.182417,11.608742)
(0.185500,11.508425)
(0.188583,11.411477)
(0.191667,11.317743)
(0.194750,11.227075)
(0.197833,11.139338)
(0.200917,11.054403)
(0.204000,10.972147)
(0.207083,10.892459)
(0.210167,10.815229)
(0.213250,10.740358)
(0.216333,10.667749)
(0.219417,10.597313)
(0.222500,10.528965)
(0.225583,10.462624)
(0.228667,10.398213)
(0.231750,10.335661)
(0.234833,10.274899)
(0.237917,10.215862)
(0.241000,10.158489)
(0.244083,10.102720)
(0.247167,10.048502)
(0.250250,9.995780)
(0.253333,9.944504)
(0.256417,9.894627)
(0.259500,9.846103)
(0.262583,9.798888)
(0.265667,9.752941)
(0.268750,9.708223)
(0.271833,9.664695)
(0.274917,9.622322)
(0.278000,9.581070)
(0.281083,9.540905)
(0.284167,9.501796)
(0.287250,9.463714)
(0.290333,9.426628)
(0.293417,9.390512)
(0.296500,9.355340)
(0.299583,9.321086)
(0.302667,9.287726)
(0.305750,9.255237)
(0.308833,9.223596)
(0.311917,9.192783)
(0.315000,9.162776)
(0.318083,9.133557)
(0.321167,9.105106)
(0.324250,9.077406)
(0.327333,9.050438)
(0.330417,9.024187)
(0.333500,8.998637)
(0.336583,8.973771)
(0.339667,8.949576)
(0.342750,8.926036)
(0.345833,8.903140)
(0.348917,8.880872)
(0.352000,8.859222)
(0.355083,8.838176)
(0.358167,8.817723)
(0.361250,8.797852)
(0.364333,8.778552)
(0.367417,8.759813)
(0.370500,8.741625)
(0.373583,8.723978)
(0.376667,8.706864)
(0.379750,8.690273)
(0.382833,8.674197)
(0.385917,8.658628)
(0.389000,8.643557)
(0.392083,8.628979)
(0.395167,8.614885)
(0.398250,8.601268)
(0.401333,8.588123)
(0.404417,8.575442)
(0.407500,8.563220)
(0.410583,8.551450)
(0.413667,8.540128)
(0.416750,8.529248)
(0.419833,8.518804)
(0.422917,8.508793)
(0.426000,8.499210)
(0.429083,8.490049)
(0.432167,8.481308)
(0.435250,8.472981)
(0.438333,8.465066)
(0.441417,8.457559)
(0.444500,8.450456)
(0.447583,8.443755)
(0.450667,8.437451)
(0.453750,8.431544)
(0.456833,8.426029)
(0.459917,8.420905)
(0.463000,8.416170)
(0.466083,8.411820)
(0.469167,8.407855)
(0.472250,8.404273)
(0.475333,8.401072)
(0.478417,8.398251)
(0.481500,8.395808)
(0.484583,8.393743)
(0.487667,8.392055)
(0.490750,8.390743)
(0.493833,8.389806)
(0.496917,8.389243)
(0.500000,8.389056)
(0.503083,8.389243)
(0.506167,8.389806)
(0.509250,8.390743)
(0.512333,8.392055)
(0.515417,8.393743)
(0.518500,8.395808)
(0.521583,8.398251)
(0.524667,8.401072)
(0.527750,8.404273)
(0.530833,8.407855)
(0.533917,8.411820)
(0.537000,8.416170)
(0.540083,8.420905)
(0.543167,8.426029)
(0.546250,8.431544)
(0.549333,8.437451)
(0.552417,8.443755)
(0.555500,8.450456)
(0.558583,8.457559)
(0.561667,8.465066)
(0.564750,8.472981)
(0.567833,8.481308)
(0.570917,8.490049)
(0.574000,8.499210)
(0.577083,8.508793)
(0.580167,8.518804)
(0.583250,8.529248)
(0.586333,8.540128)
(0.589417,8.551450)
(0.592500,8.563220)
(0.595583,8.575442)
(0.598667,8.588123)
(0.601750,8.601268)
(0.604833,8.614885)
(0.607917,8.628979)
(0.611000,8.643557)
(0.614083,8.658628)
(0.617167,8.674197)
(0.620250,8.690273)
(0.623333,8.706864)
(0.626417,8.723978)
(0.629500,8.741625)
(0.632583,8.759813)
(0.635667,8.778552)
(0.638750,8.797852)
(0.641833,8.817723)
(0.644917,8.838176)
(0.648000,8.859222)
(0.651083,8.880872)
(0.654167,8.903140)
(0.657250,8.926036)
(0.660333,8.949576)
(0.663417,8.973771)
(0.666500,8.998637)
(0.669583,9.024187)
(0.672667,9.050438)
(0.675750,9.077406)
(0.678833,9.105106)
(0.681917,9.133557)
(0.685000,9.162776)
(0.688083,9.192783)
(0.691167,9.223596)
(0.694250,9.255237)
(0.697333,9.287726)
(0.700417,9.321086)
(0.703500,9.355340)
(0.706583,9.390512)
(0.709667,9.426628)
(0.712750,9.463714)
(0.715833,9.501796)
(0.718917,9.540905)
(0.722000,9.581070)
(0.725083,9.622322)
(0.728167,9.664695)
(0.731250,9.708223)
(0.734333,9.752941)
(0.737417,9.798888)
(0.740500,9.846103)
(0.743583,9.894627)
(0.746667,9.944504)
(0.749750,9.995780)
(0.752833,10.048502)
(0.755917,10.102720)
(0.759000,10.158489)
(0.762083,10.215862)
(0.765167,10.274899)
(0.768250,10.335661)
(0.771333,10.398213)
(0.774417,10.462624)
(0.777500,10.528965)
(0.780583,10.597313)
(0.783667,10.667749)
(0.786750,10.740358)
(0.789833,10.815229)
(0.792917,10.892459)
(0.796000,10.972147)
(0.799083,11.054403)
(0.802167,11.139338)
(0.805250,11.227075)
(0.808333,11.317743)
(0.811417,11.411477)
(0.814500,11.508425)
(0.817583,11.608742)
(0.820667,11.712594)
(0.823750,11.820160)
(0.826833,11.931629)
(0.829917,12.047205)
(0.833000,12.167109)
(0.836083,12.291573)
(0.839167,12.420852)
(0.842250,12.555218)
(0.845333,12.694965)
(0.848417,12.840411)
(0.851500,12.991897)
(0.854583,13.149798)
(0.857667,13.314517)
(0.860750,13.486494)
(0.863833,13.666207)
(0.866917,13.854178)
(0.870000,14.050980)} -- (.87,13.4) -- cycle;
  \draw[phaseblue,line width=.8pt] plot coordinates {(0.130000,14.050980)
(0.133083,13.854178)
(0.136167,13.666207)
(0.139250,13.486494)
(0.142333,13.314517)
(0.145417,13.149798)
(0.148500,12.991897)
(0.151583,12.840411)
(0.154667,12.694965)
(0.157750,12.555218)
(0.160833,12.420852)
(0.163917,12.291573)
(0.167000,12.167109)
(0.170083,12.047205)
(0.173167,11.931629)
(0.176250,11.820160)
(0.179333,11.712594)
(0.182417,11.608742)
(0.185500,11.508425)
(0.188583,11.411477)
(0.191667,11.317743)
(0.194750,11.227075)
(0.197833,11.139338)
(0.200917,11.054403)
(0.204000,10.972147)
(0.207083,10.892459)
(0.210167,10.815229)
(0.213250,10.740358)
(0.216333,10.667749)
(0.219417,10.597313)
(0.222500,10.528965)
(0.225583,10.462624)
(0.228667,10.398213)
(0.231750,10.335661)
(0.234833,10.274899)
(0.237917,10.215862)
(0.241000,10.158489)
(0.244083,10.102720)
(0.247167,10.048502)
(0.250250,9.995780)
(0.253333,9.944504)
(0.256417,9.894627)
(0.259500,9.846103)
(0.262583,9.798888)
(0.265667,9.752941)
(0.268750,9.708223)
(0.271833,9.664695)
(0.274917,9.622322)
(0.278000,9.581070)
(0.281083,9.540905)
(0.284167,9.501796)
(0.287250,9.463714)
(0.290333,9.426628)
(0.293417,9.390512)
(0.296500,9.355340)
(0.299583,9.321086)
(0.302667,9.287726)
(0.305750,9.255237)
(0.308833,9.223596)
(0.311917,9.192783)
(0.315000,9.162776)
(0.318083,9.133557)
(0.321167,9.105106)
(0.324250,9.077406)
(0.327333,9.050438)
(0.330417,9.024187)
(0.333500,8.998637)
(0.336583,8.973771)
(0.339667,8.949576)
(0.342750,8.926036)
(0.345833,8.903140)
(0.348917,8.880872)
(0.352000,8.859222)
(0.355083,8.838176)
(0.358167,8.817723)
(0.361250,8.797852)
(0.364333,8.778552)
(0.367417,8.759813)
(0.370500,8.741625)
(0.373583,8.723978)
(0.376667,8.706864)
(0.379750,8.690273)
(0.382833,8.674197)
(0.385917,8.658628)
(0.389000,8.643557)
(0.392083,8.628979)
(0.395167,8.614885)
(0.398250,8.601268)
(0.401333,8.588123)
(0.404417,8.575442)
(0.407500,8.563220)
(0.410583,8.551450)
(0.413667,8.540128)
(0.416750,8.529248)
(0.419833,8.518804)
(0.422917,8.508793)
(0.426000,8.499210)
(0.429083,8.490049)
(0.432167,8.481308)
(0.435250,8.472981)
(0.438333,8.465066)
(0.441417,8.457559)
(0.444500,8.450456)
(0.447583,8.443755)
(0.450667,8.437451)
(0.453750,8.431544)
(0.456833,8.426029)
(0.459917,8.420905)
(0.463000,8.416170)
(0.466083,8.411820)
(0.469167,8.407855)
(0.472250,8.404273)
(0.475333,8.401072)
(0.478417,8.398251)
(0.481500,8.395808)
(0.484583,8.393743)
(0.487667,8.392055)
(0.490750,8.390743)
(0.493833,8.389806)
(0.496917,8.389243)
(0.500000,8.389056)
(0.503083,8.389243)
(0.506167,8.389806)
(0.509250,8.390743)
(0.512333,8.392055)
(0.515417,8.393743)
(0.518500,8.395808)
(0.521583,8.398251)
(0.524667,8.401072)
(0.527750,8.404273)
(0.530833,8.407855)
(0.533917,8.411820)
(0.537000,8.416170)
(0.540083,8.420905)
(0.543167,8.426029)
(0.546250,8.431544)
(0.549333,8.437451)
(0.552417,8.443755)
(0.555500,8.450456)
(0.558583,8.457559)
(0.561667,8.465066)
(0.564750,8.472981)
(0.567833,8.481308)
(0.570917,8.490049)
(0.574000,8.499210)
(0.577083,8.508793)
(0.580167,8.518804)
(0.583250,8.529248)
(0.586333,8.540128)
(0.589417,8.551450)
(0.592500,8.563220)
(0.595583,8.575442)
(0.598667,8.588123)
(0.601750,8.601268)
(0.604833,8.614885)
(0.607917,8.628979)
(0.611000,8.643557)
(0.614083,8.658628)
(0.617167,8.674197)
(0.620250,8.690273)
(0.623333,8.706864)
(0.626417,8.723978)
(0.629500,8.741625)
(0.632583,8.759813)
(0.635667,8.778552)
(0.638750,8.797852)
(0.641833,8.817723)
(0.644917,8.838176)
(0.648000,8.859222)
(0.651083,8.880872)
(0.654167,8.903140)
(0.657250,8.926036)
(0.660333,8.949576)
(0.663417,8.973771)
(0.666500,8.998637)
(0.669583,9.024187)
(0.672667,9.050438)
(0.675750,9.077406)
(0.678833,9.105106)
(0.681917,9.133557)
(0.685000,9.162776)
(0.688083,9.192783)
(0.691167,9.223596)
(0.694250,9.255237)
(0.697333,9.287726)
(0.700417,9.321086)
(0.703500,9.355340)
(0.706583,9.390512)
(0.709667,9.426628)
(0.712750,9.463714)
(0.715833,9.501796)
(0.718917,9.540905)
(0.722000,9.581070)
(0.725083,9.622322)
(0.728167,9.664695)
(0.731250,9.708223)
(0.734333,9.752941)
(0.737417,9.798888)
(0.740500,9.846103)
(0.743583,9.894627)
(0.746667,9.944504)
(0.749750,9.995780)
(0.752833,10.048502)
(0.755917,10.102720)
(0.759000,10.158489)
(0.762083,10.215862)
(0.765167,10.274899)
(0.768250,10.335661)
(0.771333,10.398213)
(0.774417,10.462624)
(0.777500,10.528965)
(0.780583,10.597313)
(0.783667,10.667749)
(0.786750,10.740358)
(0.789833,10.815229)
(0.792917,10.892459)
(0.796000,10.972147)
(0.799083,11.054403)
(0.802167,11.139338)
(0.805250,11.227075)
(0.808333,11.317743)
(0.811417,11.411477)
(0.814500,11.508425)
(0.817583,11.608742)
(0.820667,11.712594)
(0.823750,11.820160)
(0.826833,11.931629)
(0.829917,12.047205)
(0.833000,12.167109)
(0.836083,12.291573)
(0.839167,12.420852)
(0.842250,12.555218)
(0.845333,12.694965)
(0.848417,12.840411)
(0.851500,12.991897)
(0.854583,13.149798)
(0.857667,13.314517)
(0.860750,13.486494)
(0.863833,13.666207)
(0.866917,13.854178)
(0.870000,14.050980)};
 \end{scope}
 \draw[->] (.1,7.7)--(.93,7.7) node[right] {$\gamma$};
 \draw[->] (.1,7.7)--(.1,13.7) node[above] {$d$};
 \foreach \x/\lab in {.25/{\frac14},.333333/{\frac13},.5/{\frac12},.666667/{\frac23},.75/{\frac34}}{
  \draw (\x,7.7)--(\x,7.55);
  \node[below,font=\small] at (\x,7.52) {$\lab$};
 }
 \foreach \y in {8,9,10,11,12,13}{
  \draw (.1,\y)--(.09,\y);
  \node[left,font=\small] at (.087,\y) {$\y$};
 }
 \draw[phaseblue,line width=1.4pt] (.333333,9)--(.666667,9);
 \draw[phaseblue,line width=1.4pt] (.25,10)--(.75,10);
 \foreach \x/\y in {.333333/9,.666667/9,.25/10,.75/10}{
  \fill[phaseblue] (\x,\y) circle[x radius=.003,y radius=.07];
 }
 \node[font=\small,align=center] at (.5,12.2)
  {Basis signals attain capacity\\Optimal average has rank $d-1$};
 \node[font=\small,align=center] at (.5,8.08)
  {Full-rank optimal average};
\end{tikzpicture}
\caption{Optimal signaling for uniform amplitude damping. The curve is
$d=1+\exp[\ln(\gamma/(1-\gamma))/(2\gamma-1)]$; physical dimensions
are integers. On and above it, the excited-state alphabet attains
capacity and the unique average has rank $d-1$. Below it, a coherent
ensemble improves the computational-basis rate and the optimum is
faithful. The marked intervals for $d=9$ and $d=10$ are exact.
In the degradable half $0<\gamma<1/2$, the same curve determines
whether the excited subspace attains quantum capacity.}
\label{fig:decay-threshold}
\end{figure}
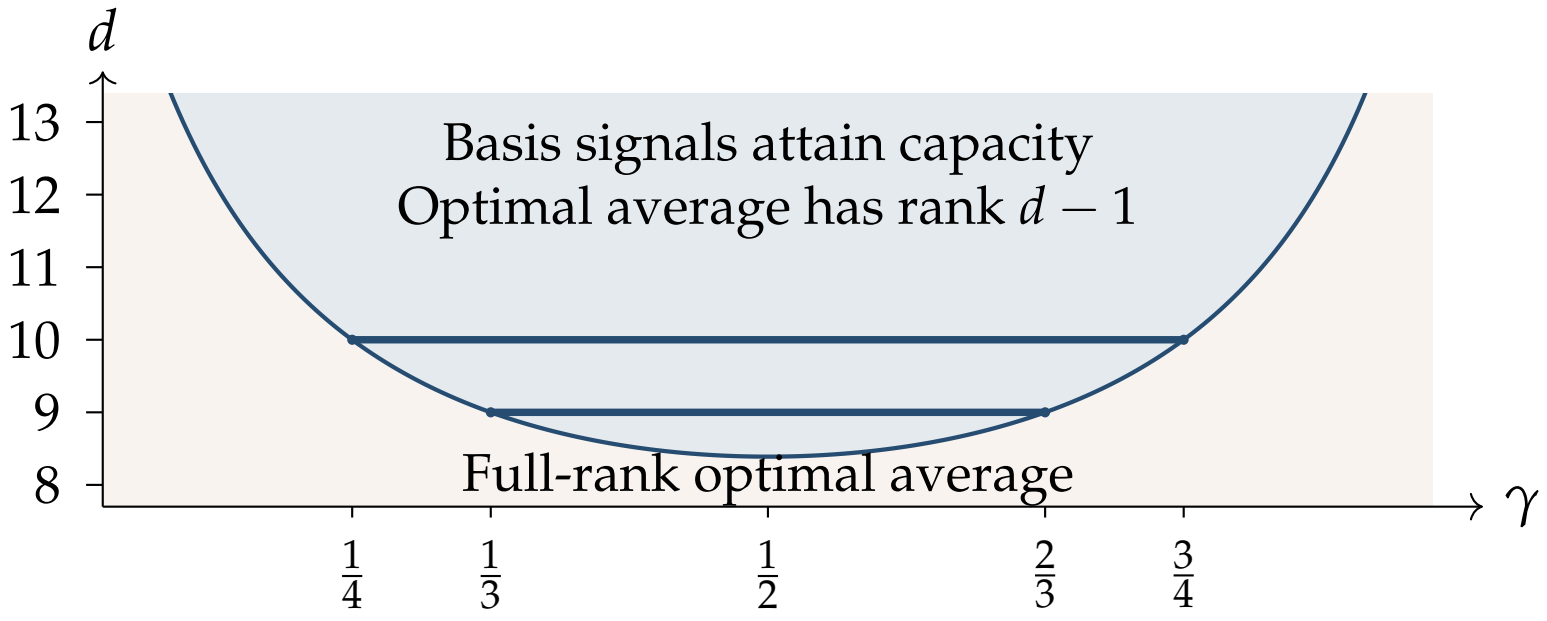

\mainheading{Finite bounds from semidefinite optimization}
Even when capacity is single-letter, one must still optimize over
input ensembles. We give a finite semidefinite program that bounds
this optimization from both sides. A feasible solution also specifies
an input ensemble. The method builds on certified convex-dual bounds
of Sutter \emph{et al.}\ \cite{SutterEtAl2016} and on the positive-
matrix decomposition and reference grid of Adesso--Fang
\cite[Appendix~I]{AdessoFang2026}. We combine these tools with a
uniform entropy approximation and a grid in any fixed dimension.
\label{sec:certificates-main}

Choose $\mathcal M_{A\to Q}$ to be either
$\mathcal N_{A\to B}$ or a complementary channel, and put
$k=\dim Q$. The two output entropies agree on pure inputs.
In this section $\delta>0$ denotes a reference approximation error;
it is unrelated to the formation defect used earlier. Choose full-rank
reference states
$\mathcal G=\{\tau_{j,Q}\}_{j=1}^g$ satisfying
\begin{equation}
 \min_jD(\omega_Q\Vert\tau_{j,Q})\le\delta
 \quad\text{for every state }\omega_Q,
 \qquad H_{j,A}=\mathcal M^\dagger(-\log_2\tau_{j,Q}).
 \label{csdp:main-grid}
\end{equation}
The identity $-\operatorname{Tr}(\omega_Q\log_2\tau_{j,Q})
=S(\omega_Q)+D(\omega_Q\Vert\tau_{j,Q})$ shows that the
smallest reference cross entropy approximates $S(\omega_Q)$ from
above within $\delta$. Signals assigned to the same reference are
grouped into one positive input matrix $X_{j,A}$. Its trace gives the
total probability assigned to that group.

The entropy of the average output is treated differently. For
$0\le x\le1$ and $0\le t<1$, set
$h_t(x)=x(1-x)/(1-t+tx)$. The identity
$-x\ln x=\int_0^1h_t(x)\,dt$ and monotonicity in $t$ give the
left-Riemann approximation, for an integer $J\ge1$,
\begin{equation}
 S_J(\sigma_B)=\frac1{J\ln2}\sum_{\ell=0}^{J-1}
     \operatorname{Tr}\bigl(h_{\ell/J}(\sigma_B)\bigr),
 \qquad
 0\le S(\sigma_B)-S_J(\sigma_B)\le\frac{d_B}{J\ln2}.
 \label{csdp:entropy-main}
\end{equation}
The scalar formula is applied to each eigenvalue of $\sigma_B$.
For the sampled values $t=\ell/J<1$, the matrix denominator is
positive definite even if $\sigma_B$ is singular. Schur complements
express the condition $z\le S_J(\sigma_B)$ by linear matrix
inequalities.

\begin{theorem}[Finite Holevo certificates]
\label{csdp:theorem-main}
Define
\begin{equation}
 P_{\mathcal G,J}(\mathcal N)=
 \max_{\substack{X_{j,A}\succeq0\\
                 \sum_j\operatorname{Tr}(X_{j,A})=1}}
 \left[S_J\!\left(\mathcal N\!\left(\sum_jX_{j,A}\right)\right)
       -\sum_j\operatorname{Tr}(H_{j,A}X_{j,A})\right].
 \label{csdp:main-program}
\end{equation}
This program has a finite semidefinite representation with attained
primal and dual optima. Its optimum, and any certified primal and
dual feasible values $p,d_{\rm u}$, obey
\begin{align}
 P_{\mathcal G,J}(\mathcal N)
 &\le\chi(\mathcal N)
 \le P_{\mathcal G,J}(\mathcal N)+\delta+\frac{d_B}{J\ln2},
 \label{csdp:main-bracket}\\
 p&\le\chi(\mathcal N)
 \le d_{\rm u}+\delta+\frac{d_B}{J\ln2}.
 \label{csdp:main-certified}
\end{align}
Every feasible collection of matrices $X_{j,A}$ specifies a pure-state ensemble
whose Holevo information is at least its objective value.
\end{theorem}

For the lower bound, decompose each $X_{j,A}$ spectrally. Its
eigenvalues and eigenvectors give signal probabilities and pure states.
Relative entropy is nonnegative, so the subtracted cross entropies
upper-bound the mean signal entropy. The actual ensemble therefore
achieves at least the program's objective. For the upper bound, group
an optimal pure ensemble according to the nearest references. This loses
at most $\delta$; replacing the remaining entropy by $S_J$ loses
at most $d_B/(J\ln2)$. \namedref{Section}{csdp:explicit-sdp-section}
gives the matrix inequalities and a strictly feasible point.
The program uses $g$ positive matrices of order $d_A$ and $J$
block inequalities of order $2d_B$, together with linear constraints.
The entropy reference system $Q$ can be chosen on whichever side
of the Stinespring output has the smaller dimension.

\begin{corollary}[Capacity certificates]
\label{csdp:capacity-corollary}
If $d_B\le2$ or an environment has dimension at most two, the same
bounds hold with $C(\mathcal N)$ in place of $\chi(\mathcal N)$.
This conclusion uses the universal-additivity theorems of
Adesso--Fang \cite[Theorem~5]{AdessoFang2026} and Goel
\cite[Theorem~1.3]{Goel2026}.
\end{corollary}
The same substitution is valid for any channel whose tensor-power
additivity has been established independently. The optimization alone
does not bound a general channel's regularization gain.

For each fixed $k$, the supplement constructs references with
\begin{equation}
 g=O_k\!\left(\delta^{-(k^2-1)/2}
                  \log^{k^2-1}\!\frac1\delta\right)
 \quad(\delta\downarrow0).
 \label{csdp:main-fixed-grid}
\end{equation}
The qubit grid and its exponent are due to Adesso--Fang. For a general
fixed $k$, first mix a small amount of the maximally mixed state into
the target state. Express its logarithm, after removing the trace,
in $k^2-1$ real coordinates. Unbiased rounding of these coordinates,
together with a Hessian bound for the log-partition function, gives
an error quadratic in the grid spacing. Choosing
$\delta\le\eta/2$ and $J\ge2d_B/(\eta\ln2)$ therefore gives
analytic error at most $\eta$. For fixed $k$, the total matrix
description size is polynomial in the input and output dimensions
and in $1/\eta$.

This bound concerns the matrix description, rather than the bit
complexity of a numerical implementation.
Numerical certificates must also account for coefficient enclosures,
primal--dual gaps, and feasibility errors. Sutter \emph{et al.}\
already handle singular outputs by perturbation and continuity;
the present Riemann bound supplies a direct uniform estimate.
More efficient entropy approximations are available through
Fawzi--Saunderson--Parrilo \cite{FawziSaundersonParrilo2019}.
The supplement also gives an operator upper certificate and reduces
the resulting alphabets to at most $d_B^2$ signals by an elementary
convex-hull argument. No faithful optimal input average is assumed.

\mainheading{Discussion}

The two explicit constructions separate optimal-signal geometry from
regularization. The channel $\mathcal N_{t,d}$ is universally additive,
but every optimal ensemble requires its prescribed nonorthogonal
alphabet. The masked channel has a unique orthogonal optimal alphabet,
but entangled inputs increase its Holevo information. Thus the
existence of an orthogonal optimal alphabet is neither necessary nor
sufficient for single-letter classical capacity. Quantum transmission
and the need for joint output measurements impose further, distinct
conditions.

Full rank of an optimal average gives more useful information. It
ensures that the contact vectors span every input direction. The
operator-square estimate then converts a small average formation
cost deficit into a bound on the channel gain. The fixed-dimensional
examples show what happens near the boundary of the state space:
the optimal average assigns arbitrarily small weight to a sector
that still supports a coding advantage. This explains both the
spectral dependence of the bound and the need to specify the full
input space. The result does not supply a method for computing
entanglement cost; it controls what a certified bound on that cost
would imply for the channel.

There is also a statement about the average state seen by the receiver.
\namedref{Section}{sec:centers} proves that every maximizer of
\namedeqref{Eq.}{main:cost-capacity} has the same output $\sigma_{\infty,B}$.
We call it the capacity-optimal output average. It may differ from
the one-use Holevo-optimal output average $\sigma_{\ast,B}$.
Nevertheless, for every $n$-use ensemble with Holevo information $I_n$
and output average $\Omega_{B^n}$,
\begin{equation}
 \begin{aligned}
 D(\Omega_{B^n}\Vert\sigma_{\infty,B}^{\otimes n})
 &\le nC(\mathcal N)-I_n,\\
 \mathbb E_T\|\Omega_{B_T}-\sigma_{\infty,B}^{\otimes r}\|_1^2
 &\le\frac{2\ln2\,r}{n}\bigl[nC(\mathcal N)-I_n\bigr].
 \end{aligned}
 \label{main:capacity-center-budget}
\end{equation}
Here $T$ is a uniformly sampled subset of $r$ output positions.
The first bound follows from the cost formula and entropy concavity;
the second uses quantum Shearer's inequality and Pinsker's inequality.
For fixed $r$, an ensemble sequence with $I_n/n\to C(\mathcal N)$
therefore has average outputs approaching $\sigma_{\infty,B}^{\otimes r}$
on sampled positions. A growing $r$ is allowed if
$r[C(\mathcal N)-I_n/n]\to0$. This statement concerns ensemble
averages, not individual codewords, and it does not imply convergence
of the full $n$-output state in trace norm. The supplement derives
corresponding bounds for codes with specified error, proves entropy-rate
consequences, and compares them with earlier output-average results
\cite{ChakrabortyEtAl2026Barycenter,AytekinEtAl2026}.

The same output state gives a precise criterion for exact finite
attainment. Suppose $\mathcal N$ is injective on Hermitian input
operators. Its maximizer $\rho_{\infty,A}$ in
\namedeqref{Eq.}{main:cost-capacity} is then unique. Put
$\omega_{\infty,BE}=V\rho_{\infty,A}V^\dagger$.
\namedref{Corollary}{fbr:injective} gives
\begin{equation}
 \chi(\mathcal N^{\otimes k})=kC(\mathcal N)
 \quad\Longleftrightarrow\quad
 \EF(\omega_\infty^{\otimes k})=k\EC(\omega_\infty).
 \label{main:injective-attainment}
\end{equation}
No full-rank assumption is needed. The state in this criterion
maximizes the cost expression; it need not maximize one-use Holevo
information. The criterion identifies the state equality required
for exact attainment, but does not construct a channel whose first
attaining block has two or three uses.

Exact nonattainment does not determine the entanglement depth
required to approach capacity. \namedref{Section}{depth:section}
compares input states that are products over groups of at most $k$
uses. The partition into groups may depend on the message. Under
the product Holevo-optimal-output assumption of
\namedref{Theorem}{depth:exact}, the supplement computes the associated
rate and shows that message-dependent partitions can outperform
every common partition with the same maximum group size. This
additional hypothesis concerns finite-block Holevo optima and is
not implied by the existence of $\sigma_{\infty,B}$ above.

The decay examples make these distinctions explicit in familiar
noise models. In dimensions nine and ten, a nonempty interval has
an optimal classical encoding supported entirely on the excited
subspace; part of that interval also has positive quantum capacity.
For recorded decay, the classical capacity can stay constant as the
survival parameter crosses the boundary from zero to positive
quantum capacity. The supplement also compares general ensembles
with the restriction that all signals have one common excitation
probability. Along an explicit family, the best restricted rate
tends to zero while the full classical capacity tends to one bit.
The improvement comes from using different excitation probabilities
within a single ensemble, without entangling different channel uses.

\namedref{Section}{dimension:section} treats a different family: relaxation
toward incompatible ground directions, with a retained output record
of the selected branch. When all branches have the same damping
strength, a weighted tight-frame condition and a common unbiased
ensemble give exact, universally additive classical capacities for
both the channel and its complement. Under these assumptions,
$Q(\mathcal F)=P(\mathcal F)=
\max\{0,C(\mathcal F)-C(\mathcal F^c)\}$.
Here $P$ is unassisted private classical capacity, with the environment
held by an eavesdropper. With unlimited preshared entanglement, the
classical capacity is
$C_{\mathrm{EA}}(\mathcal F)=\log_2d_A+C(\mathcal F)-C(\mathcal F^c)$.
These equalities follow from the stated frame and ensemble conditions,
branch-dependent degrading maps, and the established coding formulas
\cite{DevetakShor2005,Smith2008Private,BennettShorSmolinThapliyal2002}.
They apply to this recorded family and are not asserted for arbitrary
channels.

The semidefinite bounds address the remaining ensemble optimization
once additivity is known. A feasible primal point supplies an encoder;
a feasible dual point, together with the explicit approximation error,
bounds all one-use ensembles. The smaller Stinespring output dimension
controls the reference grid. More accurate matrix-logarithm
approximations may improve the precision dependence. For general
channels, an additional bound on the regularization gain is still
needed. The contact-state and output-average results describe what
such a bound must control, while keeping exact Holevo-block attainment
separate from finite-error decoding.

\paragraph*{Acknowledgments.---}
SD acknowledges funding through the National Quantum Mission of
the Department of Science and Technology, Government of India;
project support from the Foundation for QC Innovation (FQCI), the
DST-NQM T-Hub at IISc Bengaluru; and support from the Ministry of
Electronics and Information Technology (MeitY), Government of India,
under Grant No.~4(3)/2024-ITEA.

\paragraph*{Use of large language models.---}
Large language models assisted with mathematical derivations,
preparation of figures, and manuscript drafting. The author takes
full responsibility for the correctness of the results and the
integrity of this work.
\label{main:end}
\par\medskip
\noindent\rule{\textwidth}{0.4pt}\par\smallskip
\begingroup\small
\bibliographystyle{unsrtnat}
\bibliography{classical_capacity}
\endgroup
\par\bigskip
\phantomsection\label{supp:begin}
\begin{center}\large\bfseries Supplemental Material\end{center}
\nobreak
\begingroup\centering
\textbf{Classical capacity of quantum channels: Optimal signals and regularization}\\
{\small Siddhartha Das\\
International Institute of Information Technology Hyderabad,\\
Gachibowli 500032, Telangana, India\par}
\endgroup
\medskip

\setcounter{section}{0}
\setcounter{theorem}{0}
\setcounter{equation}{0}
\setcounter{figure}{0}
\renewcommand{\thesection}{S\arabic{section}}
\renewcommand{\theHsection}{supp.\arabic{section}}
\renewcommand{\thefigure}{S\arabic{figure}}
\renewcommand{\theHfigure}{supp.\arabic{figure}}
\numberwithin{equation}{section}
\numberwithin{theorem}{section}

\noindent\textbf{Contents of the Supplemental Material}
\par\smallskip
\begingroup\small
\noindent\hyperref[supp:preliminaries]{\ref*{supp:preliminaries}\quad Preliminaries}\dotfill\pageref{supp:preliminaries}\par
\noindent\hyperref[og:section]{\ref*{og:section}\quad Quantitative control from a faithful contact state}\dotfill\pageref{og:section}\par
\noindent\hyperref[bm:conditioning-section]{\ref*{bm:conditioning-section}\quad The necessity of spectral conditioning}\dotfill\pageref{bm:conditioning-section}\par
\noindent\hyperref[sg:section]{\ref*{sg:section}\quad A compulsory nonorthogonal alphabet}\dotfill\pageref{sg:section}\par
\noindent\hyperref[dimension:section]{\ref*{dimension:section}\quad Recorded relaxation toward different ground states}\dotfill\pageref{dimension:section}\par
\noindent\hyperref[new:finite-supplement]{\ref*{new:finite-supplement}\quad Finite-block regularization}\dotfill\pageref{new:finite-supplement}\par
\noindent\hyperref[depth:section]{\ref*{depth:section}\quad Entanglement depth and message-dependent partitions}\dotfill\pageref{depth:section}\par
\noindent\hyperref[sec:monitored-damping]{\ref*{sec:monitored-damping}\quad Optimal signaling for decay channels}\dotfill\pageref{sec:monitored-damping}\par
\noindent\hyperref[csdp:supplement]{\ref*{csdp:supplement}\quad Semidefinite bounds on Holevo information}\dotfill\pageref{csdp:supplement}\par
\noindent\hyperref[sec:centers]{\ref*{sec:centers}\quad The capacity-optimal output average}\dotfill\pageref{sec:centers}\par
\endgroup
\par\medskip
\section{Preliminaries}
\label{supp:preliminaries}

We first define the notation and state the results from the literature
that are used in the proofs. The subsequent sections treat contact
states, optimal alphabets, finite-block regularization, decay channels,
and semidefinite certificates. The final section studies the average
outputs of ensembles that approach capacity. All logarithms are base two
unless written as $\ln$.

Established results and their direct reformulations are stated as Facts,
with citations in their headings. We include their proofs when these
clarify an application or a later derivation.

\subsection{States, channels, and entropies}

A system label denotes a finite-dimensional Hilbert space, and
$d_A=\dim A$. A state $\rho_A$ is a positive semidefinite operator with
$\operatorname{Tr}(\rho_A)=1$. We write
$\pi_A=\mathbb{1}_A/d_A$ for the maximally mixed state. A pure state
may be specified by a unit vector $|\psi\rangle_A$ or by its projector
$\psi_A=|\psi\rangle\langle\psi|_A$. Whenever the vector notation is
suppressed, $\psi_A$ denotes the projector. Reduced states are obtained
by partial traces; for example,
$\rho_A=\operatorname{Tr}_B(\rho_{AB})$.
The support of a positive operator is the span of its eigenvectors with
nonzero eigenvalue. A state is \emph{faithful}, or full rank, if it is
positive definite on the specified Hilbert space. A state supported on
a proper subspace can be faithful on that subspace without being
faithful on the full system.

We use $X\succeq0$ for positive semidefiniteness, $X^\dagger$ for the
adjoint, and $\overline X$ for entrywise complex conjugation in a
specified basis. The identity operator is $\mathbb{1}_A$, and the
identity channel is $\id_A$. An isometry $V_{A\to BE}$ satisfies
$V^\dagger V=\mathbb{1}_A$. An asterisk in a subscript labels a
distinguished state or parameter, as in $\rho_{\ast,A}$; it does not
denote an adjoint or complex conjugation. The symbols
$\beta$, $\gamma$, $\eta$, and $\zeta$ denote scalars.
The real vector spaces of Hermitian and traceless Hermitian operators
on $A$ are denoted by $\Herm(A)$ and $\Herm_0(A)$, respectively.
The notation $\operatorname{conv}$ denotes the convex hull.
The trace, Hilbert--Schmidt, and operator norms are
\[
 \|X\|_1=\operatorname{Tr}(\sqrt{X^\dagger X}),\qquad
 \|X\|_2=\sqrt{\operatorname{Tr}(X^\dagger X)},\qquad
 \|X\|_\infty=\text{largest singular value of }X.
\]
The Hilbert--Schmidt inner product is
$\langle X,Y\rangle=\operatorname{Tr}(X^\dagger Y)$.

For a probability distribution $p=(p_x)_x$ and a state $\rho_A$, the
Shannon entropy, von Neumann entropy, and binary entropy are
\begin{align}
 H(p)&=-\sum_xp_x\log_2p_x,\\
 S(\rho_A)&=-\operatorname{Tr}(\rho_A\log_2\rho_A),\\
 h_2(t)&=-t\log_2t-(1-t)\log_2(1-t),\qquad0\leq t\leq1.
\end{align}
We use the convention $0\log_2 0=0$. We also write
$H(p_1,\ldots,p_m)$ when listing the probabilities directly.
For an unnormalized positive operator, the expression
$S(X)=-\operatorname{Tr}(X\log_2X)$ is used only when stated explicitly.
The quantum relative entropy is
\begin{equation}
 D(\rho_A\Vert\sigma_A)
 =\operatorname{Tr}\!\left(\rho_A[\log_2\rho_A-\log_2\sigma_A]\right)
\end{equation}
when $\supp(\rho_A)\subseteq\supp(\sigma_A)$, and is $+\infty$
otherwise. For a bipartite state, the mutual information and conditional
entropy are
\[
 I(A:B)_\rho=S(\rho_A)+S(\rho_B)-S(\rho_{AB}),\qquad
 S(A\mid B)_\rho=S(\rho_{AB})-S(\rho_B).
\]
The conditional mutual information is
$I(A:C\mid B)_\rho=S(\rho_{AB})+S(\rho_{BC})-S(\rho_B)-S(\rho_{ABC})$.
For classical variables, $H(X\mid Y)=H(X,Y)-H(Y)$ and
$I(X:Y)=H(X)+H(Y)-H(X,Y)$.
The quantum Pinsker inequality, in bits, reads
$\frac{1}{2\ln2}\|\rho-\sigma\|_1^2\le D(\rho\Vert\sigma)$.
We use nonnegativity and data processing of relative entropy, strict
concavity of the von Neumann entropy, and subadditivity of entropy.
These standard facts are reviewed in Ref.~\cite{Watrous2018}.

A quantum channel $\mathcal N_{A\to B}$ is a completely positive,
trace-preserving linear map. Its adjoint is determined by
\begin{equation}
 \operatorname{Tr}(\mathcal N(X_A)Y_B)
 =\operatorname{Tr}(X_A\mathcal N^\dagger(Y_B)).
\end{equation}
A Kraus representation has the form
$\mathcal N(X_A)=\sum_jK_jX_AK_j^\dagger$, where
$\sum_jK_j^\dagger K_j=\mathbb{1}_A$.
The minimum number of Kraus operators equals the dimension of a minimal
Stinespring environment. The Stinespring isometry and complementary
channel are defined in \namedeqref{Eq.}{main:stinespring}.
For a linear map $\mathcal L_{A\to B}$, the diamond norm is
\[
 \|\mathcal L\|_\diamond=
 \sup_{\|X_{RA}\|_1=1}
 \|(\id_R\otimes\mathcal L)(X_{RA})\|_1,
 \qquad d_R=d_A.
\]
The normalized Choi state is
$J_{RB}=(\id_R\otimes\mathcal N_{A\to B})(\Phi_{RA})$, where
$|\Phi\rangle_{RA}=d_A^{-1/2}\sum_i|i\rangle_R|i\rangle_A$.
All channel outputs are supported on
$\supp(\mathcal N(\mathbb{1}_A))$. We call this the \emph{effective
output support}. Restricting the output space to this support does not
change the channel's information quantities.

\subsection{Holevo information and entanglement of formation}

An input ensemble $\mathcal E=\{p_x,\rho_{x,A}\}$ has average
$\overline\rho_A=\sum_xp_x\rho_{x,A}$. Its output Holevo information is
\begin{equation}
 \chi(\mathcal N,\mathcal E)
 =S(\mathcal N(\overline\rho_A))
  -\sum_xp_xS(\mathcal N(\rho_{x,A})).
\end{equation}
Replacing each mixed signal by a pure-state decomposition preserves the
average and cannot decrease the Holevo information. In finite dimensions,
compactness and convex-hull reduction ensure that a finite pure-state
ensemble attains the optimum. If the average input is fixed to $\rho_A$,
the optimum is
\begin{equation}
 \chi_{\mathcal N}(\rho_A)=S(\mathcal N(\rho_A))-
 \min_{\rho_A=\sum_xp_x\psi_{x,A}}
       \sum_xp_xS(\mathcal N(\psi_{x,A})).
 \label{supp:constrained-chi}
\end{equation}
The minimum is over pure-state decompositions of $\rho_A$. It is the
convex roof of pure-state output entropy: the largest convex function
that agrees with output entropy on pure states. Thus
$\chi_{\mathcal N}$ is concave. If $\mathcal N$ is injective, distinct
inputs have distinct outputs, and strict concavity of output entropy
makes $\chi_{\mathcal N}$ strictly concave.

Throughout this article, $C$ denotes the unassisted classical capacity:
the parties share no entanglement and have no feedback or auxiliary
communication. Product input codewords with collective output measurements
achieve $\chi$; allowing entanglement across input uses gives the
regularization in \namedeqref{Eq.}{main:capacity}
\cite{Holevo1998,SchumacherWestmoreland1997}.
A single-letter formula determines this asymptotic rate from a one-use
optimization. Reliable communication still requires a sequence of long
classical codes. Universal Holevo additivity is sufficient for a
single-letter capacity formula, but is a stronger property.
Product ensembles give
$\chi(\mathcal N^{\otimes(n+k)})\ge
\chi(\mathcal N^{\otimes n})+\chi(\mathcal N^{\otimes k})$,
while $\chi(\mathcal N^{\otimes n})\le n\log_2d_B$.
Fekete's lemma therefore identifies the limit in
\namedeqref{Eq.}{main:capacity} with the supremum over finite block sizes.

For a bipartite state $\omega_{BE}$, entanglement of formation is
\begin{equation}
 \EF(\omega_{BE})=
 \min_{\omega_{BE}=\sum_xp_x\psi_{x,BE}}
       \sum_xp_xS(\psi_{x,B}),
 \qquad \psi_{x,B}=\operatorname{Tr}_E(\psi_{x,BE}),
 \label{found:formation-definition}
\end{equation}
where every $\psi_{x,BE}$ is pure
\cite{BennettDiVincenzoSmolinWootters1996}.
Ordinary entanglement cost $\EC$ is the infimum asymptotic number of
Bell pairs per target copy needed for preparation by local operations
and classical communication (LOCC), with error tending to zero.
If $\Phi_2$ is a maximally entangled two-qubit state, this definition is
\begin{equation}
 \EC(\omega_{BE})=\inf\left\{R\ge0:\ \exists\,\Lambda_n\text{ LOCC},\quad
 \left\|\Lambda_n(\Phi_2^{\otimes\lceil nR\rceil})-
            \omega_{BE}^{\otimes n}\right\|_1\longrightarrow0\right\}.
 \label{found:cost-operational}
\end{equation}
The two parties hold $B$ and $E$, respectively. Hayden, Horodecki, and
Terhal proved that this operational cost equals regularized formation
\cite{HaydenHorodeckiTerhal2001}:
\[
 \EC(\omega_{BE})=\lim_{n\to\infty}\frac1n
       \EF(\omega_{BE}^{\otimes n})
       =\inf_{n\ge1}\frac1n\EF(\omega_{BE}^{\otimes n}).
\]

The constrained Matsumoto--Shimono--Winter identity,
\namedeqref{Eq.}{main:msw}, follows directly from the support of a Stinespring
state \cite{MSW2004}. Every positive-weight vector in a decomposition
of $V\rho_AV^\dagger$ lies in the range of $V$: its squared projection
onto the orthogonal complement must vanish because the average has
zero weight there. Applying $V^\dagger$ therefore gives a bijection
between its pure-state decompositions and those of $\rho_A$.
The entanglement entropy of each dilation vector equals its channel
output entropy, which proves the identity by minimization.

Adesso--Fang and Goel prove strong superadditivity of $\EF$ when one
local system of one marginal is a qubit \cite{AdessoFang2026,Goel2026}.
Combined with the MSW identity, this gives universal Holevo additivity
for channels with qubit output and for channels that admit an
environment of dimension at most two. The entropy-compression and
norm-compression approaches are developed in
Refs.~\cite{AdessoFang2026,Goel2026,AudenaertNormCompression2008,Vuong2026}.
We use these established theorems where their hypotheses hold.
An equality between unrestricted Holevo maxima alone would not justify
a strong-superadditivity inequality for a prescribed input state.

\subsection{Quantum capacity and channel classes}

The unassisted quantum capacity $Q(\mathcal N)$ is the supremum rate
of qubits that can be transmitted with error tending to zero, without
preshared entanglement or auxiliary communication. Equivalently, the
codes asymptotically preserve entanglement with a reference system.

The coherent information at an input $\rho_A$ is
$I_{\mathrm c}(\rho_A,\mathcal N)
=S(\mathcal N(\rho_A))-S(\mathcal N^c(\rho_A))$.
A positive value certifies positive unassisted quantum capacity
\cite{Devetak2005}. A channel is \emph{degradable} if its complementary
channel can be obtained by output processing,
$\mathcal N^c=\mathcal T\circ\mathcal N$, for a channel $\mathcal T$.
It is \emph{antidegradable} if
$\mathcal N=\mathcal T\circ\mathcal N^c$.
Degradable channels have a single-letter quantum-capacity formula
\cite{DevetakShor2005}; antidegradable channels have zero quantum capacity.
A channel is \emph{entanglement breaking} if applying it to one part of
any bipartite state gives a separable state. A \emph{Hadamard channel}
has an entanglement-breaking complementary channel.

\subsection{The entanglement-cost expression for capacity}
\label{found:input-functions}

Fix a Stinespring isometry and define
$\omega_{BE}(\rho_A)=V\rho_AV^\dagger$ and
$K_{\mathcal N}(\rho_A)=S(\mathcal N(\rho_A))-\EC(\omega_{BE}(\rho_A))$.
Entanglement cost is convex, is monotone under LOCC, and satisfies
$\EC(\omega^{\otimes n})=n\EC(\omega)$.
This last property is weak additivity: it concerns repeated copies of
one state and does not imply additivity for products of different
states. Finite-dimensional continuity of $\EC$
\cite[Corollary~4]{Winter2016} ensures that $K_{\mathcal N}$ attains
a maximum on the compact input state space.

\begin{fact}[The marginal cost bound
{\cite{MRS2026,Schmitt2026,WyderkaEtAl2026,ParentinGanardi2026}}]
\label{found:marginal}
Let $\Omega_{B_1B_2E_1E_2}$ be any state, with pair marginals
$\Omega_{B_1E_1}$ and $\Omega_{B_2E_2}$. Then
\begin{equation}
 \EC(B_1B_2:E_1E_2)_\Omega
 \ge\EC(B_1B_2:E_1E_2)_{\Omega_{B_1E_1}\otimes\Omega_{B_2E_2}}.
 \label{eq:marginal}
\end{equation}
The notation displays the bipartition used to evaluate the cost.
The right side is the cost of the product of the two marginals, not
the sum of their separate costs. For a state $\Omega_{B^nE^n}$ on
$n$ copies of the same pair of systems, one also has
\begin{equation}
 \EC(B^n:E^n)_\Omega\ge
 n\EC\!\left(\frac1n\sum_{i=1}^n\Omega_{B_iE_i}\right).
 \label{eq:average-marginal}
\end{equation}
The marginals in the average are identified with states on a single
copy of $BE$.
\end{fact}
\begin{proof}[Derivation of the averaged form]
The product-marginal inequality is the prior result in
Ref.~\cite[Theorem~2.2]{MRS2026} and
Ref.~\cite[Theorem~1.1]{Schmitt2026}. Independent proofs are given in
Ref.~\cite[Corollary~4]{WyderkaEtAl2026} and
Ref.~\cite[Eq.~(32) and Corollary~S3.17]{ParentinGanardi2026};
we use the ordinary LOCC case.
Apply the same uniformly random permutation to the $B$ and $E$
registers. This is an LOCC operation, so it cannot increase the cost.
Every pair marginal of the resulting state is
$\overline\omega_{BE}=n^{-1}\sum_i\Omega_{B_iE_i}$.
Repeated use of \namedeqref{Eq.}{eq:marginal} gives a lower bound by
$\EC(\overline\omega_{BE}^{\otimes n})=n\EC(\overline\omega_{BE})$.
This proves \namedeqref{Eq.}{eq:average-marginal}, also stated in
Ref.~\cite[Corollary~3.5]{MRS2026} and
Ref.~\cite[Corollary~4]{WyderkaEtAl2026}.
\end{proof}

\begin{fact}[Schmitt's variational formula
{\cite[Theorem~2.1]{Schmitt2026}}]
\label{found:capacity}
For every finite-dimensional channel,
\begin{equation}
 C(\mathcal N)=\max_{\rho_A}K_{\mathcal N}(\rho_A).
 \label{eq:capacity-cost}
\end{equation}
\end{fact}
\begin{proof}
This is Ref.~\cite[Theorem~2.1]{Schmitt2026}. We include its short
derivation to make the dependence on the marginal bound explicit.
For a block average $\rho_{A^n}$, put
$\overline\rho_A=n^{-1}\sum_i\rho_{A_i}$ and
$\Omega_{B^nE^n}=V^{\otimes n}\rho_{A^n}V^{\dagger\otimes n}$.
The MSW identity, $\EF\ge\EC$, and subadditivity and concavity of
output entropy give the first inequality below; the averaged marginal
bound gives the second:
\begin{equation}
 \chi_{\mathcal N^{\otimes n}}(\rho_{A^n})
 \le nS(\mathcal N(\overline\rho_A))-\EC(\Omega_{B^nE^n})
 \le nK_{\mathcal N}(\overline\rho_A).
\end{equation}
After optimization and division by $n$, the regularized Holevo formula
gives $C(\mathcal N)\le\max_\rho K_{\mathcal N}(\rho)$.
For the converse, constrain the block average to $\rho_A^{\otimes n}$:
\begin{equation}
 \frac1n\chi(\mathcal N^{\otimes n})
 \ge S(\mathcal N(\rho_A))-
       \frac1n\EF(\omega_{BE}(\rho_A)^{\otimes n})
 \longrightarrow K_{\mathcal N}(\rho_A).
\end{equation}
Taking the limit and maximizing over $\rho_A$ proves the reverse
inequality.
\end{proof}

\namedeqref{Equation}{eq:capacity-cost} reduces the outer optimization to a
single input state. Its objective still contains the regularized state
quantity $\EC$. We use this formula for the asymptotic supporting-operator
bound and for the capacity-optimal output average. The finite-block
contact criterion and its zero-gap consequence also admit proofs that
use only the ordinary formation convex roof and the standard
regularizations of $\chi$ and $\EF$.

\section{Quantitative control from a faithful contact state}
\label{og:section}

For this section fix a channel $\mathcal N_{A\to B}$ and its
Stinespring isometry $V_{A\to BE}$. We write
\[
 f(\rho_A)=\EF(V\rho_AV^\dagger),\qquad
 e(\rho_A)=\EC(V\rho_AV^\dagger),\qquad
 K(\rho_A)=S(\mathcal N(\rho_A))-e(\rho_A).
\]
The bipartition is $B:E$, or $B^n:E^n$ for $n$ copies.
\namedref{Section}{supp:preliminaries} establishes the required identities:
$\chi_{\mathcal N}(\rho)=S(\mathcal N(\rho))-f(\rho)$ and
$C(\mathcal N)=\max_\rho K(\rho)$. We have $e\le f$, with equality
to output entropy on pure inputs. Put $R=\chi(\mathcal N)$ and
$\Delta=C(\mathcal N)-R$.

\subsection{The information-radius contact set}

Let $\sigma_{\ast,B}$ be the output average of a Holevo-optimal ensemble.
This output state is unique even when the optimal input average is not
\cite{SchumacherWestmoreland2001,Shirokov2005Optimal}.
In this section, restrict $B$ to
$\supp(\mathcal N(\mathbb{1}_A))$. The information-radius property
gives $D(\mathcal N(\rho_A)\Vert\sigma_{\ast,B})\le R$ for every input
state. This finite bound forces $\sigma_{\ast,B}$ to be faithful on the
effective output support: an output with weight outside its support
would have infinite relative entropy.
We suppress the system labels when their meaning is fixed and define
\begin{equation}
 H=-\mathcal N^\dagger(\log_2\sigma_\ast)-R\mathbb{1}_A,\qquad
 \mathcal L=\operatorname{conv}\{
 \psi\text{ pure}:D(\mathcal N(\psi)\Vert\sigma_\ast)=R\}.
 \label{og:contact-def}
\end{equation}
A pure state in the defining set saturates the information-radius
inequality; we call it a \emph{pure contact state}. A \emph{contact state}
is any state in their convex hull $\mathcal L$. This is Shirokov's
optimal set $\mathcal A_C$
\cite[Definition~1 and Proposition~3]{Shirokov2005Optimal}.
An optimal average belongs to $\mathcal L$, but a state in $\mathcal L$
need not itself be an optimal average. This distinction matters for
the lower bounds below.

\subsection{An affine lower bound and the zero-gap criterion}

\begin{fact}[The affine lower bound determined by the Holevo center
{\cite[Definition~1 and Proposition~3]{Shirokov2005Optimal}}]
\label{og:rigidity}
For every input state $\rho_A$,
\begin{equation}
 \begin{aligned}
 f(\rho_A)&\ge\Tr(H\rho_A),\\
 \mathcal L&=\{\rho_A:f(\rho_A)=\Tr(H\rho_A)\},\\
 K(\rho_A)-R&=\Tr(H\rho_A)-e(\rho_A)
                 -D(\mathcal N(\rho_A)\Vert\sigma_{\ast,B}).
 \end{aligned}
 \label{og:plane}
\end{equation}
The first two relations express the known contact-set characterization
in the present notation. The final identity follows by expanding the
relative entropy and using the definition of $K$.
\end{fact}
\begin{proof}
Rearranging the information-radius inequality gives
$S(\mathcal N(\rho_A))\ge\Tr(H\rho_A)$.
Apply this inequality to every pure state in a decomposition of
$\rho_A$, then minimize the average output entropy. This proves
$f(\rho_A)\ge\Tr(H\rho_A)$.
A minimizing decomposition exists in finite dimensions. Equality holds
if and only if every state with positive weight in such a decomposition
saturates the radius inequality. This proves the description of
$\mathcal L$. Expanding the relative entropy proves the final identity.
\end{proof}

\begin{proposition}[A global criterion for single-letter capacity]
\label{og:global-plane}
Define the formation defect $d(\rho)=f(\rho)-e(\rho)$ and the
nonnegative difference $a(\rho)=f(\rho)-\Tr(H\rho)$. Then
\begin{equation}
 \Delta=\max_\rho\{d(\rho)-a(\rho)
                    -D(\mathcal N(\rho)\Vert\sigma_\ast)\}.
 \label{og:three-defects}
\end{equation}
For every finite-dimensional channel,
\begin{equation}
 C(\mathcal N)=R
 \quad\Longleftrightarrow\quad
 e(\rho)\ge\Tr(H\rho)\quad\hbox{for every input state }\rho.
 \label{og:global-plane-criterion}
\end{equation}
Thus single-letter capacity holds exactly when the same affine
functional is a lower bound for $e$ on the entire input state space.
Equivalently, $d(\rho)\le a(\rho)$ for every input state.
The relative-entropy term is required to evaluate the gap through
\namedeqref{Eq.}{og:three-defects}. It is absent from the zero-gap condition
because a violation of the affine lower bound can be mixed with an
optimal average to produce a positive capacity gain.
More precisely, for any input state $\tau_A$, put
$g(\tau_A)=\Tr(H\tau_A)-e(\tau_A)$. Then
\begin{equation}
 \Delta\ge\max_{0\le u\le1}
 \left\{u g(\tau_A)-
 D\bigl((1-u)\sigma_\ast+u\mathcal N(\tau_A)\Vert\sigma_\ast\bigr)\right\}.
 \label{og:mixing-witness}
\end{equation}
In particular, $g(\tau_A)>0$ implies $C(\mathcal N)>R$. If $\tau_A\in\mathcal L$,
this hypothesis is exactly $f(\tau_A)>e(\tau_A)$, even when $\tau_A$ is
not a Holevo-optimal average.
\end{proposition}
\begin{proof}
Combine \namedeqref{Eq.}{og:plane} with the capacity formula
\eqref{eq:capacity-cost} to obtain \namedeqref{Eq.}{og:three-defects}.
If $e(\rho)\ge\Tr(H\rho)$ for every input, then
$K(\rho)\le R$ for every input, so $C(\mathcal N)=R$.
For the converse, suppose $g(\tau_A)>0$ at some state $\tau_A$.
Choose a Holevo-optimal average $\rho_{\ast,A}$ and set
$\rho_{u,A}=(1-u)\rho_{\ast,A}+u\tau_A$.
Convexity of $e$ makes $g$ concave. Since
$g(\rho_{\ast,A})=f(\rho_{\ast,A})-e(\rho_{\ast,A})\ge0$,
we have $g(\rho_{u,A})\ge ug(\tau_A)$.
Its output is $(1-u)\sigma_\ast+u\mathcal N(\tau_A)$, so
\namedeqref{Eq.}{og:plane} gives \namedeqref{Eq.}{og:mixing-witness}.
To estimate the last term, put $X=\mathcal N(\tau_A)-\sigma_\ast$.
Since $\sigma_\ast$ is faithful, $D(\sigma_\ast+uX\Vert\sigma_\ast)$ is twice
continuously differentiable near $u=0$. Its value and first derivative
vanish there; the derivative is $\Tr(X)/\ln2=0$. Hence
$D(\sigma_\ast+uX\Vert\sigma_\ast)=O(u^2)$ as $u\downarrow0$.
The positive linear term $ug(\tau_A)$ therefore dominates for sufficiently
small $u>0$, proving $C(\mathcal N)>R$.
\end{proof}

\subsection{Quantitative control from one faithful contact state}
\label{geo:section}

The proof compares the affine lower bound $\Tr(H\rho)$ with an
affine supporting functional for entanglement cost. Their difference
is represented by a Hermitian operator. The following lemma bounds
its largest eigenvalue using its average over contact states.
Faithfulness supplies a lower bound on its second moment. This is
where the smallest input eigenvalue enters the estimate.
The individual signal outputs may be singular, and the contact
projectors need not span the full operator space.

To state both the one-use and finite-block bounds, define the following
function for $0<a\leq1$, $k\geq1$, $R\geq0$, and $z\geq0$:
\begin{align}
 \epsilon_s&=2k\log_2(1+2^{-s}), & c_s&=2k(R+s),\\
 \mathfrak q_{a,k,R}(z)
 &=\inf_{s\geq0}\frac1{2a}\left[z+\epsilon_s+
 \sqrt{(z+\epsilon_s)^2+
 4a\bigl[c_s(z+\epsilon_s)-\epsilon_s z\bigr]}\right].
 \label{qg:modulus}
\end{align}
This expression is real and nonnegative. Indeed,
$(z+\epsilon_s)^2-4a\epsilon_s z\ge(z-\epsilon_s)^2$ because
$a\le1$, and $c_s\ge0$.
At $z=0$, taking $s\to\infty$ gives
$\mathfrak q_{a,k,R}(0)=0$, since $\epsilon_s$ and $s\epsilon_s$
both tend to zero.

\begin{lemma}[Square estimate for supporting operators]
\label{geo:square}
Let $\rho=\sum_jp_j\psi_j\succeq a\mathbb{1}_A$ be a state on $A$,
where $\psi_j=|u_j\rangle\langle u_j|$ and every $p_j$ is positive.
Let $T$ be Hermitian, assume
$z_j=\langle u_j|T|u_j\rangle\ge0$, and put $z=\Tr(\rho T)$.
Suppose that, for every $j$ and every unit vector $|\phi\rangle_A$,
\begin{equation}
 \langle\phi|T|\phi\rangle
 \geq-2k\{tR+h_2(t)\},
 \qquad t=1-|\langle u_j|\phi\rangle|^2\in[0,1].
 \label{geo:slack-hypothesis}
\end{equation}
Then
\begin{equation}
 \lambda_{\max}(T)\leq\mathfrak q_{a,k,R}(z).
 \label{geo:operator-estimate}
\end{equation}
For $0<z\leq2k$ one also has
\begin{equation}
 \lambda_{\max}(T)
 \leq\frac{2z}{a}
 +2\sqrt{\frac{kz}{a}
       \left[R+\log_2\!\left(\frac{2k}{z\ln2}\right)\right]}.
 \label{geo:operator-simple}
\end{equation}
In particular, if $0<z\leq a$, then
\begin{equation}
 \lambda_{\max}(T)
 \leq\frac4{\sqrt a}
 \sqrt{kz\left[R+\log_2\!\left(\frac{2k}{z\ln2}\right)\right]}.
 \label{geo:operator-small}
\end{equation}
\end{lemma}

\begin{proof}
The binary entropy variational inequality is
\begin{equation}
 h_2(t)\leq st+\log_2(1+2^{-s}),\qquad 0\leq t\leq1,
 \quad s\geq0.
 \label{geo:binary-dual}
\end{equation}
It follows, for example, from nonnegativity of the binary relative
entropy to the probability distribution proportional to $(1,2^{-s})$.
Combining it with \eqref{geo:slack-hypothesis} gives the operator inequality
\begin{equation}
 B_j:=T+\epsilon_s\mathbb{1}+c_s(\mathbb{1}-\psi_j)\succeq0.
 \label{geo:positive-majorant}
\end{equation}
Put $\nu=\lambda_{\max}(T)$. Since $z=\Tr(\rho T)\ge0$, one has
$\nu\ge0$. Furthermore,
$B_j\preceq(\nu+\epsilon_s+c_s)\mathbb{1}$, and consequently
$B_j^2\preceq(\nu+\epsilon_s+c_s)B_j$.  Since
$B_ju_j=(T+\epsilon_s\mathbb{1})u_j$, evaluation at $u_j$ gives
\[
 \langle u_j|T^2|u_j\rangle+2\epsilon_s z_j+\epsilon_s^2
 \leq(\nu+\epsilon_s+c_s)(z_j+\epsilon_s).
\]
Averaging over $j$ and simplifying proves
\begin{equation}
 \Tr(\rho T^2)
 \leq(\nu+c_s)(z+\epsilon_s)-\epsilon_s z.
 \label{geo:square-average}
\end{equation}
On the other hand,
$\Tr(\rho T^2)\geq a\Tr(T^2)\geq a\nu^2$.
Thus
\[
 a\nu^2-(z+\epsilon_s)\nu
 -c_s(z+\epsilon_s)+\epsilon_s z\leq0.
\]
Solving this quadratic inequality for $\nu$ and then minimizing over
$s$ proves \namedeqref{Eq.}{geo:operator-estimate}.
The conclusion bounds the largest eigenvalue of $T$; it need not bound
the absolute value of its most negative eigenvalue. We therefore do
not replace $\lambda_{\max}(T)$ by $\|T\|_\infty$.

If $0<z\leq2k$, choose
\[
 s=s_z:=\log_2\!\left(\frac1{2^{z/(2k)}-1}\right)\geq0,
 \qquad \epsilon_{s_z}=z.
\]
The exact root is then
\begin{equation}
 \nu\leq\frac1a\left[z+\sqrt{(1-a)z^2+2ac_{s_z}z}\right].
 \label{geo:chosen-root}
\end{equation}
Using $2^x-1\geq x\ln2$, we have
$s_z\leq\log_2(2k/(z\ln2))$.  The inequalities
$\sqrt{x+y}\leq\sqrt x+\sqrt y$ and
$1+\sqrt{1-a}\leq2$ now prove \eqref{geo:operator-simple}.
If $z\leq a$, put
$L=R+\log_2(2k/(z\ln2))>1$.  Then $z/a\leq1\leq kL$,
so $z/a\leq\sqrt{kzL/a}$, which proves
\eqref{geo:operator-small}.
\end{proof}

\paragraph{Entropy slack at product contact vectors.}

Let $R=\chi(\mathcal N)$, let $\sigma_\ast$ be the one-use Holevo center,
and use the contact plane
\[
 H=-\mathcal N^\dagger(\log_2\sigma_\ast)-R\mathbb{1},
 \qquad
 r(\rho)=S(\mathcal N(\rho))-\Tr(H\rho)
        =R-D(\mathcal N(\rho)\|\sigma_\ast).
\]
The radius inequality gives $0\leq r\leq R$.  For a contact vector
$u$, a phase-flip pinching gives
\begin{equation}
 r(\rho)\leq2\{qR+h_2(q)\},
 \qquad q=1-\langle u|\rho|u\rangle,
 \qquad 0\leq q\leq1.
 \label{geo:all-overlaps}
\end{equation}
If $q=0$, then $\rho=|u\rangle\langle u|$ and the bound is immediate.
Otherwise define $Z=2|u\rangle\langle u|-\mathbb{1}$. Pinching onto
the contact ray and its orthogonal complement gives
\[
 \frac12(\rho+Z\rho Z)=(1-q)|u\rangle\langle u|+q\tau_{\perp,A},
\]
where $\tau_{\perp,A}$ is a state on the orthogonal complement.
The entropy of a binary mixture is at most the average entropy plus
$h_2(q)$. Since $r(|u\rangle\langle u|)=0$ and $r(\tau_{\perp,A})\le R$,
this gives $r(\frac12(\rho+Z\rho Z))\le qR+h_2(q)$.
Concavity of $r$ and $r(Z\rho Z)\ge0$ also give
$r(\frac12(\rho+Z\rho Z))\ge\frac12r(\rho)$.
Combining the two bounds proves \namedeqref{Eq.}{geo:all-overlaps} for the
full interval $0\le q\le1$. No monotonicity assumption on $h_2$ is
needed.

For a product $U=u_1\otimes\cdots\otimes u_k$ of contact vectors,
put $H_k=\sum_iH^{(i)}$, where $H^{(i)}$ acts on $A_i$ and is the
identity on the remaining tensor factors. Define
$r_k(\phi)=S(\mathcal N^{\otimes k}(\phi))-\Tr(H_k\phi)$.
For any pure input projector $\phi$ and
$t=1-\langle U|\phi|U\rangle$, one has
\begin{equation}
 r_k(\phi)\leq2k\{tR+h_2(t)\},\qquad 0\leq t\leq1.
 \label{geo:all-block-overlaps}
\end{equation}
For $t\leq1/2$ the marginal pinching bound applies: the $i$-th
marginal has infidelity $q_i\leq t$, output entropy is subadditive,
and $qR+h_2(q)$ is increasing on $[0,1/2]$.  For $t\geq1/2$,
output subadditivity and $r\leq R$ give $r_k(\phi)\leq kR\leq2ktR$.
These two cases prove the upper bound for every overlap and hence
supply the operator inequality required below.
The product state $\sigma_{\ast,B}^{\otimes k}$ is used only as a reference;
it need not be the Holevo-optimal output average of the block channel.
Accordingly, $r_k$ can be negative. The argument uses only its upper
bound and never assumes that it is nonnegative.

\begin{theorem}[Quantitative faithful-contact reduction]
\label{geo:capacity}
Let $\rho_{0,A}$ be a faithful state in the one-use contact set
$\mathcal L$. Write $\rho_0=\rho_{0,A}$ and put
$\mu_0=\lambda_{\min}(\rho_0)$,
$\omega_0=V\rho_0V^\dagger$, and $R=\chi(\mathcal N)$.
For
\[
 \delta=\EF(\omega_0)-\EC(\omega_0),\qquad
 \Delta=C(\mathcal N)-R,
\]
both quantities are nonnegative, and one has
\begin{equation}
 0\leq\Delta\leq\mathfrak q_{\mu_0,1,R}(\delta).
 \label{geo:capacity-asymptotic}
\end{equation}
For $0<\delta\leq2$ this implies
\begin{equation}
 \Delta\leq\frac{2\delta}{\mu_0}
 +2\sqrt{\frac{\delta}{\mu_0}
    \left[R+\log_2\!\left(\frac2{\delta\ln2}\right)\right]}.
 \label{geo:capacity-explicit}
\end{equation}
For $0<\delta\leq \mu_0$ it simplifies to
\begin{equation}
 \boxed{\displaystyle
 \Delta\leq\frac4{\sqrt{\mu_0}}
 \sqrt{\delta\left[R+\log_2\!\left(\frac2{\delta\ln2}\right)\right]}.}
 \label{geo:capacity-small}
\end{equation}

At finite blocklength, define
\[
 \delta_n=n\EF(\omega_0)-\EF(\omega_0^{\otimes n}),\qquad
 \Delta_n=\chi(\mathcal N^{\otimes n})-nR.
\]
Then
\begin{equation}
 0\leq\Delta_n\leq\mathfrak q_{\mu_0^n,n,R}(\delta_n).
 \label{geo:capacity-finite}
\end{equation}
For $0<\delta_n\leq2n$,
\begin{equation}
 \Delta_n\leq\frac{2\delta_n}{\mu_0^n}
 +2\sqrt{\frac{n\delta_n}{\mu_0^n}
     \left[R+\log_2\!\left(\frac{2n}{\delta_n\ln2}\right)\right]}.
 \label{geo:capacity-finite-explicit}
\end{equation}
If $0<\delta_n\leq \mu_0^n$, then
\begin{equation}
 \boxed{\displaystyle
 \Delta_n\leq\frac4{\mu_0^{n/2}}
 \sqrt{n\delta_n\left[R+
       \log_2\!\left(\frac{2n}{\delta_n\ln2}\right)\right]}.}
 \label{geo:capacity-finite-small}
\end{equation}
If $\rho_0$ is also a Holevo-optimal average, then
$\delta\le\Delta$ and $\delta_n\le\Delta_n$.
These lower bounds require optimality of the average; membership
in $\mathcal L$ alone is sufficient for all the upper bounds.
\end{theorem}

\begin{proof}
The faithful input $\rho_{0,A}$ lies in the relative interior of the
input state space. The finite convex function
$e(\rho_A)=E_{\mathrm C}(V\rho_AV^\dagger)$ therefore has an affine
supporting functional there. Since every input has trace one, its
affine constant can be absorbed into a Hermitian operator $G_A$:
\[
 e(\rho_A)\ge\Tr(G_A\rho_A)\quad\text{for every input }\rho_A,
 \qquad e(\rho_{0,A})=\Tr(G_A\rho_{0,A}).
\]
The supporting-functional argument takes place on the input state
space. It does not require the dilation state to be interior to the
state space of $B\otimes E$. In general that state is faithful only
on the range of $V$. The same input-space argument will be used for
the finite-block operator $G_n$.

Write $G=G_A$, suppress the fixed input labels, and set $T=H-G$.
Choose a finite contact decomposition
$\rho_0=\sum_jp_j\psi_j$.  On pure inputs $e$ equals output entropy,
so $z_j=\Tr(T\psi_j)\geq0$ and
$\sum_jp_jz_j=\delta$.  For every pure $\phi$,
$\Tr(T\phi)\geq-r(\phi)$.  Equation
\eqref{geo:all-overlaps} verifies the hypothesis of
\namedref{Lemma}{geo:square} with $(a,k,z)=(\mu_0,1,\delta)$.
The single-input capacity formula \eqref{eq:capacity-cost} and the
contact-plane identity give
\[
 \Delta=\max_\rho\{\Tr(H\rho)-e(\rho)
                 -D(\mathcal N(\rho)\|\sigma_\ast)\}
 \leq\lambda_{\max}(H-G).
\]
This proves \eqref{geo:capacity-asymptotic}, and the explicit estimates
follow from the lemma.

For the finite-block assertion, let $G_n$ support the convex roof
\[
 f_n(\tau)=\EF(V^{\otimes n}\tau V^{\dagger\otimes n})
\]
at $\rho_0^{\otimes n}$, and put $T_n=H_n-G_n$.
A product of pure contact states has output entropy equal to the sum
of its one-use output entropies. The product contact decomposition
of $\rho_0^{\otimes n}$ therefore gives nonnegative expectations of
$T_n$, whose weighted average is $\delta_n$. On pure block inputs,
$\Tr(T_n\phi)\geq-r_n(\phi)$.
\namedeqref{Equation}{geo:all-block-overlaps} verifies the lemma's hypothesis
with $(a,k,z)=(\mu_0^n,n,\delta_n)$.  For every block average $\tau$,
\[
 \chi_{\mathcal N^{\otimes n}}(\tau)-nR
 \leq\Tr(T_n\tau)
       -D(\mathcal N^{\otimes n}(\tau)\|\sigma_\ast^{\otimes n})
 \leq\lambda_{\max}(T_n).
\]
Maximization proves \eqref{geo:capacity-finite}.  The finite-block
argument uses the ordinary convex-roof representation and does not
use a single-input formula for the regularized capacity.

If $\rho_0$ is itself Holevo optimal, then
$S(\mathcal N(\rho_0))-f(\rho_0)=R$.  Evaluating the constrained
block Holevo function at $\rho_0^{\otimes n}$ gives
$\chi_{\mathcal N^{\otimes n}}(\rho_0^{\otimes n})=nR+\delta_n$,
so $\delta_n\le\Delta_n$.  Divide by $n$ and pass to the
regularizations to obtain $\delta\le\Delta$.
\end{proof}

\paragraph{Scope and attribution.}
The proof uses the supporting-functional methods developed by
Audenaert--Braunstein, Shor, and Pomeransky and the contact set studied
by Shirokov
\cite{AudenaertBraunstein2004,Shor2004,Shor2004Erratum,Pomeransky2003,Shirokov2005Optimal}.
The additional quantitative step is \namedeqref{Eq.}{geo:square-average},
which yields the explicit dependence on the smallest input eigenvalue.
For fixed $\mu_0>0$, the small-defect estimate is of order
$\sqrt{\delta\log(1/\delta)}$. We do not claim that this rate or its
constants are optimal. The general estimate also contains a term
proportional to $\delta/\mu_0$, or $\delta_n/\mu_0^n$ for a block.
The stated small-defect conditions are what allow this term to be
absorbed into the square-root bound.

\subsection{The exact one-state criterion}

\begin{theorem}[One faithful contact state suffices]
\label{og:faithful-contact}
Suppose $\mathcal L$ contains a faithful state $\rho_0$. Then
\begin{equation}
 C(\mathcal N)=\chi(\mathcal N)
 \quad\Longleftrightarrow\quad
 \EF(V\rho_0V^\dagger)=\EC(V\rho_0V^\dagger).
 \label{og:faithful-contact-equality}
\end{equation}
Such a faithful contact state exists if and only if the pure contact
vectors span $A$. Their projectors need not span $\Herm(A)$.
Moreover, for each positive integer $n$,
\begin{equation}
 \chi(\mathcal N^{\otimes n})=n\chi(\mathcal N)
 \quad\Longleftrightarrow\quad
 \EF\bigl((V\rho_0V^\dagger)^{\otimes n}\bigr)
 =n\EF(V\rho_0V^\dagger).
 \label{og:finite-block-contact}
\end{equation}
\end{theorem}
\begin{proof}
Write $\omega_0=V\rho_0V^\dagger$ and first prove the finite-block
assertion. If
$\chi(\mathcal N^{\otimes n})=nR$, the product of one-use optimal
ensembles is optimal for the block channel and has output average
$\sigma_{\ast,B}^{\otimes n}$. Its information-radius inequality gives
$f_n(\tau_{A^n})\ge\Tr(H_n\tau_{A^n})$, with
$H_n=\sum_iH^{(i)}$ and $f_n$ the block output-entropy convex roof.
At $\rho_0^{\otimes n}$, a product contact decomposition attains this
lower bound. Thus
$E_{\mathrm F}((V\rho_0V^\dagger)^{\otimes n})
=nE_{\mathrm F}(V\rho_0V^\dagger)$.
Conversely, this formation equality makes $\delta_n=0$ in
\namedref{Theorem}{geo:capacity}; the modulus in \eqref{qg:modulus} tends to
zero, proving $\chi(\mathcal N^{\otimes n})=nR$.

The asymptotic equivalence now follows without an additional capacity
theorem. If $C(\mathcal N)=R$, every finite-block gap is zero, so the
entanglement of formation is additive on every tensor power of the
specified state and $E_{\mathrm F}=E_{\mathrm C}$.
Conversely, $E_{\mathrm F}=E_{\mathrm C}$ at the specified state forces
$nE_{\mathrm F}=E_{\mathrm F}(\omega_0^{\otimes n})$ for every $n$:
subadditivity gives the upper bound, and
$E_{\mathrm C}(\omega_0)=\inf_n E_{\mathrm F}(\omega_0^{\otimes n})/n$
gives the lower bound. Apply the finite-block equivalence and the
regularized Holevo formula. Finally, a convex combination of rank-one
projectors is faithful exactly when its positive-weight vectors span
the input space, proving the premise equivalence.
\end{proof}

\begin{remark}[Attribution and a strict weakening of the usual premise]
The comparison of affine supporting functionals follows the approach
of Shor \cite[Sections~5--6, especially Lemma~3]{Shor2004};
Pomeransky independently developed a related implication from
additivity to strong superadditivity \cite{Pomeransky2003}.
Here the comparison is made on Shirokov's contact set. The pinching
estimate above replaces a differentiation argument and applies even
when individual signal outputs are singular. The general equivalences
between additivity problems are established prior results; the present
argument supplies the stated channel-specific criteria and quantitative
bounds.
In particular, \eqref{og:finite-block-contact}, the usual regularized
Holevo formula, and $\EC=\inf_n\EF(\omega^{\otimes n})/n$
\cite{HaydenHorodeckiTerhal2001} give
\eqref{og:faithful-contact-equality} without the single-input capacity formula \eqref{eq:capacity-cost}.

The distinction from a faithful optimal average is real.  For
$0<r\le1$, let a qutrit-input classical--quantum channel send its three
basis states to qubit states with Bloch vectors $r e_x,-r e_x,r e_y$.
All three outputs have entropy $h_2((1+r)/2)$ and
$\sigma_\ast=\mathbb{1}/2$. Its Holevo capacity is
$1-h_2((1+r)/2)$, attained by equal weights on the first two letters.
Strict entropy concavity implies that the only pure contact inputs
are the three basis states. The only optimal average is
$\operatorname{diag}(1/2,1/2,0)$, whereas
$\mathbb{1}_3/3\in\mathcal L$ is faithful.
\end{remark}

\subsection{Linear bounds from the geometry of the contact set}

The formation roof is affine on $\mathcal L$ by
\namedref{Fact}{og:rigidity}. Sets with this property are called convex
leaves in convex-roof theory \cite[Section~3.2]{Uhlmann2010}.
A stronger geometric assumption on $\mathcal L$ gives a bound that is
linear in the formation defect. The assumption below says that each
candidate input can be reflected through $\rho_0$, by a common factor,
to another state in $\mathcal L$.

\begin{theorem}[A reflection condition for a linear bound]
\label{og:hull-linear}
Let $\rho_0\in\mathcal L$, $\delta_0=f(\rho_0)-e(\rho_0)$, and let
$\mathcal K$ be a set of input states containing a maximizer of $K$.
Suppose $t_0>0$ satisfies
\begin{equation}
 (1+t_0)\rho_0-t_0\rho\in\mathcal L
 \quad\text{for every }\rho\in\mathcal K.
 \label{og:hull-reflection}
\end{equation}
Then
\begin{equation}
 K(\rho)-R\le(1+t_0^{-1})\delta_0
                 -D(\mathcal N(\rho)\Vert\sigma_\ast),\qquad \rho\in\mathcal K,
 \quad
 \Delta\le(1+t_0^{-1})\delta_0.
 \label{og:hull-linear-bound}
\end{equation}
Individual signal outputs need not be full rank, and channel
injectivity is not assumed. If $\rho_0$ is
Holevo-optimal, also $\delta_0\le\Delta$.
\end{theorem}
\begin{proof}
Write $\rho_-=(1+t_0)\rho_0-t_0\rho$. Convexity and contact give
\[
 (1+t_0)e(\rho_0)\le e(\rho_-)+t_0e(\rho)
 \le\Tr(H\rho_-)+t_0e(\rho).
\]
Substitute $e(\rho_0)=\Tr(H\rho_0)-\delta_0$ and then use
\eqref{og:plane}. The lower bound at an optimal average is obtained by
evaluating $K$ at that average.
\end{proof}

If a ball of radius $r$, in any fixed norm, centered at $\rho_0$ in a
tangent space is contained in $\mathcal L$, and
$\mathcal K-\rho_0$ lies in that space with radius at most $D_0$, one
may take $t_0=r/D_0$ when $D_0>0$. If $D_0=0$, the candidate
set consists only of $\rho_0$ and the bound follows directly.
The same argument applies within a face of the state space or within
a space of symmetry-invariant states, provided the candidate set
contains a maximizer of $K$.
The following criterion replaces the search for such a ball by an
explicit finite-matrix calculation.

\begin{corollary}[An explicit frame certificate]
\label{og:frame}
Suppose the contact projectors $\psi_j$ in
$\rho_0=\sum_jp_j\psi_j$, with $p_j>0$ for every $j$,
affinely span the trace-one Hermitian space.
On $\Herm_0(A)$ define the positive definite frame operator
\[
 \mathsf F(X)=\sum_jp_j\Tr((\psi_j-\rho_0)X)(\psi_j-\rho_0),\qquad
 Z_j=\mathsf F^{-1}(\psi_j-\rho_0).
\]
Put
\begin{equation}
 a_0=\max_j\{\lambda_{\max}(Z_j)-\Tr(Z_j\rho_0)\}.
 \label{og:frame-constant}
\end{equation}
For nontrivial input dimension, $a_0>0$ and
\begin{equation}
 \Delta\le(1+a_0)[f(\rho_0)-e(\rho_0)].
 \label{og:frame-bound}
\end{equation}
\end{corollary}
\begin{proof}
The affine spanning hypothesis makes $\rho_0$ faithful.  At least one
$Z_j$ is nonzero, and a nonzero traceless Hermitian operator has
$\lambda_{\max}(Z_j)>\Tr(Z_j\rho_0)$ at a faithful state.
Thus $a_0>0$.
For $X\in\Herm_0(A)$, the coefficients
$\alpha_j=\Tr(Z_jX)$ obey
$\sum_jp_j\alpha_j=0$ and $\sum_jp_j\alpha_j\psi_j=X$.
For any state $\rho$, take $X=\rho-\rho_0$. Then
$\alpha_j=\Tr(Z_j\rho)-\Tr(Z_j\rho_0)\le a_0$.
Thus $q_j=p_j(1-a_0^{-1}\alpha_j)$ is nonnegative for every $j$.
These coefficients sum to one and satisfy
$\sum_jq_j\psi_j=(1+a_0^{-1})\rho_0-a_0^{-1}\rho$.
Apply \namedref{Theorem}{og:hull-linear} with $t_0=a_0^{-1}$.
\end{proof}

\section{The necessity of spectral conditioning}
\label{bm:conditioning-section}

\subsection{An orthogonal optimal alphabet with a strict regularization gain}
\label{bm:section}

The preceding one-state criterion requires a faithful \emph{input}
contact state. A faithful optimal output, a unique optimal input
average, or a positive-definite Choi state does not supply this
condition. We construct a channel that has all three properties but
whose optimal input average has rank three. Entanglement of formation
is additive on tensor powers of its optimal dilation state, whereas
the channel has a strict two-use Holevo gain.

The construction also clarifies the role of Shirokov's
$\chi$-essential subchannel \cite{Shirokov2012Essential}. This is the
restriction to the span of all one-use optimal signals. It preserves
Holevo information by definition, but need not preserve regularized
classical capacity. A related example of Bennett \emph{et al.}
\cite{BennettShorSmolinThapliyal2002}, discussed in
Ref.~\cite[Example~2]{Shirokov2012Essential}, has a classical
$\chi$-essential sector even though the whole channel is not
entanglement breaking. Its entanglement-assisted capacity equals its
Holevo information, so its unassisted capacity is single-letter.
Our construction instead retains a strict regularization gain in the
input sector excluded by every one-use optimum.

\paragraph{An explicit seed and its certified bounds.}
The construction starts from Fang's nonadditive channel. Let
$A_q=A_1A_2$, with $d_{A_1}=d_{A_2}=5$, and let $B_0$ and $E_0$
each have dimension five. All arithmetic in the basis labels below
is in the field $\mathbb F_5$. Set
$\zeta_5=\exp(2\pi\mathrm i/5)$ and
$\mathcal I=\{(0,2),(0,-2),(2,1),(2,-1),(-2,1),(-2,-1)\}$.
Fang's channel is defined by
\begin{align}
 U_{a,b}\ket{x,y}
 &=\frac1{\sqrt5}\sum_{j\in\mathbb F_5}
   \zeta_5^{a y^2+b yj+2a j^2}
   \ket{2x-j}_{B_0}\ket{2(j-x)}_{E_0},\nonumber\\
 \mathcal N_{{\rm F},A_q\to FB_0}(X)
 &=\frac16\sum_{(a,b)\in\mathcal I}\ket{a,b}\!\bra{a,b}_F
       \otimes\Tr_{E_0}\!\left(U_{a,b}XU_{a,b}^\dagger\right).
 \label{bm:seed-channel}
\end{align}
Thus $\dim A_q=25$ and $B=FB_0$ has dimension $30$.
The covariance and entropy certificates in
\cite[Eq.~(12), Propositions~4.1 and~5.3]{Fang2026} imply
\begin{equation}
 \chi(\mathcal N_{\rm F})<u<r
 \le\frac12\chi(\mathcal N_{\rm F}^{\otimes2}),
 \qquad
 u=\log_2 5-1-\frac{15}{132\ln2},\quad r=\frac12\log_2 5.
 \label{bm:seed-original-bounds}
\end{equation}
Averaging any input state over the seed's Weyl covariance orbit gives
$\pi_{A_q}$, and $\mathcal N_{\rm F}(\pi_{A_q})=\pi_B$.
We use these covariance properties and the certified bounds in
\namedeqref{Eq.}{bm:seed-original-bounds}; we do not repeat the seed's
computer-assisted entropy certificate.

Set $\eta_0=10^{-5}$ and, for $0<\eta\le\eta_0$, put
\begin{equation}
 \mathcal N_\eta(X)
   =(1-\eta)\mathcal N_{\rm F}(X)+\eta\Tr(X)\pi_B.
 \label{bm:seed-noisy}
\end{equation}
Using a primed register for a copy of the corresponding input, the
normalized Choi state satisfies
$J_{\mathcal N_\eta}\succeq\eta\mathbb{1}_{A_q'B}/(25\cdot30)$,
and every output is at least $\eta\pi_B$.
Define
\begin{equation}
 r_*=r-4\eta_0\log_2 30-h_2(2\eta_0),\qquad
 u_*=u+2\eta_0\log_2 30+2h_2(\eta_0).
 \label{bm:seed-uniform-constants}
\end{equation}
Then
\begin{equation}
 \chi(\mathcal N_\eta)<u_*<r_*
       \le\frac12\chi(\mathcal N_\eta^{\otimes2}).
 \label{bm:seed}
\end{equation}
To prove these bounds, note that
$\frac12\|\mathcal N_\eta-\mathcal N_{\rm F}\|_\diamond\le\eta$.
A telescoping expansion gives the corresponding two-use bound
$\frac12\|\mathcal N_\eta^{\otimes2}-\mathcal N_{\rm F}^{\otimes2}\|_\diamond
\le2\eta$.
Apply Audenaert's entropy-continuity inequality
\cite{Audenaert2007} to the average output and to each signal output
of a common input ensemble. Maximizing in either direction then gives
\begin{align}
 |\chi(\mathcal N_\eta)-\chi(\mathcal N_{\rm F})|
 &\le2\eta\log_2 30+2h_2(\eta),\nonumber\\
 |\chi(\mathcal N_\eta^{\otimes2})-
              \chi(\mathcal N_{\rm F}^{\otimes2})|
 &\le8\eta\log_2 30+2h_2(2\eta).
 \label{bm:seed-continuity}
\end{align}
Both error bounds increase on $0<\eta\le\eta_0$. Substituting
$\eta_0$ proves the bounds in \namedeqref{Eq.}{bm:seed}; the strict ordering
of the constants is certified below.
Depolarization preserves the seed's covariance and the identity
$\mathcal N_\eta(\pi_{A_q})=\pi_B$.
Here $S_{\min}(\mathcal N_\eta)$ denotes the minimum output entropy.
The covariance orbit of an entropy-minimizing pure input has average
input $\pi_{A_q}$ and average output $\pi_B$. It attains
$\chi(\mathcal N_\eta)=\log_2 30-S_{\min}(\mathcal N_\eta)$.
The information-radius inequality therefore gives
\begin{equation}
 D(\mathcal N_\eta(\rho_{A_q})\Vert\pi_B)
 \le\chi(\mathcal N_\eta)<u_*
 \quad\text{for every input state }\rho_{A_q}.
 \label{bm:seed-radius}
\end{equation}

Identify $B$ with $B_1B_2$, where $d_{B_1}=3$ and $d_{B_2}=10$.
For $i=0,1,2$, put
\begin{equation}
 \sigma_{i,B}
 =\left[\frac{449}{500}\ket i\bra i_{B_1}
          +\frac{51}{500}\pi_{B_1}\right]\otimes\pi_{B_2},
 \qquad
 \mathcal G_{A_c\to B}(Y_{A_c})
 =\sum_{i=0}^2\bra iY_{A_c}\ket i\,\sigma_{i,B},
 \label{bm:cq-channel}
\end{equation}
with $d_{A_c}=3$.  The three states commute, are positive definite, and
have equal entropy.  Write
\begin{equation}
 c=\log_2 3-H\!\left(\frac{233}{250},
                         \frac{17}{500},\frac{17}{500}\right),
 \qquad s_0=\log_2 30-c.
 \label{bm:c}
\end{equation}
Thus $S(\sigma_{i,B})=s_0$, $\frac13\sum_i\sigma_{i,B}=\pi_B$,
and $\chi(\mathcal G)=c$.  These explicit constants obey
\begin{equation}
 \begin{aligned}
 1.158444660982474&<u_*<1.158444660982475,\\
 1.158547176081881&<c<1.158547176081882,\\
 1.160426725398091&<r_*<1.160426725398092.
 \end{aligned}
 \label{bm:intervals}
\end{equation}
In particular, $u_*<c<r_*$.

For any integer $D\ge28$, decompose the input as
$A=A_q\oplus A_c\oplus A_p$, where $d_{A_p}=D-28$.
Let $P_q$, $P_c$, and $P_p$ be the orthogonal projections onto these
three sectors, and define
\begin{equation}
 \mathcal M_{\eta,D,A\to B}(X_A)
 =\mathcal N_\eta(P_qX_AP_q)
   +\mathcal G(P_cX_AP_c)+\Tr(P_pX_A)\pi_B.
 \label{bm:mask}
\end{equation}
When $D=28$, the padding sector and the last summand are absent.
All input sectors feed the same output space, and the channel removes
coherence between the sectors. The receiver is not told which sector
was used. Thus \namedeqref{Eq.}{bm:mask} is not a direct-sum channel with
an output flag.

\begin{theorem}[A faithful output does not suffice]
\label{bm:theorem}
For every $D\ge28$ and $0<\eta\le10^{-5}$, the channel
$\mathcal M_{\eta,D}$ has a positive-definite normalized Choi state and
obeys
\begin{align}
 J_{\mathcal M_{\eta,D}}
 &\succeq\frac{\eta}{30D}\mathbb{1}_{A'B},
 &\mathcal M_{\eta,D}(\rho_A)&\succeq\eta\pi_B,
 \label{bm:positive}\\
 \chi(\mathcal M_{\eta,D})&=c,
 &\rho_{\ast,A}&=0_{A_q}\oplus\pi_{A_c}\oplus0_{A_p}.
 \label{bm:optimizer}
\end{align}
The displayed $\rho_{\ast,A}$ is its unique Holevo-optimal average.
After repeated letters are merged and zero weights are removed, every
optimal ensemble consists of the three basis states of $A_c$, each
with probability $1/3$. Its average output is $\pi_B$.
Nevertheless,
\begin{equation}
 \chi(\mathcal M_{\eta,D}^{\otimes2})-2\chi(\mathcal M_{\eta,D})
 \ge2(r_*-c)>0.003759098632418.
 \label{bm:gain}
\end{equation}
For a Stinespring isometry $V_{A\to BE}$, the state
$\omega_{\ast,BE}=V\rho_{\ast,A}V^\dagger$ satisfies
\begin{equation}
 E_{\mathrm F}(\omega_\ast^{\otimes n})=ns_0\quad(n\ge1),
 \qquad E_{\mathrm C}(\omega_\ast)=s_0.
 \label{bm:formation}
\end{equation}
The dilation of the unique one-use optimal average therefore has
additive entanglement of formation on every tensor power, while the
channel has a strict two-use Holevo gain.
\end{theorem}

\begin{proof}
The Choi state of \eqref{bm:mask} is block diagonal in the input
sectors.  The seed block satisfies
$J_{\mathcal N_\eta}\succeq\eta\mathbb{1}_{A_q'B}/(25\cdot30)$;
its weight in the normalized Choi state of the whole channel is
$25/D$.  The $\mathcal G$ block has eigenvalues at least
$17/(5000D)$, since $\lambda_{\min}(\sigma_i)=17/5000$.
The padding block, when present, has eigenvalues $1/(30D)$.
Each block therefore satisfies the first inequality of
\eqref{bm:positive}.  Every seed output is at least $\eta\pi_B$,
every $\mathcal G$ output is at least $(51/500)\pi_B$, and the padding
output is $\pi_B$.  Their convex mixture proves the second inequality.

For an input state let $w_q=\Tr(P_q\rho_A)$ and define $w_c,w_p$
similarly.  Convexity of relative entropy, \eqref{bm:seed-radius},
and $D(\sigma_i\Vert\pi_B)=c$ give
\begin{equation}
 D(\mathcal M_{\eta,D}(\rho_A)\Vert\pi_B)
 \le w_qu_*+w_cc
 =c-(c-u_*)w_q-cw_p.
 \label{bm:radius}
\end{equation}
For any ensemble $\{p_x,\rho_{x,A}\}$ with average $\bar\rho_A$, use
$\chi(\{p_x,\tau_x\})=\sum_xp_xD(\tau_x\Vert\pi_B)
-D(\sum_xp_x\tau_x\Vert\pi_B)$ with
$\tau_x=\mathcal M_{\eta,D}(\rho_{x,A})$.
\namedeqref{Equation}{bm:radius} then gives
\begin{align}
 \chi(\{p_x,\mathcal M_{\eta,D}(\rho_{x,A})\})
 &\le c-(c-u_*)\Tr(P_q\bar\rho_A)-c\Tr(P_p\bar\rho_A)
 \nonumber\\[-2pt]
 &\hspace{15mm}
 -D(\mathcal M_{\eta,D}(\bar\rho_A)\Vert\pi_B).
 \label{bm:ensemble-bound}
\end{align}
The uniform ensemble of the three basis states of $A_c$ attains $c$.
Since $c-u_*>0$, any optimal average has zero population in $A_q$
and $A_p$.  Positivity then makes all matrix blocks coupling these
sectors to $A_c$ vanish.  Every signal in an optimal ensemble is
therefore supported on $A_c$.

For a state in $A_c$, the output is a mixture
$\sum_i q_i\sigma_i$, with $q_i=\bra i\rho_{A_c}\ket i$.
Strict concavity of entropy implies
$S(\sum_iq_i\sigma_i)>s_0$ whenever at least two $q_i$ are positive,
because the corresponding $\sigma_i$ are distinct.  Equality in
\eqref{bm:ensemble-bound} consequently requires every signal to be
one of the basis rays.  A density matrix with just one nonzero diagonal
entry has no off-diagonal entries by positivity.  Finally, the average
output must be $\pi_B$.  The three states $\sigma_i$ are affinely
independent, so their weights must all equal $1/3$.  This proves both
optimality and uniqueness in \eqref{bm:optimizer}.

The restriction of $\mathcal M_{\eta,D}^{\otimes2}$ to
$A_q\otimes A_q$ is $\mathcal N_\eta^{\otimes2}$.  The lower bound
in \eqref{bm:seed} therefore gives \eqref{bm:gain}.

For completeness, choose purifications
$\ket{\phi_i}_{BE_1}$ of $\sigma_{i,B}$ and a Stinespring isometry
for the classical sector of the form
\begin{equation}
 V\ket i_{A_c}=\ket{\phi_i}_{BE_1}\ket i_{E_2}.
 \label{bm:isometry}
\end{equation}
Orthogonal environment sectors can accommodate the seed and padding
isometries, so this extends to a Stinespring isometry of the whole
channel.  Its optimal-average state is
\begin{equation}
 \omega_{\ast,BE_1E_2}
 =\frac13\sum_i\ket{\phi_i}\bra{\phi_i}_{BE_1}
                     \otimes\ket i\bra i_{E_2}.
 \label{bm:flagged-state}
\end{equation}
The displayed decomposition gives
$E_{\mathrm F}(\omega_\ast)\le s_0$.
Measuring the local register $E_2$ reveals the pure branch state, whose
entanglement is $s_0$. Monotonicity on average of entanglement of
formation gives $E_{\mathrm F}(\omega_\ast)\ge s_0$
\cite{BennettDiVincenzoSmolinWootters1996}.  For $n$ copies the same local flag
measurement leaves tensor products of pure states, each with
entanglement $ns_0$.  This proves
$E_{\mathrm F}(\omega_\ast^{\otimes n})=ns_0$ and hence
$E_{\mathrm C}(\omega_\ast)=s_0$.
Local isometries on the environment show that the conclusion does not
depend on the chosen Stinespring representation.
\end{proof}

The decimal bounds in \eqref{bm:intervals} can be certified with
rational arithmetic.  For $x>0$ rational, write $x=2^ky$ with
$1\le y\le2$ and put $z=(y-1)/(y+1)$.  The finite sum and remainder
bound
\begin{equation}
 2\sum_{j=0}^{N-1}\frac{z^{2j+1}}{2j+1}
 \le\ln y\le
 2\sum_{j=0}^{N-1}\frac{z^{2j+1}}{2j+1}
 +\frac{2z^{2N+1}}{(2N+1)(1-z^2)}
 \label{bm:log-certificate}
\end{equation}
also bound $\ln2$ by taking $y=2$.  Substitution with $N=80$ in
\eqref{bm:c} and \eqref{bm:seed-uniform-constants} gives
\eqref{bm:intervals}.  Thus no numerical optimization enters the
strict comparison on which the construction depends.

Here the $\chi$-essential subchannel is exactly $\mathcal G$, whose
classical capacity equals $c$ because it is entanglement breaking
\cite{Shor2002}.
The full channel instead has capacity at least $r_*>c$.
Every one-use optimal signal is a classical basis state. Nevertheless,
entangled inputs supported on $A_q\otimes A_q$ achieve a rate above
$c$ per use. At $D=28$, both the input and output fit in five-qubit
registers. Padding gives an example for every input dimension
$D\ge28$. The argument certifies a positive regularization gain; it
does not evaluate the regularized capacity exactly.

\subsection{A recorded identity branch gives a faithful optimum}
\label{fd:section}

\begin{lemma}[Faithfulness from a recorded identity branch]
\label{fd:faithful}
Let $\mathcal M_{A\to B}$ be any channel, and let $A'$ be a copy
of $A$. For $0\le\alpha<1$, the channel
$\mathcal F_\alpha(\rho_A)=\alpha\mathcal M(\rho_A)
\oplus(1-\alpha)\id_{A\to A'}(\rho_A)$ has a unique faithful
Holevo-optimal average.  Its constrained Holevo function is
\begin{equation}
 \chi_{\mathcal F_\alpha}(\rho_A)
 =\alpha\chi_{\mathcal M}(\rho_A)+(1-\alpha)S(\rho_A).
 \label{fd:constrained}
\end{equation}
\end{lemma}
\begin{proof}
The two output branches are orthogonal, and their probabilities do
not depend on the input. For any pure-state ensemble with average
$\rho_A$, the branch-probability entropy cancels from its Holevo
information. The identity branch contributes $S(\rho_A)$, regardless
of the decomposition. Optimizing the other branch proves
\namedeqref{Eq.}{fd:constrained}.
The function $\chi_{\mathcal M}$ is concave, and the entropy term has
a strictly positive coefficient. Their sum is therefore strictly
concave and has a unique maximizer.
If that maximizer $\rho_A$ had a kernel, choose a pure state
$\psi_A$ supported in the kernel and set
$\rho_A(t)=(1-t)\rho_A+t\psi_A$.  Concavity of the constrained
Holevo function, $\chi_{\mathcal M}(\psi_A)=0$, and orthogonal
entropy mixing give
\[
 \chi_{\mathcal F_\alpha}(\rho_A(t))-
     \chi_{\mathcal F_\alpha}(\rho_A)
 \ge(1-\alpha)h_2(t)-t\chi_{\mathcal F_\alpha}(\rho_A)>0
\]
for sufficiently small $t>0$, a contradiction.
\end{proof}

\subsection{Why the formation defect alone does not control the gain}
\label{bm:no-modulus-section}

The next family shows that a spectral qualification is necessary for
any bound that tends to zero with the formation defect.
The dimensions remain fixed, and every channel has a unique faithful
optimal average. As the smallest eigenvalue of that average tends
to zero, its formation defect vanishes but the channel's
regularization gain stays bounded away from zero.

\begin{corollary}[Faithfulness without uniform conditioning]
\label{bm:no-modulus}
There is a family of channels $\mathcal F_\varepsilon:28\to58$,
$\varepsilon\downarrow0$, with unique faithful Holevo-optimal
averages $\rho_{\varepsilon,A}$ and associated Stinespring states
$\omega_{\varepsilon,\widetilde B\widetilde E}$, such that
\begin{align}
 E_{\mathrm F}(\omega_\varepsilon)
       -E_{\mathrm C}(\omega_\varepsilon)&\longrightarrow0,
 &\liminf_{\varepsilon\downarrow0}
     [C(\mathcal F_\varepsilon)-\chi(\mathcal F_\varepsilon)]
       &\ge r_*-c>0,
 \label{bm:no-modulus-asymptotic}\\
 2E_{\mathrm F}(\omega_\varepsilon)
       -E_{\mathrm F}(\omega_\varepsilon^{\otimes2})
       &\longrightarrow0,
 &\liminf_{\varepsilon\downarrow0}
     [\chi(\mathcal F_\varepsilon^{\otimes2})
       -2\chi(\mathcal F_\varepsilon)]
       &\ge2(r_*-c)>0.
 \label{bm:no-modulus-finite}
\end{align}
Consequently neither regularization gain admits an upper bound that
depends only on these dimensions and the corresponding formation
defect and tends to zero with that defect, even when every optimal
average is faithful.
\end{corollary}

\begin{proof}
Fix one $\eta\in(0,10^{-5}]$, set
$\mathcal M=\mathcal M_{\eta,28}$ and $a=\chi(\mathcal N_\eta)$,
and define
\begin{equation}
 \mathcal F_{\varepsilon,A\to B\oplus A'}(\rho_A)
 =(1-\varepsilon)\mathcal M(\rho_A)
                  \oplus\varepsilon\id_{A\to A'}(\rho_A),
 \qquad0<\varepsilon<1.
 \label{bm:faithful-approximation}
\end{equation}
Its constrained Holevo function is
\[
 \chi_{\mathcal F_\varepsilon}(\rho_A)
 =(1-\varepsilon)\chi_{\mathcal M}(\rho_A)+\varepsilon S(\rho_A).
\]
We first express the optimal average in terms of the seed quantity
$a=\chi(\mathcal N_\eta)$. Its exact numerical value is not needed:
the final bounds will use the certified inequality $a<u_*$. Set
$s_q=\log_2 30-a=S_{\min}(\mathcal N_\eta)$ and let
$w=\Tr(P_q\rho_A)$.
For a pure input, the channel output is a mixture of its two sector
outputs. Their entropies are at least $s_q$ and $s_0$, respectively.
Concavity of entropy therefore gives the lower bound
$ws_q+(1-w)s_0$. Averaging over a pure decomposition preserves $w$,
so the same bound holds for the output-entropy convex roof at any
mixed input $\rho_A$.
Combining it with $S(\mathcal M(\rho_A))\le\log_2 30$ gives
\[
 \chi_{\mathcal M}(\rho_A)\le wa+(1-w)c.
\]
Pinching into the two input sectors cannot decrease entropy. Within
each sector, entropy is at most the logarithm of its dimension. Hence
\[
 S(\rho_A)\le h_2(w)+w\log_2 25+(1-w)\log_2 3.
\]
Both inequalities are equalities at
$\rho_A(w)=w\pi_{A_q}\oplus(1-w)\pi_{A_c}$.
Indeed, each sector has an optimal ensemble with maximally mixed
average input, output average $\pi_B$, and mean output entropy $s_q$
or $s_0$. Combining these ensembles attains the required roof value.
It remains to maximize an affine function of $w$ plus
$\varepsilon h_2(w)$. The resulting optimizer and Holevo information are
\begin{align}
 w_\varepsilon
 &=\left[1+\frac3{25}
          2^{\frac{1-\varepsilon}{\varepsilon}(c-a)}\right]^{-1},
 &\rho_{\varepsilon,A}
 &=w_\varepsilon\pi_{A_q}\oplus
                         (1-w_\varepsilon)\pi_{A_c},
 \label{bm:explicit-weight}\\
 \chi(\mathcal F_\varepsilon)
 &=\varepsilon\log_2\!\left[
       25\,2^{\frac{1-\varepsilon}{\varepsilon}a}
       +3\,2^{\frac{1-\varepsilon}{\varepsilon}c}\right].
 \label{bm:explicit-holevo}
\end{align}
Uniqueness also follows from the strict concavity of the positive
entropy term, as in \namedref{Lemma}{fd:faithful}.  Because $a<c$,
$w_\varepsilon<25/28$ and hence
\begin{equation}
 \lambda_{\min}(\rho_{\varepsilon,A})
 =\frac{w_\varepsilon}{25}
 =\left[25+3\,2^{\frac{1-\varepsilon}{\varepsilon}(c-a)}\right]^{-1}>0.
 \label{bm:explicit-conditioning}
\end{equation}

We now bound the formation defects directly. This avoids comparing
entanglement costs of states in varying Stinespring representations.  Choose the Stinespring isometry of $\mathcal M$ with
orthogonal environment sectors as in \eqref{bm:isometry}, and write
$\mathcal M^c$ and $\mathcal N_\eta^c$ for complementary channels.
Let $V_\varepsilon:A\to\widetilde B\widetilde E$ be a
Stinespring isometry of $\mathcal F_\varepsilon$, and set
$\omega_\varepsilon=V_\varepsilon\rho_{\varepsilon,A}
V_\varepsilon^\dagger$.
For a pure input $\psi_A$, the output entropy is
$h_2(\varepsilon)+(1-\varepsilon)S(\mathcal M(\psi_A))$:
the identity-branch output is pure. The convex roof at the optimal
average is therefore
\begin{equation}
 E_{\mathrm F}(\omega_\varepsilon)
 =h_2(\varepsilon)+(1-\varepsilon)
        [w_\varepsilon s_q+(1-w_\varepsilon)s_0].
 \label{bm:explicit-formation}
\end{equation}
The complementary channel can be chosen as
\[
 \mathcal F_\varepsilon^c(\rho_A)
 =(1-\varepsilon)\mathcal M^c(\rho_A)
                 \oplus\varepsilon\ket e\bra e.
\]
Moreover, orthogonality of the environment sector flags gives
\begin{align*}
 S(\mathcal M^c(\rho_{\varepsilon,A}))
 &=h_2(w_\varepsilon)
   +w_\varepsilon S(\mathcal N_\eta^c(\pi_{A_q}))\\
 &\quad +(1-w_\varepsilon)(\log_2 3+s_0).
\end{align*}
Define the coherent information toward the environment by
\[
 I_{\mathrm c}(\widetilde B\rangle\widetilde E)_\omega
 =S(\widetilde E)_\omega-S(\widetilde B\widetilde E)_\omega.
\]
The isometry preserves entropy, so
$S(\widetilde B\widetilde E)_{\omega_\varepsilon}
=S(\rho_{\varepsilon,A})$.
The channel and its complement have the same pure-input entropy and
hence the same entropy convex roof. Thus
$\chi_{\mathcal N_\eta^c}(\pi_{A_q})
=S(\mathcal N_\eta^c(\pi_{A_q}))-s_q$.
Subtracting the coherent information from
\namedeqref{Eq.}{bm:explicit-formation} gives
\begin{align}
 E_{\mathrm F}(\omega_\varepsilon)
   -I_{\mathrm c}(\widetilde B\rangle\widetilde E)_{\omega_\varepsilon}
 &=\varepsilon S(\rho_{\varepsilon,A})
  +(1-\varepsilon)w_\varepsilon
       [\log_2 25-\chi_{\mathcal N_\eta^c}(\pi_{A_q})]
 \nonumber\\
 &\le b_\varepsilon,
 \qquad b_\varepsilon
 =\varepsilon\log_2 28+(1-\varepsilon)w_\varepsilon\log_2 25.
 \label{bm:coherent-gap}
\end{align}
Here $0\le\chi_{\mathcal N_\eta^c}(\pi_{A_q})\le\log_2 25$.

For any pure decomposition $\omega_{BE}=\sum_xp_x\psi_{x,BE}$,
concavity of conditional entropy \cite{LiebRuskai1973SSA} gives
\[
 S(B\mid E)_\omega\ge\sum_xp_xS(B\mid E)_{\psi_x}
                  =-\sum_xp_xS(\psi_{x,B}).
\]
Minimization over the decomposition proves
$E_{\mathrm F}(\omega)\ge I_{\mathrm c}(B\rangle E)_\omega$.
Apply the same inequality to $\omega^{\otimes n}$, divide by $n$,
and use additivity of coherent information on tensor products. The
limit gives $E_{\mathrm C}(\omega)\ge I_{\mathrm c}(B\rangle E)_\omega$.
\namedeqref{Equation}{bm:coherent-gap} therefore proves, for every $n\ge1$,
\begin{align}
 0\le E_{\mathrm F}(\omega_\varepsilon)
             -E_{\mathrm C}(\omega_\varepsilon)
 &\le b_\varepsilon,
 \nonumber\\
 0\le nE_{\mathrm F}(\omega_\varepsilon)
             -E_{\mathrm F}(\omega_\varepsilon^{\otimes n})
 &\le nb_\varepsilon.
 \label{bm:explicit-defects}
\end{align}
These estimates can be made independent of the unknown exact value
$a$.  Put $\kappa=c-u_*>0$.  Since $a<u_*$,
\begin{equation}
 w_\varepsilon\le\frac{25}{3}
           2^{-\frac{1-\varepsilon}{\varepsilon}\kappa},
 \qquad
 b_\varepsilon\le\varepsilon\log_2 28
       +\frac{25\log_2 25}{3}
             2^{-\frac{1-\varepsilon}{\varepsilon}\kappa}
       \longrightarrow0.
 \label{bm:explicit-defect-limit}
\end{equation}

Finally, a receiver can apply $\mathcal M$ to the identity-branch
output and then discard the branch label. This postprocessing turns
$\mathcal F_\varepsilon$ into $\mathcal M$. Data processing therefore gives
$C(\mathcal F_\varepsilon)\ge C(\mathcal M)\ge r_*$ and
$\chi(\mathcal F_\varepsilon^{\otimes2})
\ge\chi(\mathcal M^{\otimes2})\ge2r_*$.
The one-use constrained formula gives
$\chi(\mathcal F_\varepsilon)\le
(1-\varepsilon)c+\varepsilon\log_2 28$, whence
\begin{align}
 C(\mathcal F_\varepsilon)-\chi(\mathcal F_\varepsilon)
 &\ge r_*-c-\varepsilon(\log_2 28-c),\nonumber\\
 \chi(\mathcal F_\varepsilon^{\otimes2})
       -2\chi(\mathcal F_\varepsilon)
 &\ge2(r_*-c)-2\varepsilon(\log_2 28-c).
 \label{bm:persistent-gaps}
\end{align}
These inequalities and \eqref{bm:explicit-defect-limit} prove
\eqref{bm:no-modulus-asymptotic} and \eqref{bm:no-modulus-finite}.
\namedeqref{Equation}{bm:explicit-conditioning} shows at the same time that
$\lambda_{\min}(\rho_{\varepsilon,A})\to0$.
For any fixed $n\ge2$, use the two-use ensemble on
$\lfloor n/2\rfloor$ disjoint pairs and a one-use optimal ensemble
on the remaining use, if present. The resulting $n$-use Holevo gain
is at least $\lfloor n/2\rfloor$ times the two-use gain, while the
formation defect is at most $nb_\varepsilon$. The same obstruction
therefore holds at every fixed block size $n\ge2$.
\end{proof}

The finite-block and asymptotic counterexamples use only the standard
lower bound $C(\mathcal N)\ge\chi(\mathcal N^{\otimes2})/2$,
the formation convex roof, and concavity of conditional entropy.
They do not depend on Schmitt's entanglement-cost formula for channel
capacity. No continuity theorem for $\EC$ is needed, and no affine
formula for the cost of a general locally flagged mixed state is
assumed.

\section{A compulsory nonorthogonal alphabet}
\label{sg:section}

\namedref{Theorem}{main:root-family} gives an additive channel whose optimal
signals are completely determined. The input dimension is $2d-1$ and
the output dimension is $d$. Every optimal ensemble must use the same
$L=d(d+1)/2$ pure states with the same probabilities. This remains true
when mixed signal states are allowed in the optimization. After
comparing with measurement channels, we construct these states and
prove optimality. We then examine the
channel's quantum capacity and the measurements needed to attain its
classical capacity. All logarithms in this section have base two.

The construction uses two established results. Chen and
{\DJ}okovi{\'c} describe product vectors in the kernels of separable
operators \cite[Theorems~28 and~30]{ChenDjokovic2013ExtremePPT}.
We use an explicit instance of that geometry. King proves arbitrary-partner
Holevo additivity for the depolarizing channel
\cite[Theorem~2]{KingDepolarizing2003}. To apply his theorem after
preprocessing, we exhibit an ensemble that still attains the
parent channel's Holevo value. Its average output is maximally mixed;
this follows from the tight-frame identity proved below.
Fukuda's related preprocessing argument transfers minimum-output-entropy
and output-norm properties \cite{Fukuda2005Extending}. Here the
average-output identity additionally preserves the Holevo optimum.
The contribution is the simultaneous realization of the prescribed
alphabet, the dimensions $(2d-1)\to d$, and the transmission and
recovery properties derived below. The comparison that follows
explains why alphabet uniqueness and quadratic growth alone do not
distinguish the family from earlier measurement examples.

\subsection{Comparison with tetrahedral measurements}
\label{sg:tetrahedral-comparison}

Consider the four-outcome qubit measurement
\begin{equation}
 M_j=\frac14(\mathbb{1}_A+\boldsymbol n_j\cdot\boldsymbol\sigma_A),
 \qquad j=1,\ldots,4,
 \label{sg:tetrahedral-povm}
\end{equation}
where the unit vectors $\boldsymbol n_j$ are the vertices of a regular
tetrahedron on the Bloch sphere and $\boldsymbol\sigma_A$ is the vector
of Pauli operators. Its measurement channel is
$\mathcal M_{A\to Y}(\rho_A)
=\sum_j\operatorname{Tr}(M_j\rho_A)|j\rangle\langle j|_Y$.
Dall'Arno, D'Ariano, and Sacchi identify its capacity with measurement
informational power and prove
$C(\mathcal M)=\chi(\mathcal M)=\log_2(4/3)$, attained by the uniform
ensemble of the four antipodal pure states
$\tau_{j,A}=\frac12(\mathbb{1}_A-\boldsymbol n_j\cdot\boldsymbol\sigma_A)$
\cite[Propositions~1, 2, and~11]{DallArnoDArianoSacchi2011}.
We give the equality argument to spell out the tensor-power consequence
of their example. This consequence is not a separate novelty claim.

For a qubit state with Bloch vector $\boldsymbol r$, its outcome
probabilities satisfy
\begin{equation}
 p_j=\frac{1+\boldsymbol r\cdot\boldsymbol n_j}{4},\qquad
 \sum_jp_j^2=\frac14\left(1+\frac{|\boldsymbol r|^2}{3}\right)
 \leq\frac13.
 \label{sg:tetrahedral-collision}
\end{equation}
The identity follows from $\sum_j\boldsymbol n_j=0$ and
$\sum_j\boldsymbol n_j\boldsymbol n_j^{\mathsf T}
=\frac43\mathbb{1}_{\mathbb R^3}$.
Jensen's inequality gives
$H(p)\geq-\log_2\sum_jp_j^2\geq\log_2 3$.
Equality requires $|\boldsymbol r|=1$ and a probability distribution
uniform on its support. The support must then have three elements.
Its zero component implies $\boldsymbol r=-\boldsymbol n_j$ for one
$j$. Thus the only inputs minimizing the output entropy are the four
pure states $\tau_{j,A}$.

For any input on $A^k$, including an entangled input, each conditional
outcome distribution in the entropy chain rule, for a history of
positive probability, is obtained by applying the same measurement
to a valid conditional single-qubit state. Hence
$H(Y^k)\geq k\log_2 3$. Equality forces the first marginal to be a
pure antipodal state. A state with a pure marginal factors across that
subsystem, so induction shows that all and only the minimum-entropy
inputs are $\tau_{j_1,A_1}\otimes\cdots\otimes\tau_{j_k,A_k}$.
Consequently
\begin{equation}
 \chi(\mathcal M^{\otimes k})\leq
 \log_2(4^k)-k\log_2 3=k\log_2(4/3),
 \label{sg:tetrahedral-capacity}
\end{equation}
and the uniform ensemble of these product states attains equality.
Every optimal ensemble must use minimum-entropy inputs and have a
uniform average output. The transition matrix from antipodal inputs
to outcomes is $T_{ij}=(1-\delta_{ij})/3$, with eigenvalues $1$ and
$-1/3$. Since $T^{\otimes k}$ is invertible and preserves the uniform
distribution, a uniform average output forces each merged letter
weight to be $4^{-k}$. After zero-probability letters and repetitions
are removed, the optimal ensemble is therefore unique and contains
exactly $4^k$ states. Its average is $\mathbb{1}_{A^k}/2^k$.
The argument also covers ensembles initially allowing mixed letters.

Writing $D=2^k$, this example already gives $D^2$ compulsory
nonorthogonal letters. It is entanglement breaking, has commuting
outputs of dimension $D^2$, and has zero quantum capacity.
\namedref{Theorem}{main:root-family} instead realizes a prescribed quadratic
alphabet in dimensions $(2d-1)\to d$ for every $d\ge2$, together with
the stated transmission, Choi-rank, and recovery properties. The
comparison concerns this combination of properties.

\subsection{Product vectors in the Stinespring subspace}

Write $S=\mathcal S$ for the subspace used in the main text.
Fix $d\geq2$, set $n=d+1$, and let
\begin{equation}
 B=\left\{u\in\mathbb C^n:\sum_{i=1}^n u_i=0\right\},
 \qquad E=\mathbb C^3.
 \label{sg:spaces}
\end{equation}
For distinct positive numbers $a_1,\ldots,a_n$, regard $z\in B\otimes E$
as an $n\times3$ array and define
\begin{equation}
 S=\left\{z\in B\otimes E:
 a_i^2z_{i0}-a_i z_{i1}+z_{i2}=0\quad(1\leq i\leq n)\right\}.
 \label{sg:subspace}
\end{equation}
For $i<j$ define the unit vectors
\begin{equation}
 u_{ij}=\frac1{\sqrt2}(e_i-e_j),\qquad
 b_{ij}=(1,a_i+a_j,a_i a_j),\qquad
 v_{ij}=\frac{b_{ij}}{\|b_{ij}\|}.
 \label{sg:root-environment}
\end{equation}
Here $e_i$ denotes the $i$th coordinate vector of $\mathbb C^n$.
A ray consists of all nonzero scalar multiples of a vector. After
normalization, a ray therefore specifies one pure state.

We state the separable-kernel construction in the coordinates needed
below and include a direct proof of this specialization.

\begin{fact}[Product vectors and dimension; specialization of
{\cite[Theorems~28 and~30]{ChenDjokovic2013ExtremePPT}}]
\label{sg:product-section}
The subspace $S$ has dimension $2d-1$.  Its nonzero product vectors lie on
exactly the $L=\binom{d+1}{2}$ rays
\begin{equation}
 \mathbb C(u_{ij}\otimes v_{ij}),\qquad 1\leq i<j\leq n.
 \label{sg:product-rays}
\end{equation}
These vectors span $S$.  The $2d-1$ vectors indexed by
$\{(1,j):2\leq j\leq n\}\cup\{(2,j):3\leq j\leq n\}$ already form a basis.
\end{fact}

\begin{proof}
We first count the independent constraints. An array in
$\mathbb C^{n\times3}$ must satisfy the $n$ row equations in
\namedeqref{Eq.}{sg:subspace} and three column-sum equations to belong to
$S$. If a linear combination of these equations vanished identically,
the coefficients of the three column-sum equations would form a fixed
vector $q\in\mathbb C^3$ satisfying
$q=c_i(a_i^2,-a_i,1)$ for every row $i$. The vectors
$(a_i^2,-a_i,1)$ are not proportional for distinct $a_i$. Thus $q=0$
and all $c_i=0$. The constraints are independent, and
$\dim S=3n-n-3=2d-1$.

Now let $u\otimes v$ be a nonzero product vector in $S$. The condition
$u\in B$ implies that at least two coordinates of $u$ are nonzero.
At every such coordinate, the row equation becomes
\begin{equation}
 v_0a_i^2-v_1a_i+v_2=0.
 \label{sg:polynomial}
\end{equation}
The polynomial in \namedeqref{Eq.}{sg:polynomial} is nonzero because $v\ne0$,
and its degree is at most two. It therefore vanishes at exactly two of
the distinct parameters in the support of $u$. Denote them by $a_i,a_j$.
The zero-sum condition makes $u$ proportional to $e_i-e_j$. The
polynomial is proportional to $(x-a_i)(x-a_j)$, so $v$ is proportional
to $(1,a_i+a_j,a_i a_j)$. Conversely, each vector listed in
\namedeqref{Eq.}{sg:product-rays} satisfies the row and column-sum equations.

To prove spanning, consider a linear relation among the stated
$2n-3$ candidates, and replace each normalized environment factor by
$b_{ij}$. This rescaling does not affect linear independence. For any
row $j\ge3$, only the candidates indexed by $(1,j)$ and $(2,j)$
contribute. Their environment factors are linearly independent: both
have first coordinate one, but their second coordinates differ.
The two coefficients must therefore vanish. Applying this argument to
all $j\ge3$ leaves only the coefficient of $(1,2)$, which also vanishes.
There are $\dim S$ independent candidates, so they form a basis.
\end{proof}

The relation to the construction of Chen and {\DJ}okovi{\'c}
can be seen directly. Let $P_B$ project onto the zero-sum hyperplane
and put
$q_i=(a_i^2,-a_i,1)$. Then
\[
 S=\ker_{B\otimes E}\!\left(\sum_{i=1}^{d+1}
 |(P_Be_i)\otimes q_i\rangle\langle(P_Be_i)\otimes q_i|\right).
\]
Any $d$ vectors among the $P_Be_i$ are independent. Any three $q_i$
are independent by the Vandermonde determinant. These are the
conditions used in the separable-kernel method of
Ref.~\cite[Theorems~28 and~30]{ChenDjokovic2013ExtremePPT}.
The zero-sum hyperplane also gives the tight-frame identity needed
to attain the Holevo bound; we verify that identity below.
For $d\ge4$, the kernel in Example~51 of the same reference has the
same dimension and number of product rays as $S$. The two subspaces
are nevertheless inequivalent under invertible local maps. The
orthogonal complement of that kernel contains no product vector,
whereas
\[
 S^\perp=\operatorname{span}\{(P_Be_i)\otimes q_i:1\leq i\leq d+1\}
\]
has a product-vector basis. For invertible local maps $F$ and $G$,
$((F\otimes G)S)^\perp=(F^{-\dagger}\otimes G^{-\dagger})S^\perp$;
so an invertible local map cannot change this distinction.

\subsection{The channel and its optimal ensemble}

Let $A=\mathbb C^{2d-1}$ and choose an isometry
$V_{A\to BE}$ with range $S$. For an explicit choice, form the matrix
$W$ whose columns are the basis vectors in
\namedref{Fact}{sg:product-section}, and set $V=W(W^\dagger W)^{-1/2}$.
The Gram matrix is positive definite because these columns are
independent.
Define the channels $\mathcal L_{A\to B}$ and
$\mathcal N_{t,d;A\to B}$ by
\begin{equation}
 \begin{aligned}
 \mathcal L(\rho_A)&=\operatorname{Tr}_E(V\rho_AV^\dagger),
 &\mathcal N_{t,d}&=\mathcal D_{t,d}\circ\mathcal L,\\
 \mathcal D_{t,d}(\sigma_B)&=
 t\sigma_B+(1-t)\operatorname{Tr}(\sigma_B)\frac{\mathbb{1}_B}{d}.
 \end{aligned}
 \label{sg:channels}
\end{equation}
The input signal vectors and their uniform average are
\begin{equation}
 \psi_{ij}=V^\dagger(u_{ij}\otimes v_{ij}),\qquad
 \rho_{\ast,A} =\frac1L\sum_{i<j}|\psi_{ij}\rangle\langle\psi_{ij}|.
 \label{sg:signals}
\end{equation}
The system $E$ is the three-dimensional environment of $\mathcal L$.
The additional depolarizing step generally requires a larger
environment for $\mathcal N_{t,d}$.
Write
\begin{equation}
 s_d(t)=H\left(t+\frac{1-t}{d},
              \underbrace{\frac{1-t}{d},\ldots,\frac{1-t}{d}}_{d-1}\right).
 \label{sg:depolarizing-entropy}
\end{equation}

\begin{theorem}[Exact capacity and compulsory nonorthogonal alphabet]
\label{sg:capacity}
For every $d\geq2$, every choice of distinct positive nodes, and every
$0<t\leq1$, the channel $\mathcal N_{t,d;A\to B}$ satisfies
\begin{equation}
 \begin{aligned}
 C(\mathcal N_{t,d})&=\chi(\mathcal N_{t,d})=\log d-s_d(t),\\
 \chi(\mathcal N_{t,d}\otimes \mathcal M)
 &=\chi(\mathcal N_{t,d})+\chi(\mathcal M)
 \end{aligned}
 \label{sg:capacity-formula}
\end{equation}
for every finite-dimensional channel $\mathcal M$.  Consequently
$C(\mathcal N_{t,d}\otimes \mathcal M)=\chi(\mathcal N_{t,d})+C(\mathcal M)$ as well.

Every Holevo-optimal one-use ensemble has, after discarding
zero-probability letters and merging repeated signals, exactly the
$L=d(d+1)/2$ states
$|\psi_{ij}\rangle\langle\psi_{ij}|$, each with probability $1/L$.
Its average is the unique state $\rho_{\ast,A}$ in \eqref{sg:signals}, and
$\rho_{\ast,A}>0$.  The signal set is nonorthogonal; its nonzero-overlap graph
is the connected line graph of $K_{d+1}$.  Signals associated with
disjoint edges are orthogonal.
\end{theorem}

\begin{proof}
The complete-graph Laplacian gives
\begin{equation}
 \sum_{i<j}|u_{ij}\rangle\langle u_{ij}|=\frac n2 \mathbb{1}_B,
 \qquad
 \frac1L\sum_{i<j}|u_{ij}\rangle\langle u_{ij}|=\frac1d\mathbb{1}_B.
 \label{sg:tight-root-frame}
\end{equation}
Thus the uniform signal ensemble in \eqref{sg:signals} has average
output $\mathbb{1}_B/d$, and all of its output entropies equal $s_d(t)$.
It attains the first value in \eqref{sg:capacity-formula} at one use.
Conversely, preprocessing cannot increase the Holevo quantity.  King's
depolarizing additivity theorem \cite{KingDepolarizing2003} therefore gives
\begin{align}
 \chi(\mathcal N_{t,d}\otimes \mathcal M)
 &\leq\chi(\mathcal D_{t,d}\otimes \mathcal M)\\
 &=\log d-s_d(t)+\chi(\mathcal M).
 \label{sg:additivity-bound}
\end{align}
Independent optimal ensembles attain the reverse inequality.
Applying the resulting equality successively to the $n$ factors of
$\mathcal N_{t,d}$ gives
\[
 \chi(\mathcal N_{t,d}^{\otimes n}\otimes\mathcal M^{\otimes n})
 =n\chi(\mathcal N_{t,d})+\chi(\mathcal M^{\otimes n}).
\]
Division by $n$ and regularization prove both assertions about
classical capacity. This step requires no additivity assumption on
$\mathcal M$.

For the equality classification, every ensemble obeys
\begin{equation}
 \chi\bigl(\{p_x,\mathcal N_{t,d}(\rho_x)\}\bigr)
 \leq\log d-s_d(t).
 \label{sg:entropy-saturation}
\end{equation}
The two terms in the Holevo expression are bounded separately:
the average-output entropy is at most $\log d$, and each signal-output
entropy is at least $s_d(t)$. Equality therefore requires average
output $\mathbb{1}_B/d$ and signal-output entropy $s_d(t)$ for every
positive-probability letter. Moreover,
$S(\mathcal D_{t,d}(\sigma_B))=s_d(t)$ holds exactly when $\sigma_B$
is pure. To see this, decompose a mixed $\sigma_B$ into distinct pure
spectral states. Their depolarized outputs are distinct because $t>0$,
and all have entropy $s_d(t)$. Strict entropy concavity makes the
entropy of their nontrivial mixture strictly larger. This argument
also applies at $t=1$.

A pure input has pure $\mathcal L$-output if and only if its image under $V$ is a
product vector.  \namedref{Fact}{sg:product-section} classifies these inputs
as precisely the $\psi_{ij}$ rays.  A mixed input cannot have a pure $\mathcal L$-output. Indeed, purity
would force every positive-weight spectral component to produce that
same output. The product-vector classification provides only one input
ray for each pure output, so all spectral components would lie on the
same ray. The input would then be pure. Thus every optimal signal,
even in an optimization that initially allows mixed states, is one of
the projectors $|\psi_{ij}\rangle\langle\psi_{ij}|$.

If $w_{ij}$ are the merged signal probabilities, equality of the
average output is equivalent, because $t>0$, to
\begin{equation}
 \sum_{i<j}w_{ij}|u_{ij}\rangle\langle u_{ij}|=\frac1d\mathbb{1}_B.
 \label{sg:weights}
\end{equation}
Embed this identity in $\mathbb C^n$.  Its $(i,j)$ entry for $i<j$ is
$-w_{ij}/2=-1/(dn)$, because the orthogonal projection onto $B$ is
$\mathbb{1}_{\mathbb C^n}-\boldsymbol{1}\boldsymbol{1}^\dagger/n$,
where $\boldsymbol{1}=(1,\ldots,1)^{\mathsf T}$. Hence every weight
is $w_{ij}=2/(dn)=1/L$. The same off-diagonal calculation also shows
that the output projectors are linearly independent.
The input vectors span $A$ by \namedref{Fact}{sg:product-section}, so their
strictly positive uniform average is faithful.

Finally,
\begin{equation}
 \langle\psi_{ij},\psi_{k\ell}\rangle
 =\langle u_{ij},u_{k\ell}\rangle
  \langle v_{ij},v_{k\ell}\rangle.
 \label{sg:signal-overlap}
\end{equation}
All coordinates of the environment vectors are positive.  Their
overlaps never vanish, whereas two distinct root vectors have nonzero
overlap exactly when their edges share a vertex.  This is the line
graph of $K_n$, which is connected for $n\geq3$.
\end{proof}

\subsection{Alphabet size and the full output image}

The quadratic compulsory size can be compared with a general bound.
Some Holevo-optimal ensemble always has at most $d_B^2$ outputs.
Indeed, let $\sigma_{\ast,B}$ be an optimal average output. Every
positive-weight member $\omega_{x,B}$ of an optimal ensemble obeys
\[
 D(\omega_{x,B}\Vert\sigma_{\ast,B})=\chi(\mathcal N)
\]
\cite{SchumacherWestmoreland2001}. Carath\'eodory's theorem in the real
affine space of trace-one Hermitian operators expresses
$\sigma_{\ast,B}$ as a convex combination of at most $d_B^2$ of these
outputs. The relative-entropy equality ensures that the new ensemble
has the same Holevo information. Thus $d(d+1)/2$ has the maximal
quadratic order permitted by this general output-dimension bound;
no optimal leading constant is asserted.

\begin{corollary}[The full output image is not a polytope]
\label{famrev:nonpolytopic}
For every $d\geq2$, every choice of distinct positive nodes, and every
$0<t\leq1$, the set
\[
 \{\mathcal N_{t,d}(\rho_A):\rho_A\geq0,
       \operatorname{Tr}(\rho_A)=1\}
\]
is not a polytope.
\end{corollary}

\begin{proof}
We use the following consequence of the vertex lemma of Fukuda,
Nechita, and Wolf \cite[Lemma~3.2]{FukudaNechitaWolf2015Images}:
if two pure inputs of a channel have distinct outputs that are vertices
of the channel's full image, those input vectors are orthogonal.
For completeness, the lemma follows by restricting the channel to the
span of the two vectors. The image of this qubit state space is an
ellipsoid. If it contains a vertex of the full image, it must be a point
or a segment. In the nonconstant case, the restriction has the form
\[
 \mathcal T(\rho)
 =\langle x|\rho|x\rangle\,\mathcal T(|x\rangle\langle x|)
  +\langle x_\perp|\rho|x_\perp\rangle\,
       \mathcal T(|x_\perp\rangle\langle x_\perp|),
\]
where $x$ is a pure preimage of the vertex and $x_\perp$ is its
orthogonal unit vector in that two-dimensional span. Distinct vertex
images must therefore arise from the two orthogonal endpoint inputs.

Now $\mathcal L(|\psi_{12}\rangle\langle\psi_{12}|)
=|u_{12}\rangle\langle u_{12}|$ and
$\mathcal L(|\psi_{13}\rangle\langle\psi_{13}|)
=|u_{13}\rangle\langle u_{13}|$ are distinct
pure states, whereas
\[
 \langle\psi_{12}|\psi_{13}\rangle
 =\frac12\langle v_{12}|v_{13}\rangle\ne0.
\]
Pure states are extreme in any convex set of density operators that
contains them. Were the full image of $\mathcal L$ a polytope, both
outputs would consequently be vertices, contradicting the lemma.
Finally, for $t>0$, the map
$\sigma_B\mapsto t\sigma_B+(1-t)\mathbb{1}_B/d$ is an affine bijection
on the trace-one Hermitian operators. An affine bijection preserves
whether a convex set is a polytope, proving the claim for
$\mathcal N_{t,d}$.
\end{proof}

Thus the convex hull of the optimal outputs is a proper subset of the
full output image. This distinguishes the family from a classical--quantum
channel, whose image is the convex hull of finitely many prepared
states. Nonpolytopic images can also occur for entanglement-breaking
channels. We therefore use a separate Choi-state calculation below
to certify entanglement preservation in the stated noise range.

\subsection{Input sectors, output sectors, and degradability}

An input pinching removes coherences between mutually orthogonal
subspaces. We call it nontrivial when more than one of its projectors
is nonzero. An isometric input subspace means a subspace on which the
channel has the form $\rho\mapsto U\rho U^\dagger$ for one isometry
$U$. This is a statement about the restriction of one channel use;
it does not exclude a positive quantum capacity obtained by coding
over many uses.

\begin{proposition}[Absence of sectors and degradability]
\label{sg:structure}
For $d\geq2$ and $0<t\leq1$, the channel $\mathcal N_{t,d}$ has no nontrivial input
pinching $\mathcal P$ satisfying $\mathcal N_{t,d}=\mathcal N_{t,d}\circ\mathcal P$, and no
nontrivial output projector commuting with every channel output.
Neither $\mathcal L$ nor $\mathcal N_{t,d}$ has an isometric input subspace of dimension at
least two.  The channel $\mathcal N_{t,d}$ is not degradable, and its complement is
not entanglement breaking.  For $0<t<1$, its normalized Choi matrix is
strictly positive and has rank $d(2d-1)$.
\end{proposition}

\begin{proof}
Suppose first that $\mathcal N_{t,d}=\mathcal N_{t,d}\circ\mathcal P$, where
$\mathcal P(\rho)=\sum_\alpha P_\alpha\rho P_\alpha$ is an orthogonal
pinching.  Since $\mathcal D_{t,d}$ is injective for $t>0$, this gives
$\mathcal L=\mathcal L\circ\mathcal P$.  Apply the equality to a signal
$|\psi_{ij}\rangle\langle\psi_{ij}|$.  Its output is pure, so every
nonzero projected vector $P_\alpha\psi_{ij}$ must produce the same
pure output.  The unique-preimage statement in the proof of
\namedref{Theorem}{sg:capacity} makes it proportional to $\psi_{ij}$.
Consequently each signal belongs to one pinching sector.  Overlapping
signals belong to the same sector; their overlap graph is connected,
and they span $A$.  Thus the pinching is trivial.

If a projector $F$ commutes with every $\mathcal N_{t,d}$-output, it commutes with
every root projector $|u_{ij}\rangle\langle u_{ij}|$.  Each root is
therefore an eigenvector of $F$.  Overlapping roots have the same
eigenvalue.  Their connected overlap graph and their span $B$ imply
that $F$ is scalar.  An isometric input subspace for $\mathcal L$ would supply
infinitely many pure-output input rays, contrary to
\namedref{Fact}{sg:product-section}.  For $t<1$, $\mathcal N_{t,d}$ has no pure output
at all; for $t=1$ it equals $\mathcal L$.

For $0<t<1$, put $d_A=2d-1$ and take a reference $R\simeq A$.
The normalized Choi matrix is
\begin{equation}
 J_{\mathcal N_{t,d}}=tJ_{\mathcal L}
 +(1-t)\frac{\mathbb{1}_R}{d_A}\otimes\frac{\mathbb{1}_B}{d}>0.
 \label{sg:full-choi}
\end{equation}
Its minimal environment dimension is $d_A d$.  Every pure input has a
full-rank output of rank $d$.  The full-output support argument for
degradable channels \cite{CubittRuskaiSmith2008} now rules out
degradability.  For completeness, suppose a degrading channel
$\mathcal T_{B\to E'}$ existed for a minimal complement.  On a pure input let
$\omega_B=\mathcal N_{t,d}(|\varphi\rangle\langle\varphi|_A)>0$ and
$\omega_{E'}=\mathcal N_{t,d}^c(|\varphi\rangle\langle\varphi|_A)=\mathcal T(\omega_B)$.
The two reductions of the pure Stinespring output have the same
nonzero spectrum, so the support $F$ of $\omega_{E'}$ has dimension $d$.
Since
$\omega_B\geq c \mathbb{1}_B$ for some $c>0$, positivity gives
$\mathcal T(\omega_B)\geq c\mathcal T(\mathbb{1}_B)$, so
$\mathcal T(\mathbb{1}_B)$ and hence every $\mathcal T$-output are
supported on $F$.  All complementary outputs would then be supported on $F$. The
Stinespring isometry could consequently be restricted to an environment
of dimension $d$, contradicting its minimal environment dimension
$d_A d>d$.

The undepolarized channel $\mathcal L$ is nondegradable as well.  If a degrading
channel from $B$ to $E$ had Kraus operators $T_\alpha$, pure output
states would require
\begin{equation}
 T_\alpha u_{ij}=c_{\alpha,ij}v_{ij}.
 \label{sg:degrading-pure}
\end{equation}
For any three distinct nodes, the vectors
$v_{ij},v_{jk},v_{ik}$ are linearly independent.  To see this, identify
their unnormalized vectors with the coefficients of
$(x-a_i)(x-a_j)$, $(x-a_j)(x-a_k)$, and $(x-a_i)(x-a_k)$ and evaluate
a linear relation successively at $a_i,a_j,a_k$.
The root identity $u_{ij}+u_{jk}=u_{ik}$ then forces all three
coefficients in \eqref{sg:degrading-pure} to vanish.  Every root lies
in such a triple, and the roots span $B$.  Thus all $T_\alpha$ would
be zero, a contradiction.

There is also a direct dimension proof that the complement is not
entanglement breaking, valid for any channel from an input of
dimension $d_A>d$ to a $d$-dimensional output.  A complementary channel
has at most $d$ Kraus operators, so its Choi matrix has rank at most
$d$, while its input marginal has rank $d_A$.  A separable positive operator has rank at least the rank of either
marginal. To verify this, choose a basis of product vectors for its
range from a finite separable decomposition. The local factors of
these basis vectors span the corresponding marginal supports: a local
vector orthogonal to all of those factors annihilates the whole range
and hence the marginal. Each marginal support therefore has dimension
at most the number of basis vectors. The complementary Choi matrix
violates this necessary condition for separability, because
$d_A=2d-1>d$.
\end{proof}

\subsection{Entanglement and quantum transmission}

We now choose $a_i=i$. For every $d$, the same two-dimensional input
subspace yields a negative eigenvalue of the partially transposed Choi
matrix and a positive coherent-information bound. We use NPT to mean
that the partial transpose has at least one negative eigenvalue.

\begin{proposition}[Explicit NPT and quantum-capacity bounds]
\label{sg:npt-quantum}
For the nodes $a_i=i$, define
\begin{equation}
 \nu=\frac1{730}(\sqrt{527061}-1)=0.9931365333\ldots.
 \label{sg:nu}
\end{equation}
The channel $\mathcal N_{t,d}$ has NPT Choi matrix whenever
\begin{equation}
 t>\frac{1}{1+d\nu}.
 \label{sg:npt-range}
\end{equation}
In particular $t=1/2$ gives a non-entanglement-breaking channel in
every output dimension $d\geq2$.

Let
\begin{equation}
 q_0=h_2\!\left(\frac{367}{730}\right)
      -h_2\!\left(\frac1{730}(365+19\sqrt{364})\right)
      =0.9669639382\ldots.
 \label{sg:q0}
\end{equation}
For $\epsilon=1-t$, its unassisted quantum capacity obeys
\begin{equation}
 Q(\mathcal N_{t,d})\geq
 \max\left\{0,\ q_0-2\epsilon
      -(1+\epsilon)h_2\!\left(\frac{\epsilon}{1+\epsilon}\right)\right\}.
 \label{sg:quantum-bound}
\end{equation}
Consequently $Q(\mathcal N_{t,d})>0.28$ qubits per use for every $d\geq2$ and
$9/10\leq t\leq1$.
\end{proposition}

\begin{proof}
Use the two input rays $\psi_{12},\psi_{13}$.  Write
\begin{equation}
 r=\langle u_{12},u_{13}\rangle=\frac12,\qquad
 c=\langle v_{12},v_{13}\rangle=\frac{19}{\sqrt{364}},\qquad
 \kappa=\sqrt{1-r^2c^2}.
 \label{sg:subcode-overlaps}
\end{equation}
Choose orthonormal input vectors
$\xi_0=\psi_{12}$ and
$\xi_1=(\psi_{13}-rc\psi_{12})/\kappa$, and output vectors
$f_0=u_{12}$ and
$f_1=(u_{13}-ru_{12})/\sqrt{1-r^2}$.
Set $A_0=\operatorname{span}\{\xi_0,\xi_1\}$ and
$B_0=\operatorname{span}\{f_0,f_1\}$. A basis of the two-dimensional
environment support of this restriction consists of $v_{12}$ and
$(v_{13}-cv_{12})/\sqrt{1-c^2}$. In these bases, the restriction
$\mathcal K_{A_0\to B_0}$ of $\mathcal L$ has the two Kraus operators
\begin{equation}
 K_0=\begin{pmatrix}1&0\\0&\frac{19}{\sqrt{365}}\end{pmatrix},\qquad
 K_1=\begin{pmatrix}0&\frac1{\sqrt{365}}\\0&\frac{\sqrt3}{\sqrt{365}}\end{pmatrix}.
 \label{sg:subcode-kraus}
\end{equation}
In particular these operators satisfy $K_0^\dagger K_0+K_1^\dagger
K_1=\mathbb{1}_{A_0}$.

Form the normalized Choi matrix of $\mathcal K$ using a maximally
entangled state of the two-dimensional reference $R$ and the input
$A_0$, in the bases just chosen. Take the partial transpose on $B_0$
in the basis $f_0,f_1$, and compress it to
the span of $|0\rangle_R|f_1\rangle_B$ and
$|1\rangle_R|f_0\rangle_B$.  The resulting matrix is
\begin{equation}
 \frac12\begin{pmatrix}0&a\\a&b\end{pmatrix},\qquad
 a=\frac{19}{\sqrt{365}},\quad b=\frac1{365}.
 \label{sg:npt-compression}
\end{equation}
After depolarization in the full output space $B$, it becomes
\begin{equation}
 \frac12\left[
 t\begin{pmatrix}0&a\\a&b\end{pmatrix}
   +\frac{1-t}{d}\mathbb{1}_2\right].
 \label{sg:noisy-npt-compression}
\end{equation}
The smaller eigenvalue is
$\tfrac12((1-t)/d-t\nu)$, because
$\nu=(\sqrt{b^2+4a^2}-b)/2$.  It is negative precisely under
\eqref{sg:npt-range}. Restricting the input to $A_0$ corresponds, up to normalization, to
compressing the reference system of the full Choi matrix. This local
compression preserves positivity of an output partial transpose.
A negative eigenvalue for the restricted channel therefore certifies
that the full channel's Choi matrix is NPT.
Since $\nu>1/2$, the choice $t=1/2$ works for all
$d\geq2$.

For the input state $\mathbb{1}_{A_0}/2$ of the subcode, the output and environment
states are
\begin{equation}
 \mathcal K(\frac12\mathbb{1}_{A_0})=\frac1{730}
       \begin{pmatrix}366&\sqrt3\\\sqrt3&364\end{pmatrix},
 \qquad
 \mathcal K^c(\frac12\mathbb{1}_{A_0})=\frac1{730}
       \begin{pmatrix}726&19\sqrt3\\19\sqrt3&4\end{pmatrix}.
 \label{sg:subcode-states}
\end{equation}
Their spectra are respectively
$(367/730,363/730)$ and
$((365+19\sqrt{364})/730,(365-19\sqrt{364})/730)$.
The coherent information is therefore $q_0$ in \eqref{sg:q0}.

Let $\omega_{RB}$ be the joint reference-output state of a purification
of this subcode input under $\mathcal L$.  Under $\mathcal N_{t,d}$ it becomes
\begin{equation}
 \begin{aligned}
 \omega^{(t)}_{RB}
   &=t\omega_{RB}
     +(1-t)(\tfrac12\mathbb{1}_R)\otimes(\tfrac1d\mathbb{1}_B),\\
 \frac12\|\omega^{(t)}_{RB}-\omega_{RB}\|_1&\leq1-t.
 \end{aligned}
 \label{sg:subcode-noise}
\end{equation}
The coherent information of this input is $-S(R\mid B)$.
The reference dimension remains two for every $d$.
Winter's conditional-entropy continuity bound
\cite[Lemma~2]{Winter2016} gives \eqref{sg:quantum-bound}, using the
one-use coherent-information lower bound on unassisted quantum
capacity \cite{Devetak2005}.  The subtracted continuity term increases with $\epsilon$. At
$\epsilon=1/10$, it equals $0.6834466856\ldots$, leaving the
lower bound $0.2835172525\ldots>0.28$. The same strict bound
therefore holds throughout $9/10\le t\le1$.
For an exact numerical certificate, squaring the endpoints gives
\[
 \frac{19078784028338}{10^{12}}<\sqrt{364}<
 \frac{19078784028339}{10^{12}}.
\]
For a positive rational $x$, write $x=2^ky$ with $1\leq y\leq2$,
set $z=(y-1)/(y+1)$, and put
$s_N(z)=2\sum_{j=0}^{N-1}z^{2j+1}/(2j+1)$.
The elementary series for the logarithm gives
\begin{equation}
 s_N(z)\leq\ln y
 \leq s_N(z)+\frac{2z^{2N+1}}{(2N+1)(1-z^2)}.
 \label{sg:log-certificate}
\end{equation}
Taking $y=2$ also bounds $\ln2$. With $N=40$, rational interval
arithmetic gives $q_0>9669639/10^7$ and
$1/5+(11/10)h_2(1/11)<6834467/10^7$. Their difference is greater
than $2835172/10^7>0.28$. Thus the displayed strict lower bound
requires no numerical optimization.
\end{proof}

\begin{remark}[What the construction establishes]
\label{sg:scope}
For $d\geq3$ the number of compulsory signal rays exceeds the input
dimension: $d(d+1)/2>2d-1$.  This is a compulsory nonorthogonal
alphabet, with a unique faithful average, for a universally
Holevo-additive channel. For the choice $a_i=i$, at $t=1/2$,
the Choi matrix is positive definite and NPT, the
channel is nondegradable, and it has neither a preserved nontrivial
input pinching nor a nontrivial output sector.  The interval $9/10\leq t<1$ additionally
has a dimension-independent positive quantum-capacity lower bound.
The additivity theorem used in the construction is King's theorem;
the finite product-vector count is the separable-kernel specialization
in \namedref{Fact}{sg:product-section}, verified here by an elementary
quadratic-polynomial argument. The transfer of additivity here depends on attaining the parent
channel's Holevo value; a finite set of product rays alone does not
supply that conclusion.
\namedref{Section}{sg:tetrahedral-comparison} shows that a unique quadratic
alphabet is already available from tensor powers of a measurement
channel \cite{DallArnoDArianoSacchi2011}. The claim here concerns its
coexistence with the smaller output dimension and the quantum
transmission and recovery properties just established.
\end{remark}

\subsection{Quantum transmission from the classical optimal average}

\begin{proposition}[The optimal classical average also gives a quantum bound]
\label{sg:average-quantum}
For any distinct positive nodes and the optimal classical average
$\rho_{\ast,A}$, put
$\sigma_E=L^{-1}\sum_{i<j}|v_{ij}\rangle\langle v_{ij}|$.
Then
\begin{equation}
 I_{\mathrm c}(\rho_{\ast,A},\mathcal L)
 =\log d-S(\sigma_E)>\log\!\left(\frac{d}{3}\right).
 \label{sg:average-coherent}
\end{equation}
In particular, $Q(\mathcal L)>0$ for every $d\geq3$. For
$0<t\leq1$, the depolarized channel obeys
\begin{align}
 Q(\mathcal N_{t,d})&\geq\max\bigl\{0,
 t[\log d-S(\sigma_E)]\nonumber\\
 &\hspace{27mm}-(1-t)S(\rho_{\ast,A})-h_2(t)\bigr\}\nonumber\\
 &\geq\max\bigl\{0,
 t\log(d/3)-(1-t)\log(2d-1)-h_2(t)\bigr\}.
 \label{sg:average-quantum-bound}
\end{align}
\end{proposition}

\begin{proof}
The uniform ensemble has output $\mathbb{1}_B/d$ and complementary
output $\sigma_E$. Every entry of every $v_{ij}$ is strictly positive,
so $\sigma_E$ has strictly positive off-diagonal entries and differs
from $\mathbb{1}_E/3$. The maximum-entropy characterization gives
$S(\sigma_E)<\log_2 3$, proving \namedeqref{Eq.}{sg:average-coherent}.

Let $|\phi\rangle_{RA}$ purify $\rho_{\ast,A}$. Define its reference
marginal and the joint reference--output state by
\begin{align*}
 \rho_{\ast,R}&=\operatorname{Tr}_A(|\phi\rangle\langle\phi|_{RA}),\\
 \omega_{RB}&=(\id_R\otimes\mathcal L)(|\phi\rangle\langle\phi|_{RA}).
\end{align*}
Then $S(\omega_{RB})=S(\sigma_E)$, $\omega_B=\mathbb{1}_B/d$,
and the depolarized joint state is
$\omega^{(t)}_{RB}=t\omega_{RB}+(1-t)\rho_{\ast,R}\otimes\mathbb{1}_B/d$.
The entropy bound for a mixture gives
\[
 S(\omega^{(t)}_{RB})
 \leq h_2(t)+tS(\sigma_E)
 +(1-t)\bigl[S(\rho_{\ast,A})+\log d\bigr].
\]
Its output marginal remains $\mathbb{1}_B/d$. Subtracting the last
display from $\log d$ bounds its coherent information from below;
the quantum coding theorem then proves the first inequality in
\namedeqref{Eq.}{sg:average-quantum-bound}. The second uses
$S(\sigma_E)\leq\log_2 3$ and
$S(\rho_{\ast,A})\leq\log_2(2d-1)$.
\end{proof}

This bound can be stronger than the fixed subcode bound in large
dimension. In particular, for any fixed $t>1/2$ its right-hand side
eventually becomes positive, since the coefficient of $\log_2d$ is
$2t-1$. Neither bound is an exact formula for quantum capacity.

\subsection{Output processing and separate measurements}

We now prove that preserving the Holevo value of the constructed
channel forces reversibility on its entire output system. The recovery
equivalence is due to Petz
\cite{Petz1988Sufficiency}. Its finite-dimensional form and application
to Holevo information are stated in
Ref.~\cite[Theorem~3 and Example~4]{HaydenJozsaPetzWinter2004}.
For the final step, the pure output vectors span $B$ and their
overlap graph is connected. The corresponding reversibility result is
given in Ref.~\cite[Proposition~2 and Lemma~4]{Shirokov2013Reversibility}.
We also prove this step directly with Kraus operators.

\begin{proposition}[Decoding gap and output-processing rigidity]
\label{sg:decoding-rigidity}
Let $d\geq2$, let the nodes be distinct and positive, and let
$0<t\leq1$. For the channel
$\mathcal N_{t,d;A\to B}$ of \namedref{Theorem}{sg:capacity}, let
$C_{\mathrm{meas}}(\mathcal N_{t,d})$ be the supremum of $I(X:Y)$
over finite one-use input ensembles $\{p_x,\rho_{x,A}\}$ and one
positive-operator-valued measurement $\{M_y\}$ on $B$, where
$p(y\mid x)=\operatorname{Tr}(M_y\mathcal N_{t,d}(\rho_{x,A}))$.
Then the supremum is attained, and
\begin{equation}
 C_{\mathrm{meas}}(\mathcal N_{t,d})
 <\chi(\mathcal N_{t,d})=C(\mathcal N_{t,d}).
 \label{sg:measurement-gap}
\end{equation}
For every finite-dimensional channel $\mathcal T_{B\to B'}$,
\begin{equation}
 \begin{aligned}
 &\chi(\mathcal T\circ\mathcal N_{t,d})=\chi(\mathcal N_{t,d})\\
 &\quad\Longleftrightarrow\quad
 \exists\text{ a channel }\mathcal R_{B'\to B}:
 \ \mathcal R\circ\mathcal T=\id_B.
 \end{aligned}
 \label{sg:output-rigidity}
\end{equation}
\end{proposition}

\begin{proof}
We first prove \namedeqref{Eq.}{sg:output-rigidity}. A channel left inverse gives
the equality by data processing in both directions. Conversely,
choose an input ensemble attaining
$\chi(\mathcal T\circ\mathcal N_{t,d})$. Equality forces that ensemble
also to be optimal for $\mathcal N_{t,d}$, so
\namedref{Theorem}{sg:capacity} gives precisely the uniform output ensemble
\begin{equation}
 \sigma_B^{ij}=tP_B^{ij}+(1-t)\frac{\mathbb{1}_B}{d},
 \qquad P_B^{ij}=|u_{ij}\rangle\langle u_{ij}|,
 \qquad i<j.
 \label{sg:rigidity-output-states}
\end{equation}
All probabilities are positive. Its average is
$\pi_B=\mathbb{1}_B/d$, and its Holevo loss under $\mathcal T$ is
\[
 \frac1L\sum_{i<j}\left[
 D(\sigma_B^{ij}\Vert\pi_B)
 -D\bigl(\mathcal T(\sigma_B^{ij})\Vert\mathcal T(\pi_B)\bigr)
 \right]=0.
\]
Every summand is nonnegative. Equality in each relative-entropy
data-processing inequality gives the same Petz recovery map, because
the reference state $\pi_B$ is the same in every term.
Let $\tau_{\ast,B'}=\mathcal T(\pi_B)$. On its support, the common
recovery map is
\[
 \mathcal R(X_{B'})
 =\pi_B^{1/2}\mathcal T^\dagger\!\left(
    \tau_{\ast,B'}^{-1/2}X_{B'}\tau_{\ast,B'}^{-1/2}
   \right)\pi_B^{1/2}.
\]
The inverse is taken only on that support, where the map is
trace preserving. Extend it to all of $B'$ by discarding cross terms
between the support and its orthogonal complement, and by mapping
the trace on the complement to a fixed state on $B$. The extension
is a channel and recovers every $\sigma_B^{ij}$ as well as their
average $\pi_B$. Thus $\mathcal F=\mathcal R\circ\mathcal T$ fixes
each $P_B^{ij}$, since $t>0$.

For Kraus operators $F_\ell$ of $\mathcal F$, purity implies
$F_\ell u_{ij}=c_{\ell,ij}u_{ij}$, with
$\sum_\ell|c_{\ell,ij}|^2=1$. Trace preservation gives
\[
 \langle u_{ij}|u_{k\ell}\rangle
 =\left(\sum_r\overline{c_{r,ij}}c_{r,k\ell}\right)
   \langle u_{ij}|u_{k\ell}\rangle.
\]
If the two roots have nonzero overlap, their unit coefficient
vectors have inner product one and hence are equal. Connectivity
propagates this equality to all roots. Since the roots span $B$,
each $F_\ell$ acts as the same scalar on all of $B$.
Trace preservation then gives $\mathcal F=\id_B$.

We next show that the supremum defining $C_{\mathrm{meas}}$ is a
maximum. For each fixed finite ensemble, Davies' theorem supplies an
optimal measurement with at most $d^2$ outcomes \cite{Davies1978}.
The reduction for finite measurements also has a direct proof.
If there are more than $d^2$ nonzero effects, they are linearly
dependent as Hermitian operators: $\sum_y a_yM_y=0$ for real
coefficients $a_y$ that are not all zero. Replace each effect by
$(1+ta_y)M_y$. Normalization is unchanged, and positivity permits a
closed interval of $t$ around zero. For a fixed ensemble, each
outcome's contribution to mutual information scales by $1+ta_y$;
the probability ratio inside its logarithm is unchanged. Mutual
information is therefore affine in $t$. At least one endpoint of the
allowed interval does not lower it, and an effect vanishes at that
endpoint. Repetition leaves at most $d^2$ effects.

For a fixed measurement with $r$ outcomes, associate an input state
with the first $r-1$ conditional probabilities and the entropy of the
full conditional distribution. These form a vector in $\mathbb R^r$.
Carath\'eodory's theorem preserves its ensemble average using at most
$r+1$ input states. This preserves both the outcome distribution and
the average conditional entropy, and hence preserves $I(X:Y)$.
We may therefore restrict the joint optimization to at most $d^2$
measurement outcomes and $d^2+1$ input states. Pad shorter lists with
zero effects and zero probabilities. The resulting parameter space
is compact, and mutual information is continuous on it, including
zero-probability outcomes. The maximum is attained.

If the maximum equalled $\chi(\mathcal N_{t,d})$, the attaining
measurement channel $\mathcal M_{B\to Y}$ would satisfy
$\chi(\mathcal M\circ\mathcal N_{t,d})
=\chi(\mathcal N_{t,d})$. \namedeqref{Equation}{sg:output-rigidity} would
then give a channel left inverse for $\mathcal M$. This is impossible
for $d\geq2$: a measurement followed by any channel is
entanglement breaking, whereas $\id_B$ preserves a maximally
entangled state on $B$ and a $d$-dimensional reference. This proves
the gap. Equivalently, the single-system Holevo bound cannot be
saturated because the forced output states
\eqref{sg:rigidity-output-states} do not commute
\cite[Example~9]{HaydenJozsaPetzWinter2004}.
\end{proof}

\namedeqref{Equation}{sg:measurement-gap} compares the full capacity with
the rate obtained from a fixed measurement applied separately to
each channel output, followed by classical coding. The separation is strict for each channel in the stated range,
although the proof does not give a uniform numerical gap. Product
input codewords attain capacity with collective decoding. Restricting
the receiver to one fixed measurement applied separately at each use
gives the smaller rate $C_{\mathrm{meas}}$. \namedeqref{Equation}{sg:output-rigidity}
concerns preservation of the one-use Holevo information under the
additional channel. No equivalence for preservation of the
regularized capacity after arbitrary output processing is asserted.

\section{Recorded relaxation toward different ground states}
\label{dimension:section}

We next consider channels that choose between several amplitude-damping
maps acting on the same input. The maps may have different ground
states, and their ground-state projectors need not commute. The choice
of map is independent of the input. A classical register tells the
receiver which map acted. This record is included in the channel
output throughout the analysis. For input dimension $d$ and $L$
branches, the stated output dimension is $Ld$.

\subsection{Entropy minimization for each branch and a common optimal ensemble}

Fix $d\ge2$. Let $A$ and $B_0$ be identified copies of $\mathbb C^d$, let
$\pi_A=\mathbb{1}_A/d$, and choose unit ground vectors $g_j$,
probabilities $q_j>0$ with $\sum_{j=1}^Lq_j=1$, and damping
parameters $0\leq\gamma_j\leq1$. Put $P_j=|g_j\rangle\langle g_j|$,
$r_j=1-\gamma_j$, and $c_j=2\sqrt{\gamma_jr_j}$. Define
\begin{equation}
 \begin{aligned}
 K_{j,0}&=P_j+\sqrt{r_j}(\mathbb{1}_A-P_j),\\
 \mathcal A_{j;A\to B_0}(\rho_A)
 &=K_{j,0}\rho_AK_{j,0}^\dagger+\gamma_j\operatorname{Tr}
       ((\mathbb{1}_A-P_j)\rho_A)P_j ,
 \end{aligned}
 \label{dimension:branch}
\end{equation}
where the identified output copy is understood. We write
$\mathcal A^{(d)}_{\gamma,g}$ when displaying the parameters of one
branch, and set
\begin{equation}
 \mathcal F_{A\to JB_0}(\rho_A)
 =\sum_{j=1}^Lq_j|j\rangle\langle j|_J\otimes\mathcal A_j(\rho_A).
 \label{dimension:channel}
\end{equation}
The label $J$ is available at the output, but the input has no branch
label. For a channel $\mathcal N$, write
$\widehat S_{\mathcal N}(\rho)$ for the minimum average output entropy
among pure-state ensembles with average $\rho$. Thus the constrained
Holevo information is
$\chi_{\mathcal N}(\rho)=S(\mathcal N(\rho))-\widehat S_{\mathcal N}(\rho)$.
The scalar function needed for the branch optimization is
\[
 W(c)=h_2\!\left(\frac12\bigl(1+\sqrt{1-c^2}\bigr)\right),
 \qquad 0\leq c\leq1.
\]
This function is increasing and convex. For example, differentiation
gives
\[
 W''(c)=\frac1{\ln2}\int_0^1
 \frac{t^2}{1-t^2+c^2t^2}\,dt>0,\qquad 0<c\le1,
\]
and $W'(0)=0$. These properties will control the average entropy of
the signal outputs.

\begin{fact}[Minimum branch entropy and correlated inputs
{\cite[Lemma~4.3, Corollary~5.1, and Lemma~5.4]{Tang2026}}]
\label{dimension:branch-roofs}
For every input state $\rho_A$ and every finite-dimensional partner
channel $\mathcal M_{A'\to B'}$,
\begin{align}
 \widehat S_{\mathcal A_j}(\rho_A)
 &=W\!\left(c_j[1-\operatorname{Tr}(P_j\rho_A)]\right),\nonumber\\
 \widehat S_{\mathcal A_j\otimes\mathcal M}(\tau_{AA'})
 &\geq\widehat S_{\mathcal A_j}(\tau_A)
       +\widehat S_{\mathcal M}(\tau_{A'}).
 \label{dimension:branch-premise}
\end{align}
The first formula is attained by a pure-state decomposition in which
every signal has ground population $\operatorname{Tr}(P_j\rho_A)$.
The correlated-input inequality is the cited Corollary~5.1. The first
formula follows from the fixed-expectation method in the cited
Lemma~4.3; the cited Lemma~5.4 states its qubit case. The proof below
spells out the uniform multilevel version used here.
\end{fact}

\begin{proof}
For a pure input with excited population $p$, the branch output has
at most two nonzero eigenvalues. These eigenvalues, padded with zero
when the output is pure, have sum one and product $\gamma_jr_jp^2$.
The output entropy is therefore $W(c_jp)$. Convexity of $W$ gives the
stated lower bound after averaging over any pure decomposition.

To attain the bound, it suffices to preserve the ground population in
every component. Such a decomposition always exists. On the support
of a state of rank at least two, the real vector space of Hermitian
operators has dimension at least four. The two linear conditions
$\operatorname{Tr}(H)=0$ and $\operatorname{Tr}(P_jH)=0$ therefore
admit a nonzero Hermitian solution supported there. Move along
$\rho_A+tH$ in both directions until reaching the boundary of
positivity. The two endpoint states have smaller rank and retain the
same trace and ground population; their convex combination is
$\rho_A$. Repeating this procedure yields a finite pure decomposition
with the required population. Every component then has the same
entropy $W(c_jp)$, so the lower bound is attained. This is the
fixed-expectation decomposition method also used in
Ref.~\cite{Tang2026}.

For the second inequality, choose an orthonormal basis
$\{e_k\}_{k=1}^{d-1}$ of $g_j^\perp$ and take $E$ to be another
copy of $A$. A branch Stinespring isometry is
\begin{equation}
 \begin{aligned}
 V_j|g_j\rangle_A&=|g_j\rangle_{B_0}|g_j\rangle_E,\\
 V_j|e_k\rangle_A&=\sqrt{r_j}|e_k\rangle_{B_0}|g_j\rangle_E
       +\sqrt{\gamma_j}|g_j\rangle_{B_0}|e_k\rangle_E.
 \end{aligned}
 \label{dimension:branch-isometry}
\end{equation}
Its Kraus operators are $K_{j,0}$ and
$\sqrt{\gamma_j}|g_j\rangle\langle e_k|$, so it implements
\namedeqref{Eq.}{dimension:branch}. Its range lies in
$(B_0\otimes|g_j\rangle_E)+(|g_j\rangle_{B_0}\otimes E)$.
Apply the triangular-support theorem for entanglement of formation
\cite[Theorem~4.1]{Tang2026} to the dilation of a joint input
$\tau_{AA'}$ through $\mathcal A_j\otimes\mathcal M$.
The MSW identity \cite{MSW2004} converts the two marginal formation
terms into the
corresponding minimum average output entropies. This gives the second
inequality, as stated in Ref.~\cite[Corollary~5.1]{Tang2026}, without
an independence assumption on $A$ and $A'$.
\end{proof}

Define the concave function
\begin{equation}
 \begin{aligned}
 u(\rho_A)&=\sum_jq_j\left\{
 S(\mathcal A_j(\rho_A))
 -W\!\left(c_j[1-\operatorname{Tr}(P_j\rho_A)]\right)\right\},\\
 U&=\max_{\rho_A}u(\rho_A).
 \end{aligned}
 \label{dimension:upper}
\end{equation}
Let $\mathcal E$ be any ensemble on $AA'$ with average $\tau_{AA'}$.
For both the average output and each signal output, the entropy of the
classical record is $H(q)$. Those terms cancel in the Holevo difference,
leaving
\[
 \chi(\mathcal F\otimes\mathcal M,\mathcal E)
 =\sum_jq_j\chi(\mathcal A_j\otimes\mathcal M,\mathcal E).
\]
For each branch, entropy subadditivity bounds the average-output
entropy, and \namedeqref{Eq.}{dimension:branch-premise} bounds the average
signal entropy. Consequently,
\begin{equation}
 \chi(\mathcal F\otimes\mathcal M,\mathcal E)
 \leq u(\tau_A)+\chi_{\mathcal M}(\tau_{A'})
 \leq U+\chi(\mathcal M).
 \label{dimension:shared-upper}
\end{equation}
Suppose one maximizing state of $u$ admits a single pure decomposition
in which every signal preserves every ground population. This one
ensemble then attains all branch entropy minima simultaneously, and
its Holevo information is $U$. Hence $\chi(\mathcal F)=U$.
Independent optimal ensembles give the reverse bound for
$\mathcal F\otimes\mathcal M$. Iterating this equality and regularizing
establishes $C(\mathcal F)=U$ and
$C(\mathcal F\otimes\mathcal M)=U+C(\mathcal M)$.
A common decomposition is required only at one maximizing average;
the branch minima need not admit a common decomposition at every
input state. The converse depends on the constrained inequality in
\namedeqref{Eq.}{dimension:branch-premise}, not only on additivity of the
separate branch maxima.

\subsection{Exact classical capacities from a tight frame}

Write
\begin{equation}
 \begin{aligned}
 S_d(\gamma)&=H\!\left(\gamma+\frac{1-\gamma}{d},
  \underbrace{\frac{1-\gamma}{d},\ldots,
              \frac{1-\gamma}{d}}_{d-1}\right),\\
 \Delta_d(\gamma)&=S_d(\gamma)-S_d(1-\gamma),
 \end{aligned}
 \label{dimension:capacity-difference}
\end{equation}
and
\begin{equation}
 R_d(\gamma)=S_d(\gamma)
 -W\!\left(2\sqrt{\gamma(1-\gamma)}(1-1/d)\right).
 \label{dimension:closed-rate}
\end{equation}
The record is useful because it identifies which channel acted.
It carries no information about the message on its own, since its
probabilities $q_j$ are independent of the input.

\begin{theorem}[Unbiased tight-frame relaxation]
\label{dimension:frame}
Suppose all branches have the same damping parameter $\gamma$ and
their ground projectors obey the weighted tight-frame identity
\begin{equation}
 \sum_jq_jP_j=\pi_A.
 \label{dimension:tight-frame}
\end{equation}
Suppose also that there is a finite pure-state ensemble with average
$\pi_A$ whose signals have overlap squared $1/d$ with every ground:

\begin{equation}
 \sum_xp_x|\psi_x\rangle\langle\psi_x|=\pi_A,
 \qquad |\langle g_j|\psi_x\rangle|^2=1/d
 \quad\text{for every }j,x.
 \label{dimension:unbiased}
\end{equation}
Then $\mathcal F$ and its complementary channel are universally
Holevo additive, with
\begin{equation}
 \begin{aligned}
 C(\mathcal F)=\chi(\mathcal F)&=R_d(\gamma),\\
 C(\mathcal F^c)=\chi(\mathcal F^c)&=R_d(1-\gamma).
 \end{aligned}
 \label{dimension:frame-capacity}
\end{equation}
For $\gamma<1$, every optimal ensemble for $\mathcal F^{\otimes n}$
has average $\pi_A^{\otimes n}$, for every $n\geq1$.
\end{theorem}

\begin{proof}
For $0<\gamma<1$, put $r=1-\gamma$, $c=2\sqrt{\gamma r}$, and
$\sigma_j=\mathcal A_j(\pi_A)=\gamma P_j+r\pi_A$.
Its logarithm has the form
$\log_2\sigma_j=\alpha\mathbb{1}_{B_0}+\beta P_j$, where
$\alpha=\log_2(r/d)$ and $\beta=\log_2(1+d\gamma/r)$.
For every input,
$\operatorname{Tr}(P_j\mathcal A_j(\rho_A))
=\gamma+r\operatorname{Tr}(P_j\rho_A)$.
Averaging over $j$ and using the tight-frame identity gives the constant
$\gamma+r/d$. It follows that
$-\sum_jq_j\operatorname{Tr}(\mathcal A_j(\rho_A)\log_2\sigma_j)$
is independent of $\rho_A$ and equals $S_d(\gamma)$.
Expanding the relative entropies therefore gives
\begin{equation}
 \sum_jq_jS(\mathcal A_j(\rho_A))
 =S_d(\gamma)-\sum_jq_j
 D\!\left(\mathcal A_j(\rho_A)\middle\|\sigma_j\right).
 \label{dimension:frame-relative-entropy}
\end{equation}
The same tight-frame identity fixes the weighted mean excited
population at $1-1/d$. Jensen's inequality for $W$ then gives
\begin{equation}
 u(\rho_A)\leq R_d(\gamma)
 -\sum_jq_jD\!\left(\mathcal A_j(\rho_A)\middle\|\sigma_j\right)
 \leq R_d(\gamma).
 \label{dimension:frame-upper}
\end{equation}
At $\pi_A$, all relative entropies in this bound vanish. The ensemble
in \namedeqref{Eq.}{dimension:unbiased} attains the minimum signal entropy
in every branch, so it attains $R_d(\gamma)$. The common-ensemble
argument following \namedeqref{Eq.}{dimension:shared-upper} now proves the
capacity formula and additivity with every partner.

\namedeqref{Equation}{dimension:branch-isometry} also identifies the branch
complement: tracing out $B_0$ gives the same amplitude-damping map
with $\gamma$ replaced by $1-\gamma$, on the identified copy $E$.
For the full channel, use the isometry
\[
 V=\sum_j\sqrt{q_j}|j\rangle_J|j\rangle_K\otimes V_j.
\]
The receiver holds $JB_0$ and the environment holds $KE$. Tracing out
either record removes terms with different branch indices. Thus the
complement retains the same branch probabilities and ground vectors,
with damping strength $1-\gamma$. It satisfies the same tight-frame
and unbiased-ensemble assumptions, which proves its capacity formula.
The endpoint channels $\gamma=0$ and $\gamma=1$ transmit the input
and replace it by the branch ground, respectively, so the formulas
continue to hold. For $\gamma<1$, each branch is injective as a linear map. Its
excited block is multiplied by $r>0$, its ground--excited entries by
$\sqrt r>0$, and the remaining diagonal entry is determined by the
trace. Its output therefore determines its input, although the
linear inverse need not be a quantum channel. The finite-block
argument in \namedref{Corollary}{dimension:finite-block} then proves the
asserted uniqueness of the average input.
\end{proof}

\subsection{Exact quantum, private, and assisted capacities}

Here $Q$ is the unassisted quantum capacity, $P$ is the unassisted
private classical capacity against the channel's complementary output,
and $C_{\mathrm{EA}}$ is the classical capacity with unlimited
pre-shared entanglement.

\begin{proposition}[Quantum, private, and assisted capacities]
\label{dimension:quantum-assisted}
If the ground projectors satisfy \namedeqref{Eq.}{dimension:tight-frame}
and all branches have one damping strength $\gamma$, then
\begin{align}
 Q(\mathcal F)=P(\mathcal F)
 &=\max\{0,\Delta_d(\gamma)\},
 \label{dimension:quantum-private}\\
 C_{\mathrm{EA}}(\mathcal F)
 &=\log_2d+\Delta_d(\gamma).
 \label{dimension:assisted}
\end{align}
These formulas do not require \namedeqref{Eq.}{dimension:unbiased}.
When an unbiased ensemble also exists, they equivalently give
\begin{align}
 Q(\mathcal F)=P(\mathcal F)
 &=\max\{0,C(\mathcal F)-C(\mathcal F^c)\},
 \label{dimension:quantum-classical-relation}\\
 C_{\mathrm{EA}}(\mathcal F)
 &=\log_2d+C(\mathcal F)-C(\mathcal F^c).
 \label{dimension:assisted-classical-relation}
\end{align}
In particular, $Q(\mathcal F)>0$ whenever $\gamma<1/2$.
\end{proposition}

\begin{proof}
For a fixed ground, direct multiplication of the Kraus operators gives
\begin{equation}
 \mathcal A^{(d)}_{\delta,g}\circ\mathcal A^{(d)}_{\gamma,g}
 =\mathcal A^{(d)}_{\gamma+\delta-\gamma\delta,g}.
 \label{dimension:damping-composition}
\end{equation}
For $\gamma\le1/2$, the choice
$\delta=(1-2\gamma)/(1-\gamma)$ lies in $[0,1]$ and changes the
combined damping parameter to $1-\gamma$. The receiver can read $J$
and apply the corresponding ground-dependent map to reproduce the
complementary output. Thus $\mathcal F$ is degradable in this range.
For $\gamma\ge1/2$, the same argument with channel and complement
interchanged proves antidegradability.

For $0<\gamma<1$, apply
\namedeqref{Eq.}{dimension:frame-relative-entropy} to both the channel
and its complement. Define
\[
 D_j^\eta(\rho)=
 D\!\left(\mathcal A^{(d)}_{\eta,g_j}(\rho)
   \middle\|\mathcal A^{(d)}_{\eta,g_j}(\pi_A)\right).
\]
The receiver and environment have the same record entropy $H(q)$,
which cancels in coherent information. We obtain
\begin{equation}
 \Delta_d(\gamma)-I_{\mathrm c}(\rho_A,\mathcal F)
 =\sum_jq_j\bigl[D_j^\gamma(\rho_A)-D_j^{1-\gamma}(\rho_A)\bigr].
 \label{dimension:coherent-deficit}
\end{equation}
For $\gamma\le1/2$, each bracket is nonnegative because the degrading
map sends both arguments of $D_j^\gamma$ to the arguments of
$D_j^{1-\gamma}$. At $\rho_A=\pi_A$ all these relative entropies
vanish. Hence $\pi_A$ maximizes coherent information, with value
$\Delta_d(\gamma)$. The degradable-channel coding theorem
\cite[Appendix~B]{DevetakShor2005} gives
$Q=\Delta_d(\gamma)$, and the equality of private and quantum
capacities for degradable channels gives $P=Q$
\cite[Theorem~2]{Smith2008Private}.
For completeness, the private-information argument is short. Let
$B=JB_0$ and let $E$ denote the full complementary output. An input
ensemble of average $\rho_A$ obeys
\[
 I(X:B)-I(X:E)
 =I_{\mathrm c}(\rho_A,\mathcal F)
  -\sum_xp_xI_{\mathrm c}(\rho_{x,A},\mathcal F).
\]
For a degradable channel, coherent information is concave and is zero
on pure inputs. It is therefore nonnegative on every input state,
so the displayed difference is at most the maximum coherent
information. A pure decomposition of a maximizing average attains
that upper bound. The argument applies to every tensor power and
therefore gives $P=Q$. For an antidegradable channel, the environment
can reproduce the receiver's output. Private information is then
nonpositive by data processing at every tensor order, so both $P$
and $Q$ vanish.
Since $S_d$ is strictly decreasing on $(0,1)$,
$\Delta_d(\gamma)>0$ for $\gamma<1/2$.

The entanglement-assisted coding theorem
\cite{BennettShorSmolinThapliyal2002} gives
$C_{\mathrm{EA}}(\mathcal F)
=\max_{\rho_A}[S(\rho_A)+I_{\mathrm c}(\rho_A,\mathcal F)]$.
Subtracting the objective at $\rho_A$ from its value at $\pi_A$ gives
\[
 \sum_jq_j\left[
 D(\rho_A\Vert\pi_A)-D_j^{1-\gamma}(\rho_A)
                  +D_j^\gamma(\rho_A)\right].
\]
Every bracket is nonnegative: data processing bounds
$D_j^{1-\gamma}(\rho_A)$ by $D(\rho_A\Vert\pi_A)$, and
$D_j^\gamma(\rho_A)\ge0$. Thus $\pi_A$ maximizes the assisted
information for every interior damping strength, including the
antidegradable range. The endpoints
follow directly. Finally, the two $W$ terms in
\namedeqref{Eq.}{dimension:frame-capacity} agree for $\gamma$ and
$1-\gamma$, proving the relations to the two classical capacities.
\end{proof}

\subsection{Two incompatible ground bases in every dimension}

An explicit example needs only two Fourier bases. Fix $d\geq2$ and
$0<\vartheta<\pi$, let $F_d$ be the discrete Fourier unitary, and put
$U_1=F_d$ and
$U_2=\operatorname{diag}(e^{\mathrm i\vartheta},1,\ldots,1)F_d$.
Use the $L=2d$ branches
\begin{equation}
 g_{\ell k}=U_\ell|k\rangle,\qquad
 q_{\ell k}=\frac1{2d},
 \qquad \ell=1,2,\quad k=1,\ldots,d .
 \label{dimension:hadamard-grounds}
\end{equation}
Their projectors average to $\pi_A$, and the uniform computational
basis ensemble is unbiased to every ground. Thus all the preceding
capacity formulas hold for this input-$d$, output-$2d^2$ channel.
The overlaps between the two ground bases are the entries of
\begin{equation}
 U_1^\dagger U_2
 =\mathbb{1}_A+\frac{e^{\mathrm i\vartheta}-1}{d}
                \boldsymbol{1}\boldsymbol{1}^\dagger ,
 \label{dimension:two-hadamards}
\end{equation}
where $\boldsymbol{1}$ is the all-ones vector in $\mathbb C^d$.
Every entry is nonzero for the stated range of $\vartheta$.
If a Hermitian operator commutes with every ground projector, each
ground vector is one of its eigenvectors. Eigenvectors with different
eigenvalues are orthogonal, so these nonzero overlaps force all
eigenvalues to coincide. The operator is therefore scalar, and the
ground projectors have no common nontrivial invariant subspace.
For $0<\gamma<1$, injectivity of one branch also excludes a
nontrivial input pinching that leaves $\mathcal F$ unchanged.

These channels and their complements preserve entanglement throughout
the interior damping interval. Let $g,e$ be orthonormal vectors in $A$,
with $g$ the branch ground.
Define the branch Choi matrix using the fixed computational bases
of $R\simeq A$ and $A$, and take the partial transpose on $R$.
On the span of $|g\rangle_R|e\rangle_{B_0}$ and
$|e\rangle_R|g\rangle_{B_0}$, its compression is
\begin{equation}
 \frac1d
 \begin{pmatrix}0&\sqrt{1-\gamma}\\
                 \sqrt{1-\gamma}&\gamma\end{pmatrix}.
 \label{dimension:NPT-witness}
\end{equation}
Its eigenvalues are $1/d$ and $-(1-\gamma)/d$.
Taking the transpose on $R$ is relevant for complex ground vectors:
if $U$ maps the first two computational basis vectors to $g$ and $e$,
then this partial transpose transforms by $U\otimes U$. The displayed vectors therefore
have the stated form without complex conjugation.
For the complement, replace $\gamma$ by $1-\gamma$.
Projecting onto one positive-probability record selects these branch
Choi blocks. Hence neither $\mathcal F$ nor $\mathcal F^c$ is
entanglement breaking for $0<\gamma<1$.
The record remains available to the receiver; deleting it defines a
different channel.

\subsection{The exact balance condition for unequal strengths}

For $0<\gamma<1$, define
\begin{equation}
 \begin{aligned}
 \kappa_d(\gamma)
 &=2\sqrt{\gamma(1-\gamma)}\,
 W'\!\left(2\sqrt{\gamma(1-\gamma)}(1-1/d)\right)\\
 &\quad -(1-\gamma)
       \log_2\!\left(1+\frac{d\gamma}{1-\gamma}\right),
 \end{aligned}
 \label{dimension:kappa}
\end{equation}
and set $\kappa_d(0)=\kappa_d(1)=0$ by continuity.
Write $t_j=c_j(1-1/d)$. The nonnegative quantity
$B_W(s,t)=W(s)-W(t)-W'(t)(s-t)$ is the difference between $W(s)$
and its tangent line at $t$. We use it to state the exact loss away
from the maximally mixed input.

\begin{proposition}[Balance at the maximally mixed input]
\label{dimension:balance}
For the channel in \namedeqref{Eq.}{dimension:channel}, $\pi_A$ maximizes
the branch upper bound $u$ if and only if
\begin{equation}
 \sum_jq_j\kappa_d(\gamma_j)(P_j-\pi_A)=0.
 \label{dimension:operator-balance}
\end{equation}
If an unbiased ensemble as in \namedeqref{Eq.}{dimension:unbiased} also
exists, then $\mathcal F$ is universally Holevo additive and
\begin{equation}
 C(\mathcal F)=\chi(\mathcal F)=\sum_jq_jR_d(\gamma_j).
 \label{dimension:balanced-rate}
\end{equation}
Under the balance condition, one positive-probability branch with
$\gamma_j<1$ makes $\pi_A$ the unique maximizer of $u$.
When \namedeqref{Eq.}{dimension:unbiased} also holds, it is the unique
Holevo-optimal input average of $\mathcal F$.
\end{proposition}

\begin{proof}
Put $a_j(\rho_A)=\operatorname{Tr}(P_j\rho_A)$,
and $\sigma_j=\mathcal A_j(\pi_A)$.
For interior damping parameters, expanding $\log_2\sigma_j$ as in
the tight-frame proof gives the exact identity
\begin{align}
 u(\pi_A)-u(\rho_A)
 &=\sum_jq_jD(\mathcal A_j(\rho_A)\|\sigma_j)
   +\sum_jq_jB_W(c_j[1-a_j(\rho_A)],t_j)\nonumber\\
 &\quad-\operatorname{Tr}\!\left(
 \left(\sum_jq_j\kappa_d(\gamma_j)P_j\right)(\rho_A-\pi_A)\right).
 \label{dimension:exact-deficit}
\end{align}
If the balance condition holds, the linear term vanishes. The
remaining terms are nonnegative, so $u(\rho_A)\le u(\pi_A)$ for
every input. This proves sufficiency.

For necessity, note that $\pi_A$ is an interior point of the state
space and $u$ is differentiable there. At a maximum, its derivative
must vanish in every traceless Hermitian direction. Hence
$\sum_jq_j\kappa_d(\gamma_j)P_j$ is a scalar multiple of
$\mathbb{1}_A$. Its trace fixes that scalar and gives
\namedeqref{Eq.}{dimension:operator-balance}.

When an unbiased ensemble exists, it attains all branch entropy
minima at this maximizing average. \namedeqref{Equation}{dimension:shared-upper}
then gives the capacity formula. If one branch has $\gamma_j<1$,
that branch is injective. Its relative-entropy term is zero only at
$\rho_A=\pi_A$, which proves uniqueness of the maximizing average.

At $\gamma_j=0$, the branch contribution to the deficit is
$D(\rho_A\|\pi_A)$ and its scalar remainder is zero.
At $\gamma_j=1$ the branch is constant and every contribution is
zero. These observations establish the endpoint conventions directly.
\end{proof}

The necessary and sufficient condition in
\namedeqref{Eq.}{dimension:operator-balance} concerns whether $\pi_A$
maximizes the branch upper bound $u$. It is not an equivalence for
Holevo additivity. Moreover, a collection that satisfies this balance
may fail the complementary condition obtained by replacing each
$\gamma_j$ with $1-\gamma_j$. A union of tight-frame groups, with group
probabilities $a_\ell>0$, $\sum_\ell a_\ell=1$, and one strength
$\gamma_\ell$ within each group, satisfies both balance conditions.
If the groups
share an unbiased encoder, their classical capacities are the
corresponding weighted sums of $R_d$.
Their assisted capacity is
$\log_2d+\sum_\ell a_\ell\Delta_d(\gamma_\ell)$.
If every $\gamma_\ell\leq1/2$, the groupwise degrading argument gives
$P=Q=\sum_\ell a_\ell\Delta_d(\gamma_\ell)$; if every
$\gamma_\ell\geq1/2$, both vanish. The proof gives no such
quantum-capacity formula when the strengths straddle $1/2$.

\begin{corollary}[Finite-block deficit and uniqueness]
\label{dimension:finite-block}
Assume \namedeqref{Eqs.}{dimension:operator-balance} and
\eqref{dimension:unbiased}, set
$C_0=\sum_jq_jR_d(\gamma_j)$ and $\sigma_{JB_0}=\mathcal F(\pi_A)$.
For any ensemble $\mathcal E_n$ of $n$ uses, with average
$\rho_{A^n}$ and average output
$\omega=\mathcal F^{\otimes n}(\rho_{A^n})$,
\begin{align}
 nC_0-\chi(\mathcal F^{\otimes n},\mathcal E_n)
 &\geq D(\omega\|\sigma_{JB_0}^{\otimes n})\nonumber\\
 &\quad+\sum_{i=1}^n\sum_jq_j
 B_W\!\left(c_j[1-\operatorname{Tr}(P_j\rho_{A_i})],t_j\right).
 \label{dimension:finite-block-deficit}
\end{align}
If one branch has $\gamma_j<1$, equality at capacity forces
$\rho_{A^n}=\pi_A^{\otimes n}$.
\end{corollary}

\begin{proof}
Fix a branch string $(j_1,\ldots,j_n)$. Iteration of
\namedeqref{Eq.}{dimension:branch-premise} bounds its minimum average
signal entropy by the sum of the corresponding one-site minima.
The entropy of each individual signal output is at least its
convex-roof value. Average these bounds over the independent branch
probabilities and then over the signal ensemble. Convexity of each
one-site roof gives
\[
 \sum_xp_xS(\mathcal F^{\otimes n}(\rho_x))
 \geq nH(q)+\sum_{i,j}q_j\widehat S_{\mathcal A_j}(\rho_{A_i}).
\]
Here $\rho_{A_i}$ is the $i$th marginal of the ensemble's average
input. Let $\omega_i$ be the corresponding output marginal on
$J_iB_{0,i}$. Since
$S(\omega_i)=H(q)+\sum_jq_jS(\mathcal A_j(\rho_{A_i}))$,
subtracting the preceding lower bound from $S(\omega)$ gives
\[
 \chi(\mathcal F^{\otimes n},\mathcal E_n)
 \le\sum_i u(\rho_{A_i})
       -\left[\sum_iS(\omega_i)-S(\omega)\right].
\]
Apply \namedeqref{Eq.}{dimension:exact-deficit} to each input marginal.
Balance removes its linear term. Because the two states have the
same record distribution, the averaged branch relative entropy equals
$D(\omega_i\Vert\sigma_{JB_0})$. Finally,
\[
 \sum_iD(\omega_i\Vert\sigma_{JB_0})
       +\sum_iS(\omega_i)-S(\omega)
 =D(\omega\Vert\sigma_{JB_0}^{\otimes n}).
\]
This proves \namedeqref{Eq.}{dimension:finite-block-deficit}.

At capacity, the left-hand side of that inequality is zero.
Every term on the right is nonnegative, so
$\omega=\sigma_{JB_0}^{\otimes n}$. Selecting one record branch
shows that an injective $\mathcal A_j$ makes $\mathcal F$ injective
as a linear map. Tensor products preserve linear injectivity.
Since $\mathcal F^{\otimes n}(\pi_A^{\otimes n})
=\sigma_{JB_0}^{\otimes n}$, the only possible average input is
$\pi_A^{\otimes n}$.
\end{proof}

\section{Finite-block regularization}
\label{new:finite-supplement}

We prove \namedref{Theorem}{new:nonattainment-theorem} by evaluating the
Holevo information of every tensor power of the direct-sum channel.
The calculation uses the identity of Fukuda and Wolf
\cite[Proposition~1, Eqs.~(5)--(6)]{FukudaWolf2007}. It determines
whether a finite Holevo block attains capacity. Restrictions on the
entanglement depth of codewords require a separate argument, which is
given in \namedref{Sec.}{depth:section}. All logarithms in this section are
base two unless indicated otherwise.

\subsection{Direct-sum identity and the entire Holevo sequence}

In an orthogonal direct-sum channel $\bigoplus_i\mathcal M_i$,
the input sectors and the output sectors are both mutually orthogonal,
and the channel discards input coherences between sectors. Decompose
each signal into its sector-conditioned states and retain the sector
label in the ensemble. This refinement leaves the average output
unchanged. Concavity of entropy shows that it cannot increase the mean
entropy of the individual outputs. We may therefore optimize over
ensembles whose signals each occupy a single input sector.
For sector probabilities $q_i$, the orthogonal-mixture entropy
identity gives
\begin{align}
 \chi\!\left(\bigoplus_i\mathcal M_i\right)
 &=\max_{\{q_i\}}
 \left[H(\{q_i\})+\sum_iq_i\chi(\mathcal M_i)\right]\notag\\
 &=\log_2\sum_i2^{\chi(\mathcal M_i)}.
 \label{new:supp-direct-sum}
\end{align}
Indeed, with $Z=\sum_i2^{\chi(\mathcal M_i)}$ and
$q_{\ast,i}=2^{\chi(\mathcal M_i)}/Z$, the objective equals
$\log_2Z-D(q\Vert q_\ast)$. Here
$D(q\Vert q_\ast)=\sum_iq_i\log_2(q_i/q_{\ast,i})$ is
classical relative entropy, which vanishes at $q=q_\ast$.

Let $\mathcal T=\mathcal N\oplus\id_1$ as in
\namedeqref{Eq.}{new:scalar-sum-channel}, and write
$a_s=\chi(\mathcal N^{\otimes s})$, $a_0=0$.
The channel $\mathcal T^{\otimes n}$ is a direct sum over binary
sector words. A sector word specifies which of the $n$ uses act on the input
space of $\mathcal N$ and which act on the one-dimensional sector.
A word with $s$ uses of $\mathcal N$ therefore gives a channel
unitarily equivalent to $\mathcal N^{\otimes s}$ with
one-dimensional factors appended. There are $\binom ns$ such words. \namedeqref{Equation}{new:supp-direct-sum}
proves \namedeqref{Eq.}{new:binomial-sequence}.

Write $C_0=C(\mathcal N)$ and $F(c)=\log_2(1+2^c)$.
The definition $C_0=\sup_{s\ge1}a_s/s$ implies $a_s\le sC_0$.
Applying this inequality to each term of the binomial sum gives
\begin{equation}
 \chi(\mathcal T^{\otimes n})\le nF(C_0).
 \label{new:supp-upper}
\end{equation}
Conversely, fix $k\ge1$, set $c_k=a_k/k$, and write
$s=qk+r$ with $0\le r<k$. Superadditivity and nonnegativity imply
\begin{equation}
 a_s\ge qa_k+a_r\ge sc_k-a_k.
 \label{new:supp-remainder}
\end{equation}
Substituting this bound in the binomial identity yields
\begin{equation}
 \frac1n\chi(\mathcal T^{\otimes n})
 \ge F(c_k)-\frac{a_k}{n}.
 \label{new:supp-lower}
\end{equation}
For each fixed $k$, take $n\to\infty$ in
\namedeqref{Eq.}{new:supp-lower}. The continuity and monotonicity of $F$,
together with $\sup_kc_k=C_0$, then give $C(\mathcal T)\ge F(C_0)$.
The reverse inequality is \namedeqref{Eq.}{new:supp-upper}, so
$C(\mathcal T)=F(C_0)$.

If $C_0=a_1$, the lower bound $a_s\ge sa_1$ and the upper bound
$a_s\le sC_0$ force equality for every $s$. The binomial sum is
then exactly $(1+2^{C_0})^n$.
If $C_0>a_1$, retaining the deficit of the $s=1$ term gives
\begin{equation}
 2^{\chi(\mathcal T^{\otimes n})}
 \le(1+2^{C_0})^n-n(2^{C_0}-2^{a_1}).
 \label{new:supp-deficit}
\end{equation}
The subtracted quantity is positive and smaller than the full
binomial sum. Taking logarithms proves both exact nonattainment and
\namedeqref{Eq.}{new:finite-positive-gap}. In particular, the following
three properties are equivalent: $C(\mathcal N)=\chi(\mathcal N)$;
$C(\mathcal T)=\chi(\mathcal T)$; and $\mathcal T$ attains its
capacity at some finite Holevo block.

\subsection{Certified deficits and finite approximation}

If certified seed bounds satisfy
$a_1\le u<r\le C_0\le U$, then
\begin{equation}
 C(\mathcal T)-\frac1n\chi(\mathcal T^{\otimes n})
 \ge-\frac1n\log_2\!\left[
 1-\frac{n(2^r-2^u)}{(1+2^U)^n}\right]>0.
 \label{ds:certified-gap}
\end{equation}
To obtain this estimate from \namedeqref{Eq.}{new:finite-positive-gap},
replace its numerator by the smaller value $n(2^r-2^u)$ and its
denominator by the larger value $(1+2^U)^n$. The function
$-\log_2(1-x)$ is increasing for $0\le x<1$, so the replacement
gives a valid lower bound. A certified finite-block Holevo rate can
supply $r$. The dimensional bound
$U=\min\{\log_2d_A,\log_2d_B\}$ is always available.

The same construction admits finite approximations. Since
$0<F'(c)<1$, \namedeqref{Eq.}{new:supp-lower} gives, for every $k,n\ge1$,
\begin{equation}
 0\le C(\mathcal T)-\frac1n\chi(\mathcal T^{\otimes n})
 \le C_0-c_k+\frac{a_k}{n}.
 \label{ds:approximation-error}
\end{equation}
Suppose that a seed block has been certified to satisfy
$c_k\ge C_0-\varepsilon/2$. Then every
$n\ge\max\{1,\lceil2a_k/\varepsilon\rceil\}$ gives a Holevo
rate for $\mathcal T$ within $\varepsilon$ of its capacity.
This statement requires an accuracy certificate for the seed block.
It does not provide a procedure for finding that block or a convergence
rate uniform over all channels. In particular, failure of exact finite
attainment does not imply slow approximation.

\subsection{The first gain and every later block splitting}

Suppose $h=\min\{s\ge2:a_s>sa_1\}$ exists, as it must when
$C_0>a_1$. For $n<h$, all terms of the binomial sum obey
$a_s=sa_1$. At $n=h$, the term with $s=h$ is strictly larger than its
product-ensemble value. Thus $h$ is also the first integer for which
$\chi(\mathcal T^{\otimes h})>h\chi(\mathcal T)$. This is a
statement about the first gain over one-use ensembles, not about
attainment of the regularized capacity.

More strongly, for all $m,n\ge1$,
\begin{equation}
 \chi(\mathcal T^{\otimes(m+n)})
 \begin{cases}
 =\chi(\mathcal T^{\otimes m})+\chi(\mathcal T^{\otimes n}),
       &m+n<h,\\
 >\chi(\mathcal T^{\otimes m})+\chi(\mathcal T^{\otimes n}),
       &m+n\ge h.
 \end{cases}
 \label{new:supp-all-splits}
\end{equation}
To prove this, put $Z_j=2^{\chi(\mathcal T^{\otimes j})}$.
Vandermonde's identity gives
\begin{equation}
 Z_{m+n}=\sum_{s=0}^{m}\sum_{t=0}^{n}
 \binom ms\binom nt2^{a_{s+t}}.
 \label{new:supp-vandermonde}
\end{equation}
The expansion of $Z_mZ_n$ has the same positive coefficients and
replaces $a_{s+t}$ by $a_s+a_t$. Every difference is nonnegative.
If $m+n<h$, they all vanish. Otherwise choose positive
$s\le m,t\le n$ with $s+t=h$. Both $s,t<h$, so
$a_{s+t}=a_h>ha_1=a_s+a_t$ makes this term strictly positive.
In particular, a two-use seed witness gives strict superadditivity
across every pair of positive blocklengths.

\subsection{An example with five-qubit input and output registers}
\label{finite:fang-example}

We use Fang's explicit channel as the seed \cite{Fang2026}. Its
branch maps are specified by arithmetic in the finite field
$\mathbb F_5$. Let $d_A=25$ and $d_{B_0}=d_{E_0}=5$, where
$B_0$ is the data output of one branch and $E_0$ is its discarded
system. Put $\zeta_5=e^{2\pi\mathrm i/5}$ and
$\mathcal I=\{(0,2),(0,-2),(2,1),(2,-1),(-2,1),(-2,-1)\}$.
For $t=(a,b)\in\mathcal I$, define
\begin{equation}
 U_t|x,y\rangle_A
 =\frac1{\sqrt5}\sum_{j\in\mathbb F_5}
 \zeta_5^{ay^2+byj+2aj^2}
 |2x-j\rangle_{B_0}|2(j-x)\rangle_{E_0},
 \label{finite:fang-unitary}
\end{equation}
where $x,y\in\mathbb F_5$. The channel returns a six-valued
classical flag $F$ together with $B_0$:
\begin{equation}
 \mathcal N_{{\rm F};A\to FB_0}(X_A)
 =\frac16\sum_{t\in\mathcal I}|t\rangle\langle t|_F
       \otimes\operatorname{Tr}_{E_0}(U_tX_AU_t^\dagger).
 \label{finite:fang-channel}
\end{equation}
The full output $FB_0$ has dimension $30$. The five-dimensional
system $E_0$ is the environment of a branch, not the full environment
of the flagged channel. Fang's covariance identity and
one- and two-use entropy certificates
\cite[Eq.~(12), Propositions~4.1 and~5.3]{Fang2026} imply
\begin{equation}
 \chi(\mathcal N_{\rm F})<u<r
 \le\frac{1}{2}\chi(\mathcal N_{\rm F}^{\otimes2})
 \le C(\mathcal N_{\rm F})\le\log_2 5,
 \label{finite:fang-seed-bounds}
\end{equation}
where $r=\frac{1}{2}\log_2 5$ and
$u=\log_2 5-1-15/(132\ln2)$.
To obtain the final bound, condition on the flag word at $n$ uses.
That word is independent of the message, and the remaining data output
has dimension $5^n$. Its Holevo information is therefore at most
$n\log_2 5$. This argument applies to arbitrary, possibly entangled,
input ensembles. For an exact check of $r>u$, note that
\[
 r-u=\frac{5/22-\ln(5/4)}{2\ln2}>0,
 \qquad
 \ln(5/4)<\frac14-\frac1{32}+\frac1{192}
 =\frac{43}{192}<\frac5{22}.
\]
The logarithmic bound follows by integrating
$1/(1+x)<1-x+x^2$ on $0<x\le1/4$.

Consequently, $\mathcal T=\mathcal N_{\rm F}\oplus\id_1$
has input dimension $26$ and output dimension $31$. Each register
can be embedded in five qubits. Its first strict Holevo gain occurs
at two uses, but no finite Holevo block attains its capacity. Put $\delta=\sqrt5-2^u>0$.
\namedeqref{Equations}{new:supp-deficit} and
\eqref{finite:fang-seed-bounds} give
\begin{equation}
 C(\mathcal T)-\frac1n\chi(\mathcal T^{\otimes n})
 >-\frac1n\log_2\!\left(1-\frac{n\delta}{6^n}\right)
 >\frac{\delta}{6^n\ln2}.
 \label{finite:fang-finite-gap}
\end{equation}
The argument of the logarithm is positive because the subtracted
quantity is less than the probability of exactly one success for
a binomial law of parameter $5/6$. These statements use Fang's
finite entropy estimates as inputs; they do not evaluate the seed's
regularized capacity or show two-use attainment for that seed.

\subsection{Holevo blocks and operational code length}

For any $n$-use code with $M$ equiprobable messages and actual
average decoding error $p_{\rm e}$, Fano's inequality and the
Holevo bound imply
\begin{equation}
 (1-p_{\rm e})\log_2M-h_2(p_{\rm e})
 \le I(X:\widehat X)\le I(X:B^n)
 \le\chi(\mathcal N^{\otimes n}).
 \label{new:supp-code-bound}
\end{equation}
Indeed, Fano gives
$H(X|\widehat X)\le h_2(p_{\rm e})+p_{\rm e}\log_2(M-1)$,
which is no larger than $h_2(p_{\rm e})+p_{\rm e}\log_2M$.
For $M=1$ the assertion is immediate. If only an upper bound
$p_{\rm e}\le\varepsilon<1$ is specified, the displayed lower
bound remains valid with $\varepsilon$ in place of $p_{\rm e}$.
For $\varepsilon\le1-1/M$, this follows from the monotonicity of
$h_2(p)+p\log_2(M-1)$ on that interval. For larger
$\varepsilon$, the inequality
$h_2(\varepsilon)\ge(1-\varepsilon)\log_2M$ makes the lower
bound nonpositive, so it is automatic.
This is a converse, not a finite-error achievability formula.
The HSW theorem obtains reliable asymptotic communication by
repeating a fixed finite ensemble as an alphabet of block inputs
\cite{Holevo1998,SchumacherWestmoreland1997}.

\section{Entanglement depth and message-dependent partitions}
\label{depth:section}

We now constrain how many channel inputs may be entangled within
each signal. A pure state on $A^n$ is called $k$-producible if it
factors over a partition of the $n$ positions into groups of size
at most $k$. A mixed state is $k$-producible if it is a convex
combination of such pure states; the partition can differ between
terms of the combination \cite{GuhneTothBriegel2005}. It may also
differ between messages. This definition constrains the size of the
entangled groups. It places no restriction on their geometric
positions or on the depth of an encoding circuit. The receiver may
measure all outputs jointly.

Let $\chi_{\le k}(\mathcal L^{\otimes n})$ be the maximum
Holevo information over ensembles of $k$-producible inputs. Let
$C_{\le k}(\mathcal L)$ be the supremum of asymptotically achievable
classical communication rates with these inputs and vanishing average
decoding error. Then
\begin{equation}
 C_{\le k}(\mathcal L)
 =\sup_n\frac1n\chi_{\le k}(\mathcal L^{\otimes n})
 =\lim_{n\to\infty}\frac1n
       \chi_{\le k}(\mathcal L^{\otimes n}).
 \label{depth:operational}
\end{equation}
Tensoring two allowed ensembles preserves $k$-producibility, so
the constrained Holevo quantities are superadditive. They are also
bounded above by $n\log_2d_B$. Fekete's lemma therefore gives the
equality of the supremum and limit. Repeating an allowed finite
ensemble as a block alphabet preserves the constraint; the HSW
theorem then gives every rate below its Holevo information per use.
For the converse, apply \namedeqref{Eq.}{new:supp-code-bound} with the
constrained maximum and let the error tend to zero.

Throughout this section let $\mathcal T=\mathcal N\oplus\id_1$
and put
\begin{equation}
 a_j=\chi(\mathcal N^{\otimes j}),\quad a_0=0,
 \qquad c_{\le k}=\max_{1\le j\le k}\frac{a_j}{j},
 \qquad F(c)=\log_2(1+2^c).
 \label{depth:seed-rates}
\end{equation}
Gao, Junge, and LaRacuente studied bounded entangled blocks for
heralded channels \cite[Sec.~6.1]{GaoJungeLaRacuente2018}. There the
channel randomly selects the successful positions after encoding.
Here the sender chooses the direct-sum sectors and may group their
active positions differently for different messages.

\subsection{An unconditional lower bound from constant composition}

\begin{proposition}[Finite ensembles with bounded depth]
\label{depth:composition}
Suppose an ensemble for $j$ uses of the seed channel has Holevo
information $I_j$.
Set $c=I_j/j$ and $p=2^c/(1+2^c)$. For integers $m\ge0$ and $n\ge1$
with $mj\le n$, there is a
$j$-producible ensemble for $\mathcal T^{\otimes n}$ with
\begin{align}
 I_{n,m}
 &=\log_2\binom n{mj}+mI_j\notag\\
 &=nF(c)+\log_2\Pr\{\operatorname{Bin}(n,p)=mj\}.
 \label{depth:composition-exact}
\end{align}
For $m\ge1$, the length $n_m=\lceil mj/p\rceil-1$ obeys
\begin{equation}
 n_m\ge mj,\qquad
 I_{n_m,m}\ge n_mF(c)-\log_2(n_m+1).
 \label{depth:mode-bound}
\end{equation}
Consequently, for every seed,
\begin{equation}
 C_{\le k}(\mathcal T)\ge F(c_{\le k}).
 \label{depth:universal-lower}
\end{equation}
\end{proposition}

\begin{proof}
Use all sector words having exactly $mj$ seed positions, uniformly.
For each word, order its seed positions and divide them into $m$
groups of size $j$. Send independent copies of the specified seed
ensemble through those groups and the scalar symbol elsewhere.
Every resulting input is $j$-producible. Distinct words have
orthogonal output supports, so their label contributes
$\log_2\binom n{mj}$ and their conditional Holevo information is
$mI_j$. Substitution of $p$ proves the second equality in
\namedeqref{Eq.}{depth:composition-exact}. For $n=n_m$, we have $n\ge mj$ and
$mj\le(n+1)p<mj+1$. Hence $mj$ is a mode of the binomial
distribution with parameters $(n,p)$. A mode has probability at least
$1/(n+1)$ because that distribution has $n+1$ possible values. Finally choose $j\le k$ maximizing $a_j/j$,
take an optimal $j$-use ensemble, and let $m\to\infty$.
\end{proof}

Thus the finite Holevo overhead is at most $\log_2(n_m+1)$ along
these lengths. This estimate is about ensembles; finite-error code
sizes still require a coding theorem.

\subsection{An exact hierarchy under a separate product-average hypothesis}

The upper bound requires an additional hypothesis. Assume that
there is a state $\sigma_{\ast,B}$ such that, for each $1\le j\le k$,
a Holevo-optimal ensemble for $\mathcal N^{\otimes j}$ has average
output $\sigma_{\ast,B}^{\otimes j}$. We call this the product
Holevo-optimal-average hypothesis through order $k$.
Since the hypothesis includes $j=1$, $\sigma_{\ast,B}$ is the
one-use Holevo-optimal output average. No equality with the
capacity-optimal output average $\sigma_{\infty,B}$ is assumed.
The hypothesis does not follow from the existence of that
capacity-optimal output average in \namedref{Sec.}{sec:centers}.
The information-radius characterization
\cite{SchumacherWestmoreland2001} then gives
\begin{equation}
 D\bigl(\mathcal N^{\otimes j}(\rho)
           \Vert\sigma_{\ast,B}^{\otimes j}\bigr)\le a_j
 \qquad(1\le j\le k)
 \label{depth:product-center}
\end{equation}
for every input state. All supports can be restricted to the
effective output support, where $\sigma_{\ast,B}$ is faithful.

\begin{theorem}[Capacity with a fixed entanglement depth]
\label{depth:exact}
Under this product-average hypothesis,
\begin{equation}
 C_{\le k}(\mathcal N)=c_{\le k},\qquad
 C_{\le k}(\mathcal T)=F(c_{\le k}).
 \label{depth:exact-formula}
\end{equation}
At every length $n$, the corresponding constrained Holevo
quantities are bounded above by $nc_{\le k}$ and $nF(c_{\le k})$.
The statements allow different partitions for different messages
and for different terms of a convex decomposition.
\end{theorem}

\begin{proof}
Put $c=c_{\le k}$. For a pure $k$-producible seed input,
relative entropy of its output to $\sigma_{\ast,B}^{\otimes n}$ adds over
its partition groups. \namedeqref{Equation}{depth:product-center} bounds
it by $\sum_Ga_{|G|}\le nc$. Convexity extends the estimate to
mixed $k$-producible inputs. For an output ensemble $\{q_x,\omega_{x,B^n}\}$ with average
$\bar\omega_{B^n}$, Donald's identity
\cite{Donald1987,SchumacherWestmoreland2001} states
\begin{equation}
 \chi(\{q_x,\omega_x\})
 =\sum_xq_xD(\omega_x\Vert\sigma)
       -D(\bar\omega\Vert\sigma)
 \label{depth:donald}
\end{equation}
The identity follows by expanding both relative entropies and using
$\sum_xq_x\omega_x=\bar\omega$. Taking
$\sigma=\sigma_{\ast,B}^{\otimes n}$ and dropping the nonnegative final
term proves the upper bound for the seed channel.
Repeating a maximizing block gives equality asymptotically.

For $\mathcal T$, first refine an allowed input ensemble into
pure $k$-producible signals, then project each signal onto its local
input sectors. Both refinements preserve the average output and
cannot decrease Holevo information. Local sector projections
preserve $k$-producibility; a scalar position can remove a site
from a group but cannot merge groups. Condition on a definite sector word $w$, and let $s(w)$ be its
number of seed positions. On these positions every conditional
signal remains $k$-producible. The seed bound just proved therefore
limits the conditional Holevo information to $s(w)c$. If $q_w$ are the
word probabilities and $p=n^{-1}\sum_wq_ws(w)$, then
\begin{align}
 \chi(\text{original ensemble})
 &\le H(\{q_w\})+\sum_wq_ws(w)c\notag\\
 &\le n[h_2(p)+pc]\le nF(c).
 \label{depthsimple:converse}
\end{align}
For the second line, write $p_i$ for the probability of choosing
the seed sector at position $i$. Subadditivity gives
$H(\{q_w\})\le\sum_i h_2(p_i)$, and concavity gives
$\sum_i h_2(p_i)\le n h_2(p)$ with $p=n^{-1}\sum_i p_i$.
The final inequality is the binary variational formula for $F(c)$. \namedref{Proposition}{depth:composition} supplies
matching achievability.
\end{proof}

\begin{fact}[Covariant averaging; cf.~{\cite[Sec.~1]{Holevo2002Covariant}}]
\label{depth:covariance}
Suppose $\mathcal N$ is covariant under a compact group: there
are input and output unitary representations $U_g$ and $W_g$ such
that $\mathcal N(U_g\rho U_g^\dagger)
=W_g\mathcal N(\rho)W_g^\dagger$. If the input representation
is irreducible, the product-average hypothesis holds at every order with
$\sigma_{\ast,B}=\mathcal N(\mathbb{1}_A/d_A)$. The output representation
need not be irreducible.
\end{fact}

\begin{proof}
We use the standard irreducible group-averaging argument. The weaker
conclusion about the average output stated here does not require the
output irreducibility used for the capacity formula in the cited work.
Take an optimal ensemble at order $j$ and average it over
independent group actions on its $j$ inputs. Covariance preserves
each signal's output entropy, while the entropy of the average
output cannot decrease under this random-unitary mixing. The
resulting ensemble remains optimal. Independent irreducible
twirling makes its average input $(\mathbb{1}_A/d_A)^{\otimes j}$,
whose output is $\sigma_{\ast,B}^{\otimes j}$. To obtain a finite ensemble, apply Carath\'eodory's theorem to
the compact set of pairs consisting of an input state and its
output entropy. The Haar average of these pairs has a finite convex
representation. This representation preserves both the input average
and the mean output entropy.
\end{proof}

If the product-average hypothesis holds at every order, strict
monotonicity of $F$ gives
\begin{equation}
 C_{\le k}(\mathcal T)=C(\mathcal T)
 \quad\Longleftrightarrow\quad
 \max_{1\le j\le k}\frac{a_j}{j}=C(\mathcal N).
 \label{depth:attainment-iff}
\end{equation}
Thus finite depth suffices for the transformed channel exactly
when one of the allowed seed blocks attains the seed capacity.
This does not imply finite Holevo-block attainment for the transformed
channel. If the seed is nonadditive, the transformed channel has no
finite attaining block, even if its capacity is approachable with a
fixed finite entanglement depth. The seed estimates used above do not settle whether
Fang's channel attains capacity at depth two or at any finite depth.

\subsection{Changing the partition can strictly increase the rate}

For comparison, let $B_{\le k}(\mathcal L)$ be the best
asymptotic rate when all codewords are separable across one common
partition into groups of size at most $k$. We optimize over that
partition as well as over the code. The partition may change with
blocklength, but it must be the same for every message at a given
blocklength. Then
\begin{equation}
 B_{\le k}(\mathcal L)
 =\max_{1\le j\le k}\frac1j\chi(\mathcal L^{\otimes j}).
 \label{depth:fixed-partition}
\end{equation}
For the converse, refine each separable signal into products over
the prescribed groups. Subadditivity bounds the entropy of the average output by the sum
of its group marginal entropies. Each refined signal is a product
across the common partition, so its output entropy is exactly the
sum of its group entropies. Subtracting the mean signal entropy
therefore bounds the total Holevo information by the sum of the
Holevo informations of the group ensembles.
Repeating a maximizing block proves achievability.

\begin{corollary}[Information carried by the partition]
\label{depth:partition-separation}
For every seed and every $k$ such that $c_{\le k}>a_1$,
\begin{equation}
 C_{\le k}(\mathcal T)\ge F(c_{\le k})
 >B_{\le k}(\mathcal T).
 \label{depth:partition-gap}
\end{equation}
Both rates in \namedeqref{Eq.}{depth:partition-gap} impose the same
maximum group size $k$. The only difference is whether the partition
may depend on the message. No covariance or product-average
hypothesis is needed for this strict separation. Under the hypothesis of
\namedref{Theorem}{depth:exact}, the first inequality is equality.
\end{corollary}

\begin{proof}
For each $1\le j\le k$, use $a_s\le sc_{\le k}$ for
$0\le s\le j$ in the binomial identity. Its $s=1$ term is strict,
so
\[
 2^{\chi(\mathcal T^{\otimes j})}
 <\sum_{s=0}^j\binom js2^{sc_{\le k}}
 =(1+2^{c_{\le k}})^j.
\]
The maximum over finitely many $j\le k$ remains strict.
\namedeqref{Equation}{depth:universal-lower} gives the other inequality.
\end{proof}

In particular, Fang's seed supplies a separation using only pairs:
for $\mathcal T=\mathcal N_{\rm F}\oplus\id_1$,
$C_{\le2}(\mathcal T)>B_{\le2}(\mathcal T)$, while covariance
also gives
$C_{\le2}(\mathcal T)=\log_2(1+2^{\chi(\mathcal N_{\rm F}^{\otimes2})/2})$.
This exact expression for the restricted capacity does not
determine the unrestricted capacity.

\section{Optimal signaling for decay channels}
\label{sec:monitored-damping}

This section proves the signaling and rank criteria for partially recorded
decay stated in the main text.
The qubit-input channel already appears in the spin-chain analysis of
Giovannetti--Fazio \cite{GiovannettiFazio2005}. At zero record probability,
the arbitrary-dimensional uniform family is the one introduced by
Ouyang \cite[Sec.~V.A]{Ouyang2014}. Further multilevel and
detected-jump antecedents are
Refs.~\cite{ChessaGiovannetti2021,GrasslJiWeiZeng2010}.
We first establish the channel properties and the precise use of Wu's
additivity theorem \cite{Wu2026}. We then prove the scalar entropy
inequality, its necessary and sufficient signaling consequence, and
the optimizer and quantum-capacity statements. The channel additivity is supplied by the cited entropy theorems. The
remaining proofs determine which ensembles attain that capacity.

Let $m\geq1$ be an integer.  The input system $A$ has basis
$\{|0\rangle_A,|1\rangle_A,\ldots,|m\rangle_A\}$, and each of $B,E$
has the orthonormal basis
$\{|0\rangle,|1\rangle,\ldots,|m\rangle,
|f_1\rangle,\ldots,|f_m\rangle\}$.
Choose $a,b>0$ with $a+b\leq1$, and put $r=1-a-b$.
When $r=0$, the record vectors never occur and can be omitted,
so both output spaces have effective dimension $m+1$.
Define the isometry
\begin{align}
 V_{A\to BE}|0\rangle_A&=|0,0\rangle_{BE},\nonumber\\
 V_{A\to BE}|i\rangle_A
 &=\sqrt b\,|i,0\rangle_{BE}
   +\sqrt a\,|0,i\rangle_{BE}
   +\sqrt r\,|f_i,f_i\rangle_{BE},\qquad 1\leq i\leq m,
 \label{eq:monitored-isometry}
\end{align}
and $\mathcal D^{(m)}_{a,b;A\to B}(\rho_A)
=\operatorname{Tr}_E(V\rho_AV^\dagger)$.
The probability $b$ describes survival of an excitation, $a$ describes
decay whose occurrence is not separately recorded, and $r$ describes
recorded decay. A record identifies the initial excited level.  Writing
$\rho_{ij}=\langle i|\rho_A|j\rangle$ and
$q=\sum_{i=1}^m\rho_{ii}$ gives
\begin{align}
 \mathcal D^{(m)}_{a,b}(\rho_A)
 ={}&(\rho_{00}+aq)|0\rangle\langle0|_B
 +b\sum_{i,j=1}^m\rho_{ij}|i\rangle\langle j|_B\nonumber\\
 &+\sqrt b\sum_{i=1}^m
 \bigl(\rho_{0i}|0\rangle\langle i|_B
       +\rho_{i0}|i\rangle\langle0|_B\bigr)
 +r\sum_{i=1}^m\rho_{ii}|f_i\rangle\langle f_i|_B.
 \label{eq:monitored-map}
\end{align}

All entropies and capacities below are in bits.  The natural logarithm
is denoted by $\ln$.  Introduce
\begin{equation}
 \beta=1-a,\qquad
 \kappa(a,b)=
 \begin{cases}
 \displaystyle\frac{a\ln a-b\ln b}{a-b},&a\ne b,\\[1ex]
 1+\ln a,&a=b,
 \end{cases}
 \qquad L_m(a)=\ln a+(1-a)\ln m.
 \label{eq:monitored-thresholds}
\end{equation}
The condition $L_m(a)<0$ is precisely the condition that the optimal
computational-basis ensemble uses the ground state with positive
probability.

\begin{fact}[Additivity of the decay family; consequence of
{\cite[Proposition~2.2 and Theorem~4.2]{Wu2026}}]
\label{fact:monitored-additivity}
For every $m\geq1$ and every finite-dimensional partner channel
$\mathcal M$, the channel $\mathcal D^{(m)}_{a,b}$ satisfies
\[
 \chi(\mathcal D^{(m)}_{a,b}\otimes\mathcal M)
 =\chi(\mathcal D^{(m)}_{a,b})+\chi(\mathcal M),
 \qquad C(\mathcal D^{(m)}_{a,b})=\chi(\mathcal D^{(m)}_{a,b}).
\]
This is the application of Wu's entropy inequality to the stated
coordinate input subspace. \namedref{Section}{subsec:monitored-wu} gives the
restriction argument explicitly.
\end{fact}

\begin{theorem}[Exact Basis-Signaling Criterion]
\label{thm:monitored-basis}
For every $m\geq1$, the classical capacity of
$\mathcal D^{(m)}_{a,b}$ is attained by
computational-basis inputs and separate measurements in the output
basis if and only if
\begin{equation}
 \kappa(a,b)\leq \max\{0,L_m(a)\}.
 \label{eq:monitored-iff}
\end{equation}
In this region its capacity is
\begin{align}
 C(\mathcal D^{(m)}_{a,b})
 &=\chi(\mathcal D^{(m)}_{a,b})
 =\max_{0\leq q\leq1}
 \left\{h_2(\beta q)+\beta q\log_2m-qh_2(a)\right\}
 \nonumber\\
 &=\begin{cases}
 \log_2\!\left(1+m\beta a^{a/\beta}\right),
      &L_m(a)\leq0,\\
 \beta\log_2m,&L_m(a)\geq0.
 \end{cases}
 \label{eq:monitored-basis-capacity}
\end{align}
The two formulas agree at $L_m(a)=0$.
If \eqref{eq:monitored-iff} fails, an explicitly described ensemble
containing coherent superpositions of the ground state and individual
excited levels has Holevo information strictly larger than the maximum
obtainable from computational-basis inputs.
\end{theorem}

For $m=1$ one always has $L_1(a)<0$.  Consequently, the exact criterion
reduces to $\kappa(a,b)\leq0$, and throughout this region
\begin{equation}
 C(\mathcal D^{(1)}_{a,b})
 =\log_2\!\left(1+(1-a)a^{a/(1-a)}\right).
 \label{eq:monitored-qubit-plateau}
\end{equation}
The capacity is independent of $b$ even though $b$ controls the preserved
coherence.  Along the self-complementary line $a=b=t$, the transition
occurs at $t=e^{-1}$.  Thus $0<t\leq e^{-1}$ admits optimal basis
signaling, whereas $e^{-1}<t<1/2$ gives a strict advantage from coherent
signaling.  This is a statement about the computational basis; it does
not assert that every orthogonal input ensemble is suboptimal above
the transition.

\subsection{Degradability and entanglement properties}
\label{subsec:monitored-nonclassical}

\namedeqref{Equation}{eq:monitored-isometry} shows directly that a complementary
channel is $\mathcal D^{(m)}_{b,a}$, up to the fixed identification of
the output bases.  When $b\geq a$, apply amplitude damping with survival
probability $a/b$ to the receiver's excited subspace and leave all
record states unchanged.  The degrading map from $B$ to $E$ has Kraus operators
\begin{equation}
 T_0=|0\rangle\langle0|
   +\sqrt{a/b}\sum_{i=1}^m|i\rangle\langle i|
   +\sum_{i=1}^m|f_i\rangle\langle f_i|,
 \qquad
 T_i=\sqrt{1-a/b}\,|0\rangle\langle i|.
 \label{eq:monitored-degrading}
\end{equation}
The kets in these operators belong to $E$ and the bras to $B$,
using the displayed basis identification. Substitution into
\namedeqref{Eq.}{eq:monitored-map} gives
$\mathcal T\circ\mathcal D^{(m)}_{a,b}
 =\mathcal D^{(m)}_{b,a}$.  Thus the channel is degradable for $b\geq a$
and antidegradable for $b\leq a$. For $r=0$, $a=\gamma$, and
$b=1-\gamma$, this is Ouyang's degrading map for uniform amplitude
damping \cite[Proposition~V.1]{Ouyang2014}; the displayed map also
preserves the record states when $r>0$. For $b>a$, evaluating coherent
information on the uniform-excitation state $\rho_{q,A}$ of
\namedeqref{Eq.}{eq:monitored-average} gives
\begin{equation}
 I_{\mathrm c}(\rho_{q,A},\mathcal D^{(m)}_{a,b})
 =(b-a)q\log_2\!\frac1q+O(q),\qquad q\downarrow0.
 \label{eq:monitored-positive-quantum}
\end{equation}
Its quantum capacity is therefore positive by coherent-information
achievability \cite{Devetak2005}; degradability also removes its
quantum-capacity regularization \cite{DevetakShor2005}.
For $a=b$, the receiver
and environment receive identical channels; the unassisted quantum capacity vanishes.

These channels are not entanglement breaking when $b>0$.  Indeed, the
normalized Choi state, after partial transpose on the reference $R$,
has on the subspace spanned
by $|0\rangle_R|i\rangle_B$ and $|i\rangle_R|0\rangle_B$, the principal
block
\begin{equation}
 \frac{1}{m+1}
 \begin{pmatrix}0&\sqrt b\\\sqrt b&a\end{pmatrix},
 \label{eq:monitored-npt}
\end{equation}
whose determinant is $-b/(m+1)^2$.  The complementary channel has the
same witness with $a,b$ interchanged.  Hence, for the parameter range
under consideration, the channel is neither entanglement breaking nor
Hadamard.  The assertion uses the standard definition of a Hadamard
channel as one with an entanglement-breaking complement.

For any finite input dimension $m+1$, choose
$0<a<\min\{e^{-1},1/(m+1)\}$ and $a<b<e^{-1}$.
These parameters satisfy $a+b<1$. Also,
$a m^{1-a}\le am<1$, so $L_m(a)<0$. The derivative of $x\ln x$
is negative on $(0,e^{-1})$, so its divided difference
$\kappa(a,b)$ is negative.  The capacity in
\eqref{eq:monitored-basis-capacity} has a faithful optimal average
input and remains constant as $b$ varies in this interval, while the
channel has positive quantum capacity.  This gives an open parameter family in every finite input dimension.
A basis encoding and a separate basis measurement achieve its classical
capacity, while a different coding scheme transmits quantum information
at a positive rate.  The output dimension is $2m+1$.

At fixed $a$, the channel with a smaller $b$ can be obtained by
processing the output of the channel with a larger $b$.  If $0<b_0<b_1<1-a$, attenuate the coherent excited
subspace of $\mathcal D^{(m)}_{a,b_1}$ with survival $b_0/b_1$ and
send each lost excitation to its corresponding record $|f_i\rangle$.
Leave existing records unchanged.  This is a quantum channel with
Kraus operators
\begin{equation}
 R_0=|0\rangle\langle0|
 +\sqrt{b_0/b_1}\sum_i|i\rangle\langle i|
 +\sum_i|f_i\rangle\langle f_i|,
 \qquad R_i=\sqrt{1-b_0/b_1}|f_i\rangle\langle i|.
\end{equation}
Its composition with $\mathcal D^{(m)}_{a,b_1}$ is
$\mathcal D^{(m)}_{a,b_0}$.  Thus the quantum capacity cannot decrease
with $b$, whereas the classical capacity remains exactly constant
throughout the basis-optimal interval at fixed $a$.

\subsection{Additivity under input restrictions}
\label{subsec:monitored-wu}

We give the restriction argument because universal additivity of a
channel, by itself, need not pass to an arbitrary input subspace.
Wu's proof for phase-covariant channels \cite[Theorem~4.2]{Wu2026}
uses the stronger structural property needed here.

Let $\mathcal A$ be a channel on a fixed $D$-dimensional space that
commutes with conjugation by every diagonal unitary.  Its normal form
is
\begin{equation}
 \mathcal A(X)=C\odot X+
 \sum_{i\ne j}p_{ij}\langle j|X|j\rangle|i\rangle\langle i|,
 \quad C\succeq0,\quad C_{ii}=p_{ii},\quad
 p_{ij}\geq0,\quad\sum_i p_{ij}=1.
 \label{eq:monitored-phase-normal}
\end{equation}
Here $\odot$ denotes the entrywise (Schur) product. Restrict the
input to the subspace spanned by a subset $S$ of these basis vectors.  The restricted channel is still covariant under the full
output diagonal-unitary group, with its induced action on the input.
Its unique Holevo-optimal average output is consequently diagonal.
Let $\mathcal M_{A'\to B'}$ be any partner channel. For a pure
state $\psi_{AA'}$ with marginals $\rho_A$ and $\rho_{A'}$, write
\begin{equation}
 |\psi\rangle_{AA'}=\sum_{i\in S}\sqrt{u_i}
 |i\rangle_A|v_i\rangle_{A'},\qquad
 |\psi_u\rangle_A=\sum_{i\in S}\sqrt{u_i}|i\rangle_A.
 \label{eq:monitored-restriction}
\end{equation}
The vectors $|v_i\rangle_{A'}$ are unit vectors and need not be
orthogonal; $v_{i,A'}$ denotes their pure-state projectors.
Wu's Schur-weighted block entropy inequality gives
\begin{equation}
 S\bigl((\mathcal A\otimes\mathcal M)(\psi_{AA'})\bigr)
 \geq S\bigl(\mathcal A(\psi_{u,A})\bigr)
 +\sum_{i\in S}u_i S\bigl(\mathcal M(v_{i,A'})\bigr).
 \label{eq:monitored-wu-bound}
\end{equation}
The reconstructed state $\psi_{u,A}$ lies in the restricted input
space. The outputs $\mathcal A(\psi_{u,A})$ and
$\mathcal A(\rho_A)$ have the same diagonal. Let $\sigma_{\ast,B}$ and
$\sigma_{\ast,B'}$ be the optimal output averages of the restricted channel
and of $\mathcal M$, respectively. Logarithms are taken on their
effective output supports. Since $\sigma_{\ast,B}$ is diagonal, its cross
entropy is the same for these two outputs. Also,
$\rho_{A'}=\sum_i u_i v_{i,A'}$. Subtracting
\namedeqref{Eq.}{eq:monitored-wu-bound} from the cross entropy against
$\sigma_{\ast,B}\otimes\sigma_{\ast,B'}$ therefore gives
\begin{align}
 D\bigl((\mathcal A\otimes\mathcal M)(\psi_{AA'})
       \Vert\sigma_{\ast,B}\otimes\sigma_{\ast,B'}\bigr)
 &\le D(\mathcal A(\psi_{u,A})\Vert\sigma_{\ast,B})
       +\sum_i u_iD(\mathcal M(v_{i,A'})\Vert\sigma_{\ast,B'})\nonumber\\
 &\le\chi(\mathcal A|_S)+\chi(\mathcal M).
 \label{eq:monitored-restricted-radius}
\end{align}
Here $\mathcal A|_S$ denotes restriction of the input to the specified
coordinate subspace. Convexity extends the bound to mixed joint inputs.
The information-radius characterization then gives the upper
additivity bound; product ensembles give the reverse bound. This is
the argument in Wu's Proposition~2.2, based on the output-average
criterion of Holevo--Shirokov \cite{HolevoShirokov2004}.
It requires equality of the indicated cross entropies, rather than a
strong-superadditivity statement for every constrained convex roof.

To apply this fact to \eqref{eq:monitored-map}, extend the input by the
record vectors $|f_i\rangle$ and let those extra basis inputs be
transmitted as mutually orthogonal states, while removing all
coherences between this auxiliary sector and the original input.
The resulting channel, with both input and output dimension $2m+1$,
has the form
\eqref{eq:monitored-phase-normal}: its coherent block is the rank-one
matrix generated by $(1,\sqrt b,\ldots,\sqrt b)$, its jumps have
weights $a$ to the ground state and $r$ to the corresponding record,
and the auxiliary block of $C$ is the identity.
Restricting to the original input gives $\mathcal D^{(m)}_{a,b}$.
This proves \namedref{Fact}{fact:monitored-additivity}. In particular, this assertion is
an application of Wu's entropy theorem rather than an independent
new general additivity theorem.

\subsection{An entropy inequality}
\label{subsec:monitored-scalar}

Write a pure input as $\sqrt{1-q}|0\rangle_A+\sqrt q|v\rangle_A$,
where $|v\rangle_A=\sum_{i=1}^m\sqrt{u_i}e^{\mathrm i\theta_i}|i\rangle_A$
is a unit vector and $u$ is a probability distribution. In the
receiver subspace spanned by the ground state and the corresponding
unit vector $|v\rangle_B$, the output has the positive block
\begin{equation}
 A(q)=
 \begin{pmatrix}
 1-q+aq&\sqrt{bq(1-q)}\\
 \sqrt{bq(1-q)}&bq
 \end{pmatrix}.
 \label{eq:monitored-output-block}
\end{equation}
Its trace is $1-rq$ and its determinant is $abq^2$.
The other nonzero eigenvalues are $rqu_i$.  Define
\begin{equation}
 \lambda_\pm(q)=\frac12\left(1-rq\pm
 \sqrt{(1-rq)^2-4abq^2}\right),\qquad
 g_{a,b}(q)=H\bigl(\lambda_+(q),\lambda_-(q),rq\bigr).
 \label{eq:monitored-g}
\end{equation}
Then the pure output entropy is exactly
\begin{equation}
 S\bigl(\mathcal D^{(m)}_{a,b}(\psi_A)\bigr)
 =g_{a,b}(q)+rqH(u).
 \label{eq:monitored-pure-entropy}
\end{equation}
For a fixed $q$, the extra term $rqH(u)$ is nonnegative. A signal
supported on the ground state and one excited level attains the lower
bound $g_{a,b}(q)$.

\begin{lemma}[A Supporting Line for the Pure Output Entropy]
\label{lem:monitored-entropy-line}
For $s_{\mathrm{ent}}\geq0$,
\begin{equation}
 g_{a,b}(q)\geq qH(a,b,r)-\frac{s_{\mathrm{ent}}}{\ln2}(1-q)
 \quad\hbox{for every }q\in[0,1]
 \label{eq:monitored-entropy-line}
\end{equation}
holds if and only if $\kappa(a,b)\leq s_{\mathrm{ent}}$.
In particular, $g_{a,b}(q)\geq qH(a,b,r)$ for every $q$ if and only
if $\kappa(a,b)\leq0$.
\end{lemma}

\begin{proof}
Put $c=a+b$ and $k=\sqrt{ab}$.  For $q>0$ set $t=(1-q)/q$.
The rescaled block $A(q)/q$ has eigenvalues $\mu_\pm(t)$ satisfying
\begin{equation}
 \mu_+(t)+\mu_-(t)=t+c,\qquad
 \mu_+(t)\mu_-(t)=ab.
\end{equation}
Direct use of $S(qX)=qS(X)-q\operatorname{Tr}(X)\log_2q$ gives
\begin{align}
 \frac{\ln2}{q}\bigl[g_{a,b}(q)-qH(a,b,r)\bigr]
 &=F(t),\nonumber\\
 F(t)&=(1+t)\ln(1+t)
   -\sum_{s\in\{+,-\}}\mu_s(t)\ln\mu_s(t)
   +a\ln a+b\ln b.
 \label{eq:monitored-F}
\end{align}
In particular, $F(0)=0$.

For $u\geq2k$, let $\mu_\pm$ have sum $u$ and product $k^2$, and
define the continuous function
\begin{equation}
 M(u)=\exp\!\left(
 \frac{\mu_+\ln\mu_+-\mu_-\ln\mu_-}{\mu_+-\mu_-}
 \right).
 \label{eq:monitored-identric}
\end{equation}
At equal eigenvalues the quotient is interpreted by continuity.
Differentiation yields
\begin{equation}
 F'(t)=\ln(1+t)-\ln M(t+c),\qquad
 \ln M(c)=\kappa(a,b).
 \label{eq:monitored-Fprime}
\end{equation}
We next prove the derivative bound $M'(u)\leq1$ directly.  Write
$u=2k\cosh x$, so that $\mu_\pm=ke^{\pm x}$.  For $x>0$,
\begin{equation}
 M'(u)=
 \frac{e^{x\coth x}(\sinh x\cosh x-x)}{2\sinh^3x}.
 \label{eq:monitored-Mprime}
\end{equation}
Let
\begin{equation}
 J(x)=\ln\!\frac{2\sinh^3x}{\sinh x\cosh x-x}-x\coth x.
\end{equation}
It satisfies $\lim_{x\to\infty}J(x)=0$ and
\begin{equation}
 J'(x)=
 \frac{2\sinh^2x-x\sinh x\cosh x-x^2}
 {\sinh^2x(\sinh x\cosh x-x)}\leq0.
 \label{eq:monitored-Jprime}
\end{equation}
Indeed, the numerator has the power series
\begin{equation}
 \sum_{n=3}^\infty
 \frac{2^{2n-2}(4-2n)}{(2n)!}x^{2n},
\end{equation}
whose coefficients are negative.  Thus $J(x)\geq0$, proving
$M'(u)\leq1$.  Continuity treats $x=0$, where $M'(2k)=e/3<1$.

Suppose $\kappa(a,b)\leq s_{\mathrm{ent}}$ and $s_{\mathrm{ent}}\geq0$.  Integration gives
\begin{equation}
 M(t+c)\leq M(c)+t\leq e^{s_{\mathrm{ent}}}+t\leq e^{s_{\mathrm{ent}}}(1+t).
\end{equation}
Consequently, $F'(t)+s_{\mathrm{ent}}\geq0$, and hence
$F(t)+s_{\mathrm{ent}} t\geq0$.  Since $qt=1-q$, this is
\namedeqref{Eq.}{eq:monitored-entropy-line} for $q>0$; the case $q=0$ follows
by continuity.  Conversely, if \eqref{eq:monitored-entropy-line}
holds, then $F(t)+s_{\mathrm{ent}} t\geq0$ for all $t\geq0$.  The function vanishes at $t=0$, so its right derivative there must
be nonnegative. That derivative is $s_{\mathrm{ent}}-\kappa(a,b)$.
\end{proof}

\subsection{Optimality of basis signaling}
\label{subsec:monitored-capacity-proof}

Averaging an input over diagonal phases and over permutations of the
excited levels preserves its total excitation $q$. Channel covariance
and entropy concavity imply that this averaging cannot decrease the
entropy of the ensemble's average output.  The resulting input is
\begin{equation}
 \rho_{q,A}=(1-q)|0\rangle\langle0|_A
 +\frac{q}{m}\sum_{i=1}^m|i\rangle\langle i|_A,
 \label{eq:monitored-average}
\end{equation}
and its output entropy is
\begin{equation}
 s_m(q)=h_2(\beta q)+\beta q\log_2m
 +\beta q h_2(b/\beta).
 \label{eq:monitored-average-entropy}
\end{equation}
The entropy of each excited basis output is
$H(a,b,r)=h_2(a)+\beta h_2(b/\beta)$.
Consequently, the maximum Holevo information obtainable from
computational-basis inputs is the maximum of the strictly concave
function
\begin{equation}
 f_m(q)=s_m(q)-qH(a,b,r)
       =h_2(\beta q)+\beta q\log_2m-qh_2(a).
 \label{eq:monitored-basis-objective}
\end{equation}
Its stationary point, before imposing $q\leq1$, is
\begin{equation}
 q_0=\frac{z}{\beta(1+z)},\qquad
 z=m\beta a^{a/\beta}.
 \label{eq:monitored-basis-q}
\end{equation}
The point lies in $(0,1)$ exactly when $L_m(a)<0$; otherwise the
maximum occurs at $q=1$.  This proves the elementary maximization
in \eqref{eq:monitored-basis-capacity}.

Suppose first that $L_m(a)\leq0$ and $\kappa(a,b)\leq0$.
For every pure-state input ensemble of average excitation $q$,
\eqref{eq:monitored-pure-entropy} and
\namedref{Lemma}{lem:monitored-entropy-line} bound the mean of the signal output entropies below by $qH(a,b,r)$.
The entropy of the average output is at most $s_m(q)$ by the
preceding symmetrization.  Its Holevo information
is therefore at most $f_m(q)$, proving optimality of the basis
ensemble.

Suppose next that $L_m(a)>0$ and $\kappa(a,b)\leq L_m(a)$.
The same argument, with $s_{\mathrm{ent}}=L_m(a)$, bounds the Holevo information
by
\begin{equation}
 f_m(q)+\frac{L_m(a)}{\ln2}(1-q).
\end{equation}
But $f'_m(1)=L_m(a)/\ln2$, and concavity gives
$f_m(q)\leq f_m(1)+f'_m(1)(q-1)$.  The two linear terms cancel,
leaving the upper bound $f_m(1)$, again attained by the basis
ensemble.  Refining mixed signal states into pure states can only
increase Holevo information, so these upper bounds cover all
ensembles.

We now prove the necessity of the threshold.
If $L_m(a)<0$ and $\kappa(a,b)>0$, the lemma supplies a
$q_1\in(0,1)$ with
\begin{equation}
 \delta(q_1):=g_{a,b}(q_1)-q_1H(a,b,r)<0.
\end{equation}
Start with the optimal basis ensemble of average
$\rho_{q_0,A}$. Choose $0<\epsilon<\min\{(1-q_0)/(1-q_1),q_0/q_1\}$
so that the probabilities remaining below are nonnegative. Replace total
ground-state weight $\epsilon(1-q_1)$ and total excited-state
weight $\epsilon q_1$ by the $2m$ vectors
\begin{equation}
 |\psi_{i,\pm}\rangle_A
 =\sqrt{1-q_1}|0\rangle_A\pm\sqrt{q_1}|i\rangle_A,
 \qquad 1\leq i\leq m,
 \label{eq:monitored-improving-ensemble}
\end{equation}
each with weight $\epsilon/(2m)$.  Remove excited-state weight
uniformly over $i$.  This preserves the average input exactly and
reduces the average output entropy by $-\epsilon\delta(q_1)>0$.
Thus its Holevo information strictly exceeds the basis maximum.

Finally let $L_m(a)\geq0$ and $\kappa(a,b)>L_m(a)$.
For $q_1<1$ sufficiently close to one,
\begin{equation}
 \delta(q_1)
 =-\frac{\kappa(a,b)}{\ln2}(1-q_1)
  +o(1-q_1).
 \label{eq:monitored-delta-expansion}
\end{equation}
Mix the uniformly distributed excited basis ensemble, with total
weight $1-\epsilon$, and the ensemble
\eqref{eq:monitored-improving-ensemble}, with total weight
$\epsilon$.  Its mean excitation is
$\bar q=1-\epsilon(1-q_1)$, and its Holevo information is
$f_m(\bar q)-\epsilon\delta(q_1)$.
The derivative of this quantity at $\epsilon=0$ is
\begin{equation}
 -(1-q_1)\frac{L_m(a)}{\ln2}-\delta(q_1)>0
\end{equation}
for $q_1$ close enough to one.  This also proves strict improvement at $L_m(a)=0$, and completes
the proof of
\namedref{Theorem}{thm:monitored-basis}.

\subsection{Convex-envelope formula}
\label{subsec:monitored-convex-envelope}

Although the preceding theorem evaluates the capacity in closed
form only in the basis-optimal region, the capacity throughout the
whole region $a,b>0$, $a+b\le1$, reduces to a one-dimensional
convex-envelope problem.
Let $\operatorname{co}g_{a,b}$ denote the lower convex envelope of
$g_{a,b}$ on $[0,1]$.  Then
\begin{equation}
 C(\mathcal D^{(m)}_{a,b})
 =\max_{0\leq q\leq1}
 \left\{s_m(q)-(\operatorname{co}g_{a,b})(q)\right\}.
 \label{eq:monitored-full-capacity}
\end{equation}
For the upper bound, every pure signal with excitation $q_x$ has
entropy at least $g_{a,b}(q_x)$, and hence any ensemble of mean
excitation $q$ has average entropy at least
$(\operatorname{co}g_{a,b})(q)$.  Its average-output entropy is at
most $s_m(q)$.  For the reverse bound, choose at most two excitation
values whose mixture attains the lower convex envelope at $q$.
For an interior $q$, a supporting line to the convex envelope meets the
compact graph of $g_{a,b}$ at contact points bracketing $q$; their
two extreme abscissas suffice. At an endpoint, one value suffices.
For each selected excitation $q_j$, use the $2m$ vectors in
\namedeqref{Eq.}{eq:monitored-improving-ensemble} with $q_1$ replaced by
$q_j$, uniformly over the sign and level. Each signal has entropy
$g_{a,b}(q_j)$, and this subensemble has average $\rho_{q_j,A}$.
Mixing the two subensembles with the convex-envelope weights gives
average $\rho_{q,A}$ and mean signal entropy
$(\operatorname{co}g_{a,b})(q)$. It therefore attains the displayed value.  Universal additivity turns this one-use expression into
the ordinary classical capacity.

\subsection{Limitations of a common excitation probability}
\label{subsec:common-excitation-comparison}

The convex envelope determines whether the signals must be allowed
to have different excitation probabilities.
For the qubit-input member, suppose every pure signal has the same excitation
$q$.  Phase averaging maximizes the average-output entropy, and a pair of
opposite phases attains it.  The best rate under this restriction is therefore
\begin{equation}
 \chi_{\mathrm{eq}}(a,b)
 =\max_{0\le q\le1}\{s_1(q)-g_{a,b}(q)\}.
 \label{eq:common-excitation-rate}
\end{equation}
This is the lower bound given by Giovannetti and Fazio
\cite[Eq.~(55)]{GiovannettiFazio2005}.  They state it as a lower bound. The following result quantifies
how far it can lie below the optimized one-use Holevo information.

\begin{proposition}[Strict Suboptimality of a Common Excitation]
\label{prop:common-excitation-gap}
Let $a,b>0$, $a+b\le1$, and $\kappa(a,b)\le0$.  Then
\begin{equation}
 \chi_{\mathrm{eq}}(a,b)
 < C(\mathcal D^{(1)}_{a,b})
 =\log_2\!\left[1+(1-a)a^{a/(1-a)}\right].
 \label{eq:common-excitation-strict}
\end{equation}
Furthermore, for every fixed $c>1$, the family $a=t$, $b=ct$ satisfies, for
all sufficiently small $t>0$,
\begin{equation}
 Q(\mathcal D^{(1)}_{t,ct})>0,\qquad
 \lim_{t\downarrow0}C(\mathcal D^{(1)}_{t,ct})=1,\qquad
 \lim_{t\downarrow0}\chi_{\mathrm{eq}}(t,ct)=0.
 \label{eq:common-excitation-limit}
\end{equation}
Neither the channel nor its complement is entanglement breaking for $t>0$.
\end{proposition}

\begin{proof}
The derivative estimate in the supporting-line proof is strict:
$M'(u)<1$ at every finite argument.  If $\kappa(a,b)\le0$, then
$M(a+b)\le1$, and hence $M(a+b+t)<1+t$ for $t>0$.
Consequently $F'(t)>0$ and $F(t)>0$ for $t>0$.  Returning to excitation
variables gives
\begin{equation}
 g_{a,b}(q)>qH(a,b,1-a-b),\qquad 0<q<1.
 \label{eq:common-excitation-strict-entropy}
\end{equation}
Therefore $s_1(q)-g_{a,b}(q)$ is strictly less than the basis objective
$f_1(q)$ at every interior point.  At $q=0$ and $q=1$, the common-excitation
ensemble carries zero information.  The basis objective has a positive
maximum at an interior excitation.  Continuity on the compact interval
therefore proves \eqref{eq:common-excitation-strict}.

For $a=t$ and $b=ct$,
\begin{equation}
 \kappa(t,ct)=\ln t+\frac{c\ln c}{c-1}.
\end{equation}
The assumptions hold, for example, whenever
$0<t<\min\{(1+c)^{-1},c^{-c/(c-1)}\}$.
The capacity limit follows from $t\ln t\to0$ in the closed formula.
At $t=0$, both $s_1(q)$ and $g_{0,0}(q)$ equal $h_2(q)$.
Continuity of entropy and compactness give uniform convergence of their
difference to zero on $[0,1]$, proving the last limit.  Since $b>a>0$,
the degrading map and positive small-excitation coherent information give
$Q>0$; the Choi partial-transpose witnesses establish the two
non-entanglement-breaking assertions.
\end{proof}

For every $b>0$, the two opposite-phase outputs at any $0<q<1$ are distinct,
so $\chi_{\mathrm{eq}}(a,b)>0$.  Therefore the ratio $C(\mathcal D^{(1)}_{t,ct})/\chi_{\mathrm{eq}}(t,ct)$
is unbounded as $t\downarrow0$. The loss is caused by the restriction
on the one-use ensemble. The channels are single-letter throughout.
The convex-envelope optimization permits different excitation values within
one ensemble and identifies when this freedom is essential.

\subsection{Rank of the optimal average}
\label{subsec:monitored-faithful}

The channel in \eqref{eq:monitored-map} is injective for $b>0$:
the excited block determines all excited-sector entries, the
ground--excited block determines the corresponding coherences, and
the ground output entry minus $a\sum_{i=1}^m\rho_{ii}$ determines
$\rho_{00}$.  Hence
$\rho_A\mapsto S(\mathcal D^{(m)}_{a,b}(\rho_A))$ is strictly
concave.  The minimum mean signal entropy at fixed input is a convex function.
Subtracting it preserves strict concavity.  The constrained Holevo
function therefore has a unique maximizing average input.
Phase and permutation covariance force it to have the form
\eqref{eq:monitored-average} for a unique $q_\ast$.

In the basis-optimal region, the preceding upper bounds and
strict concavity of $f_m$ give $q_\ast=q_0\in(0,1)$ when
$L_m(a)<0$, and $q_\ast=1$ when $L_m(a)\geq0$.
Outside that region, the capacity strictly exceeds the maximum
of $f_m$.  At $q=1$, the lower convex envelope has value
$g_{a,b}(1)=H(a,b,r)$, because a probability distribution on
$[0,1]$ of mean one is concentrated at one.  Therefore the best
Holevo information at $q=1$ is exactly $f_m(1)$.
At $q=0$ it is zero.  Neither endpoint can maximize outside the
basis-optimal region, so $0<q_\ast<1$ there.  Consequently,
\begin{equation}
 \rho_{\ast,A}>0
 \quad\Longleftrightarrow\quad
 L_m(a)<\max\{0,\kappa(a,b)\}.
 \label{eq:monitored-faithful-iff}
\end{equation}
If the inequality fails, the unique optimum has zero ground-state
weight and rank $m$, even though the channel is injective and
neither it nor its complement is entanglement breaking.
Thus injectivity and the absence of an entanglement-breaking channel
or complement do not imply a full-rank Holevo-optimal average.

The optimal average output is always faithful on the effective output
space. Indeed, a basis ensemble has positive Holevo information because
$b>0$, so the optimum has $q_\ast>0$. Its output eigenvalues are
\begin{equation}
 1-(1-a)q_\ast,\qquad
 \frac{bq_\ast}{m}\ \ (m\text{ times}),\qquad
 \frac{rq_\ast}{m}\ \ (m\text{ times when }r>0).
 \label{eq:monitored-output-faithful}
\end{equation}
They are all positive: the first is at least $a>0$, and the unused
record space is omitted when $r=0$. Hence the output average can be full rank on its effective space
while the optimal input has smaller rank.

\subsection{Amplitude damping in dimensions nine and ten}
\label{subsec:monitored-ordinary-ad}

The boundary $r=0$ is the ordinary uniform multilevel
amplitude-damping channel.  Write $a=\gamma$, $b=1-\gamma$, with
$0<\gamma<1$, and remove the unused record states.  The channel
then has equal input and output dimension $d=m+1$. Denote it by
$\mathcal A_{\gamma,d;A\to B}$; its Kraus operators are
\begin{equation}
 K_0=|0\rangle\langle0|+
 \sqrt{1-\gamma}\sum_{i=1}^{d-1}|i\rangle\langle i|,
 \qquad K_i=\sqrt\gamma\,|0\rangle\langle i|.
 \label{eq:monitored-ordinary-ad-kraus}
\end{equation}
These are precisely the Kraus operators of Ouyang's uniform
amplitude-damping family \cite[Sec.~V.A]{Ouyang2014}. Its
additivity follows from the triangular-support theorem of Tang
\emph{et al.}\ \cite{Tang2026} and from Wu's theorem \cite{Wu2026}.
The scalar calculation extends the qubit analysis of
Giovannetti--Fazio \cite{GiovannettiFazio2005} to a uniform excited
subspace. The endpoint test gives the closed capacity on an exact
dimension-dependent noise interval.

For $a+b=1$, one has $\kappa(a,b)>0$.  To see this, put
$t=a/b\geq1$, interchanging $a,b$ if necessary.  Then
\begin{equation}
 \kappa(a,b)=\frac{t\ln t}{t-1}-\ln(1+t)>0,
\end{equation}
because $x\mapsto\ln x/(x-1)$ is strictly decreasing for $x>1$;
the value at $t=1$ is $1-\ln2>0$.
Thus \eqref{eq:monitored-iff} is equivalent to
\begin{equation}
 \ln(d-1)\geq
 \begin{cases}
 \displaystyle\frac{\ln(\gamma/(1-\gamma))}{2\gamma-1},
       &\gamma\ne\tfrac12,\\[1ex]
 2,&\gamma=\tfrac12.
 \end{cases}
 \label{eq:monitored-ordinary-ad-threshold}
\end{equation}
Whenever this condition holds,
\begin{equation}
 C(\mathcal A_{\gamma,d})
 =(1-\gamma)\log_2(d-1),\qquad
 \rho_{\ast,A}=\frac1{d-1}\sum_{i=1}^{d-1}
 |i\rangle\langle i|_A.
 \label{eq:monitored-ordinary-ad-closed}
\end{equation}
The unique optimal average has rank $d-1$.

To understand the dimension threshold, put $x=2\gamma-1$.
The right side of \eqref{eq:monitored-ordinary-ad-threshold}
is $2\operatorname{arctanh}(x)/x$, continued as $2$ at zero.
Its power series
\begin{equation}
 2\sum_{k=0}^\infty\frac{x^{2k}}{2k+1}
\end{equation}
shows that it is symmetric about $\gamma=1/2$, has minimum
$2$, and increases strictly with $|\gamma-1/2|$.
There is consequently no basis-optimal parameter in $0<\gamma<1$
when $2\le d\leq8$, whereas a nonempty interval
appears for every $d\geq9$.
Two exact examples are
\begin{align}
 d=9:\quad&\frac13\leq\gamma\leq\frac23,
 &C(\mathcal A_{\gamma,9})&=3(1-\gamma),\nonumber\\
 d=10:\quad&\frac14\leq\gamma\leq\frac34,
 &C(\mathcal A_{\gamma,10})&=(1-\gamma)\log_2 9.
 \label{eq:monitored-dim9-dim10}
\end{align}
The endpoints follow by direct substitution:
the threshold is $\ln8$ at $\gamma=1/3$ and $\ln9$ at
$\gamma=1/4$.  In the lower halves of these intervals,
$\gamma<1/2$, the quantum capacity is positive despite the
optimality of computational-basis signaling for the classical
task.  At $\gamma=1/2$ the channel is self-complementary.
Outside the stated interval, coherent signaling strictly beats
the best computational-basis ensemble and the unique
Holevo-optimal average is faithful.

\paragraph{A shorter proof for ordinary amplitude damping.}
For $r=0$ the threshold also follows directly from the scalar
reduction in \namedeqref{Eq.}{eq:monitored-full-capacity}.  Here the pure-output entropy is itself convex, so the more general
entropy inequality of \namedref{Lemma}{lem:monitored-entropy-line} is unnecessary.  Define
\begin{equation}
 G(c)=h_2\!\left(\frac12\left(1+\sqrt{1-c^2}\right)\right),
 \qquad 0\leq c\leq1.
\end{equation}
Writing $s=\sqrt{1-c^2}$ gives, for $0<c<1$,
\begin{equation}
 G''(c)=\frac{\operatorname{arctanh}(s)-s}{s^3\ln2}>0.
 \label{eq:monitored-Gconvex}
\end{equation}
The value at $c=1$ is the continuous limit $1/(3\ln2)$.
This elementary convexity is also the familiar entropy--concurrence
convexity in the two-qubit formation formula \cite{Wootters1998}.
Here $g_{\gamma,1-\gamma}(q)
=G(2\sqrt{\gamma(1-\gamma)}\,q)$, so its lower convex envelope
is itself.  \namedeqref{Equation}{eq:monitored-full-capacity} reduces to
the strictly concave objective
\begin{equation}
 J_{\gamma,m}(q)
 =h_2((1-\gamma)q)+(1-\gamma)q\log_2m
 -G(2\sqrt{\gamma(1-\gamma)}\,q).
\end{equation}
Its derivative diverges to $+\infty$ at $q=0$, whereas
\begin{equation}
 J_{\gamma,m}'(1)
 =\frac{1-\gamma}{\ln2}
 \left[\ln m-
 \frac{\ln(\gamma/(1-\gamma))}{2\gamma-1}\right],
 \label{eq:monitored-AD-endpoint-derivative}
\end{equation}
with the ratio replaced by $2$ at $\gamma=1/2$.
Strict concavity puts the unique maximizer at $q=1$ exactly
when this derivative is nonnegative, immediately giving
\eqref{eq:monitored-ordinary-ad-threshold} and the capacity in
\eqref{eq:monitored-ordinary-ad-closed}.

\subsection{Optimal quantum coding on the excited subspace}
\label{subsec:monitored-quantum-match}
The classical threshold has a direct counterpart in quantum
communication. For $0\le\gamma\le1/2$, Ouyang's degrading map obeys
\begin{equation}
 \mathcal A_{\frac{1-2\gamma}{1-\gamma},d;B\to E}
 \circ\mathcal A_{\gamma,d;A\to B}
 =\mathcal A_{1-\gamma,d;A\to E}
 =\mathcal A^c_{\gamma,d;A\to E}
 \label{eq:monitored-ouyang-degrading}
\end{equation}
\cite[Proposition~V.1]{Ouyang2014}, with the fixed identification of
the receiver and environment bases. Thus the single-letter
coherent-information formula applies \cite{DevetakShor2005}.
For $0<\gamma<1/2$, the channel and its complement are covariant
under arbitrary unitaries on the excited subspace. Concavity of
coherent information permits averaging an input over those unitaries,
as in Ouyang's covariance reduction
\cite[Corollary~IV.3]{Ouyang2014}.
The averaged input is $\rho_{q,A}$ in
\eqref{eq:monitored-average}, and hence
\begin{equation}
 Q(\mathcal A_{\gamma,m+1})
 =\max_{0\leq q\leq1} I_{\gamma,m}(q),\qquad
 I_{\gamma,m}(q)
 =h_2((1-\gamma)q)-h_2(\gamma q)
   +(1-2\gamma)q\log_2m.
 \label{eq:monitored-Q-scalar}
\end{equation}
The single-letter formula and symmetry reduction are established
methods; related multilevel amplitude-damping calculations appear in
Ref.~\cite{ChessaGiovannetti2021}.

Direct differentiation gives
\begin{align}
 I_{\gamma,m}''(q)
 &=-\frac{1-2\gamma}
 {q\ln2\,[1-(1-\gamma)q](1-\gamma q)}<0,\nonumber\\
 I_{\gamma,m}'(1)
 &=\frac{1-2\gamma}{\ln2}
 \left[\ln m-
 \frac{\ln(\gamma/(1-\gamma))}{2\gamma-1}\right].
 \label{eq:monitored-Q-endpoint}
\end{align}
The derivative at zero diverges to $+\infty$.
The bracket in \eqref{eq:monitored-Q-endpoint} is exactly the
bracket in the classical endpoint derivative
\eqref{eq:monitored-AD-endpoint-derivative}.
Thus, in the degradable region, the uniform state on the excited
subspace maximizes coherent information if and only if
computational-basis signaling attains the unrestricted classical
capacity.  If the threshold fails, both optimizing average inputs
have nonzero ground-state weight, and allowing that weight
strictly improves each capacity over its value on the excited
subspace. The two optimizing values of $q$ need not be equal.

Indeed, restriction to the excited subspace produces the
$m$-dimensional quantum erasure channel with erasure probability
$\gamma$: a successful transmission preserves the entire state,
and a loss produces the orthogonal ground-state flag.
Its established capacities are
$(1-\gamma)\log_2m$ and
$\max\{1-2\gamma,0\}\log_2m$
\cite{BennettDiVincenzoSmolin1997}.
The threshold specifies exactly when this restriction attains
both capacities of the unrestricted amplitude-damping channel,
evaluated as separate coding tasks.  For $\gamma\geq1/2$ the
unrestricted channel is antidegradable and has zero quantum
capacity.  Combining the two cases, throughout the basis-optimal
interval,
\begin{equation}
 C(\mathcal A_{\gamma,d})=(1-\gamma)\log_2(d-1),\qquad
 Q(\mathcal A_{\gamma,d})
 =\max\{1-2\gamma,0\}\log_2(d-1).
 \label{eq:monitored-CQ-closed}
\end{equation}
In particular, both formulas are exact for $d=10$ and
$1/4\leq\gamma\leq3/4$. The additional result for Ouyang's established
family is the equality of the classical and quantum optimal-subspace
boundaries for $0<\gamma<1/2$: it follows from the common bracket in
their endpoint derivatives.

\subsection{Compression of a fixed output sector}
\label{subsec:monitored-compression}

The fixed mixed record in the channel of Giovannetti--Fazio
\cite{GiovannettiFazio2005} admits an exact reversible compression.
For a concrete realization, consider the qubit-input isometry,
with $s\geq2$,
\begin{equation}
 |0\rangle_A\longmapsto|0,0\rangle_{BE},\qquad
 |1\rangle_A\longmapsto
 \sum_{j=0}^{s-1}\sqrt{p_j}|j,s-1-j\rangle_{BE},
 \quad p_j>0,
 \label{eq:monitored-old-family}
\end{equation}
where $\sum_{j=0}^{s-1}p_j=1$.
Set $a=p_0$, $b=p_{s-1}$ and $r=\sum_{j=1}^{s-2}p_j$.
For $s>2$, its middle output sector is the fixed state
\begin{equation}
 \tau_{\mathrm{mid}}=
 \frac1r\sum_{j=1}^{s-2}p_j|j\rangle\langle j|
\end{equation}
with input-dependent weight $r\rho_{11}$.
Compress that entire sector to one flag, leaving the ground/top
two-dimensional sector unchanged. Explicitly, let $P$ project onto
the ground/top plane, $P_{\mathrm{mid}}=\mathbb{1}-P$, and let $U$
isometrically identify that plane with the nonflag plane of a qutrit.
The maps are
\begin{align}
 \mathcal C(Y)&=UPYP U^\dagger+
          \operatorname{Tr}(P_{\mathrm{mid}}Y)|f\rangle\langle f|,\\
 \mathcal R(Z)&=U^\dagger ZU+
          \langle f|Z|f\rangle\tau_{\mathrm{mid}}.
\end{align}
Here $U$ is extended by zero off the plane. Each map is completely
positive and trace preserving. They convert the two output channels
exactly into one another. By data processing in both directions,
the channels have exactly the same Holevo information
at every block length, even when tensored with an arbitrary
partner channel.  Their common representative is
$\mathcal D^{(1)}_{a,b}$.

The state $\tau_{\mathrm{mid}}$ appears only in the orthogonal
record sector. It is not a tensor factor of the entire output.
The two channels simulate each other by the displayed output maps. Thus
additional dimensions in this fixed sector do not enlarge the Holevo
information at any blocklength. The closed formula
\eqref{eq:monitored-qubit-plateau} applies when
$\kappa(p_0,p_{s-1})\le0$, and the convex-envelope formula
\eqref{eq:monitored-full-capacity} applies throughout the parameter
region. When $s=2$, there is no middle sector and the channel is
already ordinary qubit amplitude damping.

\section{Semidefinite bounds on Holevo information}
\label{csdp:supplement}

We approximate the optimization over signal ensembles by grouping
signals into positive input operators. We then approximate the entropy
of the average output by a function with an exact semidefinite
representation. The first step adapts the positive-decomposition and
reference-state method of Adesso--Fang \cite[Appendix~I]{AdessoFang2026}.
Certified convex approximations to Holevo information were developed
earlier by Sutter \emph{et al.}\ \cite{SutterEtAl2016}.

Every approximation below applies to the one-use Holevo information
of an arbitrary finite-dimensional channel. To obtain the classical
capacity bounds in \namedref{Corollary}{csdp:capacity-corollary}, we use the
separate additivity theorems of Adesso--Fang
\cite[Theorem~5]{AdessoFang2026} and Goel
\cite[Theorem~1.3]{Goel2026}. In this section, $\delta$ denotes an
entropy-discretization error; it is unrelated to the formation-cost
deficit used in \namedref{Sec.}{og:section}.

\subsection{Representing ensembles by positive operators}
\label{csdp:decomposition-section}

Choose $\mathcal M_{A\to Q}$ to be either the channel
$\mathcal N_{A\to B}$ or one of its complementary channels.
For a pure input, the entropies of these two outputs are equal.
Let $\mathcal G=\{\tau_{j,Q}\}_{j=1}^g$ be a finite set of
full-rank reference states satisfying
\begin{equation}
 0\le\min_j D(\omega_Q\Vert\tau_{j,Q})\le\delta
 \quad\text{for every state }\omega_Q.
 \label{csdp:grid-condition}
\end{equation}
\namedeqref{Condition}{csdp:grid-condition} is identical to
\namedeqref{Eq.}{csdp:main-grid}.  Define
\begin{equation}
 H_{j,A}=\mathcal{M}^\dagger(-\log_2\tau_{j,Q}),
 \qquad
 V_{\mathcal{G}}(\mathcal{N})
 =\max_{\substack{X_{j,A}\succeq0\\
                  \sum_j\operatorname{Tr}(X_{j,A})=1}}
 \left[
 S\!\left(\mathcal{N}\!\left(\sum_jX_{j,A}\right)\right)
 -\sum_j\operatorname{Tr}(H_{j,A}X_{j,A})
 \right].
 \label{csdp:entropy-program}
\end{equation}
Each variable $X_{j,A}$ combines the probabilities and input states
of signals assigned to reference $j$. Their sum is the input average,
which is optimized rather than fixed. The feasible set is compact
and convex. The objective is continuous and concave, so its
maximization is a convex optimization problem and its maximum is attained.

\begin{fact}[A finite positive decomposition; adapted from
{\cite[Appendix~I.3]{AdessoFang2026}}]
\label{csdp:decomposition-lemma}
Under \namedeqref{condition}{csdp:grid-condition},
\begin{equation}
 \chi(\mathcal{N})-\delta
 \le V_{\mathcal{G}}(\mathcal{N})
 \le\chi(\mathcal{N}).
 \label{csdp:entropy-program-error}
\end{equation}
From every feasible tuple in \namedeqref{Eq.}{csdp:entropy-program},
one can construct a pure-state ensemble whose Holevo information is
at least the value of the objective at that tuple.
Here the input average is optimized, and the reference states may be
chosen on either output of a Stinespring isometry. These choices use
the same positive-decomposition argument as the cited construction.
\end{fact}

\begin{proof}
For a feasible tuple, write spectral decompositions
\begin{equation}
 X_{j,A}=\sum_a p_{ja}\psi_{ja,A},
 \qquad
 p_{ja}\ge0,
 \qquad
 \sum_{j,a}p_{ja}=1,
 \label{csdp:spectral-ensemble}
\end{equation}
Here $\psi_{ja,A}$ is a rank-one projector of trace one, and
$p_{ja}$ is the corresponding eigenvalue of $X_{j,A}$. Terms with
$p_{ja}=0$ may be omitted.
For pure inputs, the two reduced states of a Stinespring output have the
same nonzero eigenvalues.  Consequently,
\begin{align}
 \sum_{j,a}p_{ja}S(\mathcal{N}(\psi_{ja,A}))
 &=\sum_{j,a}p_{ja}S(\mathcal{M}(\psi_{ja,A}))\nonumber\\
 &\le\sum_{j,a}p_{ja}
 \operatorname{Tr}\!\left(
 \mathcal{M}(\psi_{ja,A})[-\log_2\tau_{j,Q}]\right)
 =\sum_j\operatorname{Tr}(H_{j,A}X_{j,A}).
 \label{csdp:spectral-bound}
\end{align}
The inequality is nonnegativity of relative entropy.  The ensemble in
\namedeqref{Eq.}{csdp:spectral-ensemble} has average input $\sum_jX_{j,A}$;
its Holevo information is therefore at least the objective in
\namedeqref{Eq.}{csdp:entropy-program}.  This proves the upper bound in
\namedeqref{Eq.}{csdp:entropy-program-error} and the claimed construction
of an ensemble.

Conversely, choose an optimal pure-state ensemble
$\{p_x,\psi_{x,A}\}_x$.  For each $x$, choose an index $j(x)$ with
$D(\mathcal{M}(\psi_{x,A})\Vert\tau_{j(x),Q})\le\delta$, and set
\begin{equation}
 X_{j,A}=\sum_{x:\,j(x)=j}p_x\psi_{x,A}.
 \label{csdp:grouping}
\end{equation}
The tuple is feasible and has the same input average as the optimal
ensemble. For each signal, cross entropy against the selected
reference exceeds its output entropy by
$D(\mathcal M(\psi_{x,A})\Vert\tau_{j(x),Q})$. The mean excess
is therefore at most $\delta$. Thus the objective of this tuple is
at least $\chi(\mathcal N)-\delta$, as required.
\end{proof}

The same proof applies if we impose a specified average
$\sum_jX_{j,A}=\rho_A$, or other linear constraints on that
average. It then approximates the corresponding constrained Holevo
quantity. An operational interpretation requires a coding theorem for
the chosen constraint; it does not follow from this approximation alone.

\subsection{Qubit reference grid}
\label{csdp:qubit-grid-section}

For a qubit reference system, Adesso--Fang give the following grid
construction \cite[Appendix~I.2]{AdessoFang2026}. We include the
proof because its two error terms also explain the extension to a
fixed higher dimension.
Let $\boldsymbol\sigma=(\sigma_x,\sigma_y,\sigma_z)$ be the Pauli
operators.  For $\boldsymbol x\in\mathbb R^3$, define
\begin{equation}
 a(\boldsymbol x)=\ln(2\cosh|\boldsymbol x|),
 \qquad
 \tau_{\boldsymbol x,Q}
 =\exp\!\left(\boldsymbol x\cdot\boldsymbol\sigma
                    -a(\boldsymbol x)\mathbb{1}_Q\right).
 \label{csdp:qubit-gibbs}
\end{equation}

\begin{fact}[Qubit Gibbs grid
{\cite[Appendix~I.2]{AdessoFang2026}}]
\label{csdp:qubit-grid-lemma}
Take a Cartesian grid in $[-R,R]^3$ that contains the endpoints in each
coordinate and has maximum coordinate spacing $h$.  Its Gibbs states
satisfy \namedeqref{Eq.}{csdp:grid-condition} with
\begin{equation}
 \delta_{R,h}
 =\frac{\ln(1+e^{-2R})+3h^2/8}{\ln2}.
 \label{csdp:qubit-grid-error}
\end{equation}
For $0<\delta\le1$, the choices
\begin{equation}
 R=\frac{1}{2}\ln\!\left(\frac{2}{\delta\ln2}\right),
 \qquad
 h=\sqrt{\frac{4\delta\ln2}{3}}
 \label{csdp:qubit-grid-choice}
\end{equation}
give $\delta_{R,h}\le\delta$ and a grid of size
$O(\delta^{-3/2}\log^3(1/\delta))$ as $\delta\downarrow0$.
\end{fact}

\begin{proof}
Write $\omega_Q=\frac{1}{2}(\mathbb{1}_Q+\boldsymbol r\cdot\boldsymbol\sigma)$,
where $|\boldsymbol r|\le1$.
Its cross entropy against $\tau_{\boldsymbol x,Q}$, measured in nats,
is $a(\boldsymbol x)-\boldsymbol r\cdot\boldsymbol x$.
The unrestricted minimizer is parallel to $\boldsymbol r$, with length
$\operatorname{arctanh}|\boldsymbol r|$; at a pure state the minimizing
length is approached as a limit.  Truncate this length at $R$, obtaining
$\boldsymbol x_R$ in the ball of radius $R$.

If $|\boldsymbol r|\le\tanh R$, truncation leaves the minimizing
point unchanged. Otherwise, the excess cross entropy is the binary
relative entropy between the distributions with larger probabilities
$(1+|\boldsymbol r|)/2$ and $(1+\tanh R)/2$.
Its derivative with respect to $|\boldsymbol r|$, in natural units,
is $\operatorname{arctanh}|\boldsymbol r|-R\ge0$.  The largest
excess is consequently attained at $|\boldsymbol r|=1$ and equals
$\ln(1+e^{-2R})$.

The radial and tangential eigenvalues of the Hessian of $a$ are
$\operatorname{sech}^2|\boldsymbol x|$ and
$\tanh|\boldsymbol x|/|\boldsymbol x|$, respectively, with their
continuous values at zero.  Both are at most one.
Round each coordinate of $\boldsymbol x_R$ randomly to the two adjacent
grid coordinates, choosing the probabilities to preserve its mean.  If
$\boldsymbol G$ is the rounded point, then
\begin{equation}
 \mathbb E\boldsymbol G=\boldsymbol x_R,
 \qquad
 \mathbb E|\boldsymbol G-\boldsymbol x_R|^2\le\frac{3h^2}{4}.
 \label{csdp:rounding-moment}
\end{equation}
The Hessian bound, followed by averaging, gives
\begin{equation}
 \mathbb E\!\left[a(\boldsymbol G)-\boldsymbol r\cdot\boldsymbol G\right]
 \le a(\boldsymbol x_R)-\boldsymbol r\cdot\boldsymbol x_R
       +\frac{3h^2}{8}.
 \label{csdp:rounding-entropy}
\end{equation}
Some grid point does at least as well as this average.  Adding the
truncation error and dividing by $\ln2$ proves
\namedeqref{Eq.}{csdp:qubit-grid-error}.  Nonnegativity follows from relative
entropy.  The choices in \namedeqref{Eq.}{csdp:qubit-grid-choice} bound each
of the two error terms by $\delta/2$.  At most
$(\lceil2R/h\rceil+1)^3$ grid points are required, giving the stated
asymptotic count.
\end{proof}

\subsection{Entropy approximation for singular states}
\label{csdp:entropy-approx-section}

For $0\le x\le1$ and $0\le t<1$, set
\begin{equation}
 h_t(x)=\frac{x(1-x)}{1-t+tx}.
 \label{csdp:rational-integrand}
\end{equation}
For each fixed $x$, the function $t\mapsto h_t(x)$ is increasing
and takes values in $[0,1]$. Direct integration gives the following
identity for $0<x<1$; both sides vanish at $x=0$ and $x=1$:
\begin{equation}
 -x\ln x=\int_0^1h_t(x)\,dt.
 \label{csdp:entropy-integral}
\end{equation}

\begin{lemma}[A uniform entropy approximation]
\label{csdp:entropy-approx-lemma}
For any state $\sigma_B$ and positive integer $J$,
\begin{equation}
 0\le S(\sigma_B)-S_J(\sigma_B)
 \le\frac{d_B}{J\ln2},
 \label{csdp:entropy-approx-error}
\end{equation}
where $S_J$ is defined in \namedeqref{Eq.}{csdp:entropy-main}.
\end{lemma}

\begin{proof}
For an increasing function with values in $[0,1]$, the difference between
its integral over $[0,1]$ and its left Riemann sum on $J$ equal intervals
lies in $[0,1/J]$.  Applying this to $h_t(x)$ proves
\begin{equation}
 0\le -x\ln x-\frac{1}{J}\sum_{\ell=0}^{J-1}h_{\ell/J}(x)
 \le\frac{1}{J}.
 \label{csdp:scalar-riemann-bound}
\end{equation}
For $x=0$, the integrand is identically zero for $t<1$; the same estimate
therefore holds without a limiting eigenvalue assumption.  Apply
\namedeqref{Eq.}{csdp:scalar-riemann-bound} to each eigenvalue of $\sigma_B$,
sum, and divide by $\ln2$.
\end{proof}

This elementary estimate applies without a lower bound on the
nonzero output eigenvalues. More accurate rational approximations
are available from the matrix-logarithm methods of Fawzi,
Saunderson, and Parrilo \cite{FawziSaundersonParrilo2019}.
They can also be combined with \namedref{Fact}{csdp:decomposition-lemma}.
The left Riemann sum is sufficient here because it gives a simple
uniform error bound, including at singular states.

\subsection{Semidefinite formulation}
\label{csdp:explicit-sdp-section}

Let $t_\ell=\ell/J$ and $a_\ell=1-t_\ell$ for $1\le\ell<J$.
The scalar identities
\begin{align}
 h_0(x)&=x-x^2,\nonumber\\
 h_t(x)&=-\frac{x}{t}+\frac{1}{t^2}
               -\frac{1-t}{t^2}(1-t+tx)^{-1},\qquad 0<t<1,
 \label{csdp:rational-division}
\end{align}
hold also by functional calculus for a density operator.
For Hermitian matrices $Y_{0,B},\ldots,Y_{J-1,B}$, define the affine
function
\begin{equation}
 F_J(\sigma_B,Y)
 =\frac{1}{J\ln2}\operatorname{Tr}\!\left(
 \sigma_B-Y_{0,B}
 +\sum_{\ell=1}^{J-1}
 \left(-\frac{\sigma_B}{t_\ell}
       +\frac{\mathbb{1}_B}{t_\ell^2}
       -\frac{a_\ell}{t_\ell^2}Y_{\ell,B}\right)
 \right).
 \label{csdp:affine-entropy}
\end{equation}
The semidefinite program is
\begin{align}
 \text{maximize}\quad&
 F_J(\sigma_B,Y)-\sum_{j=1}^g\operatorname{Tr}(H_{j,A}X_{j,A})
 \label{csdp:full-sdp}\\[-2pt]
 \text{subject to}\quad&
 X_{j,A}\succeq0\quad(1\le j\le g),\qquad
 \sum_j\operatorname{Tr}(X_{j,A})=1,\nonumber\\
 &\sigma_B=\mathcal{N}\!\left(\sum_jX_{j,A}\right),\nonumber\\
 &\begin{pmatrix}Y_{0,B}&\sigma_B\\
                   \sigma_B&\mathbb{1}_B\end{pmatrix}\succeq0,
 \qquad Y_{0,B}\preceq2\mathbb{1}_B,\nonumber\\
 &\begin{pmatrix}a_\ell\mathbb{1}_B+t_\ell\sigma_B&\mathbb{1}_B\\
                  \mathbb{1}_B&Y_{\ell,B}\end{pmatrix}\succeq0,
 \qquad Y_{\ell,B}\preceq(J+1)\mathbb{1}_B
 \quad(1\le\ell<J).\nonumber
\end{align}
For $J=1$, the last line and the corresponding sum are absent.

\begin{proposition}[Value, attainment, and certificates]
\label{csdp:sdp-proposition}
The optimum of \namedeqref{Eq.}{csdp:full-sdp} is
$P_{\mathcal{G},J}(\mathcal{N})$ in \namedeqref{Eq.}{csdp:main-program}.
It is attained, the primal has a strictly feasible point relative to its
affine equalities, and the standard SDP dual attains the same value.
Moreover,
\begin{equation}
 P_{\mathcal{G},J}(\mathcal{N})
 \le\chi(\mathcal{N})
 \le P_{\mathcal{G},J}(\mathcal{N})+\delta+\frac{d_B}{J\ln2}.
 \label{csdp:sdp-chi-bound}
\end{equation}
Every feasible primal tuple generates an ensemble whose Holevo information
is at least that tuple's objective value.
\end{proposition}

\begin{proof}
Because $a_\ell>0$, each matrix
$a_\ell\mathbb{1}_B+t_\ell\sigma_B$ is positive definite.
The Schur complement makes the block inequalities equivalent to
\begin{equation}
 Y_{0,B}\succeq\sigma_B^2,
 \qquad
 Y_{\ell,B}\succeq
 (a_\ell\mathbb{1}_B+t_\ell\sigma_B)^{-1}.
 \label{csdp:schur-bounds}
\end{equation}
In \namedeqref{Eq.}{csdp:affine-entropy}, the trace of each $Y$ variable
has a negative coefficient. Hence, at a fixed $\sigma_B$, the
objective is maximized by taking the smallest allowed $Y$ in each
Loewner inequality. These are the equality choices in
\namedeqref{Eq.}{csdp:schur-bounds}, and they give
$F_J(\sigma_B,Y)=S_J(\sigma_B)$.  These choices obey the stated upper bounds, because
$\sigma_B^2\preceq\mathbb{1}_B$ and
$(a_\ell\mathbb{1}_B+t_\ell\sigma_B)^{-1}\preceq J\mathbb{1}_B$.
Thus \namedeqref{Eq.}{csdp:full-sdp} has exactly the value in
\namedeqref{Eq.}{csdp:main-program}.

The total-trace condition bounds every positive $X_{j,A}$. The
channel equality then bounds $\sigma_B$, and the upper and lower
matrix bounds bound each $Y_{\ell,B}$. The feasible set is thus
closed, bounded, and nonempty, so the maximum is attained.
To establish strict feasibility relative to the affine equalities, set
$X_{j,A}=\mathbb{1}_A/(gd_A)$, form its output $\sigma_B$, and set
\begin{equation}
 Y_{0,B}=\sigma_B^2+\frac{1}{2}\mathbb{1}_B,
 \qquad
 Y_{\ell,B}=(a_\ell\mathbb{1}_B+t_\ell\sigma_B)^{-1}
                    +\frac{1}{2}\mathbb{1}_B.
 \label{csdp:slater-point}
\end{equation}
All positive-matrix and upper-bound inequalities are strict at
this point. This remains true when $\sigma_B$ is singular: the
Schur complements are $\frac{1}{2}\mathbb{1}_B$, and
$a_\ell\mathbb{1}_B+t_\ell\sigma_B$ is positive definite.
The primal Slater condition and finiteness of the optimum therefore
give zero duality gap and attainment of the standard SDP dual.

Finally, \namedref{Lemma}{csdp:entropy-approx-lemma} implies
\begin{equation}
 V_{\mathcal{G}}(\mathcal{N})-\frac{d_B}{J\ln2}
 \le P_{\mathcal{G},J}(\mathcal{N})
 \le V_{\mathcal{G}}(\mathcal{N}).
 \label{csdp:two-approx-composition}
\end{equation}
Combine this with \namedref{Fact}{csdp:decomposition-lemma} to obtain
\namedeqref{Eq.}{csdp:sdp-chi-bound}.
For any feasible tuple, even one whose $Y$ variables are not optimal,
$F_J(\sigma_B,Y)\le S_J(\sigma_B)\le S(\sigma_B)$.
\namedeqref{Equation}{csdp:spectral-bound} therefore shows that its spectral
ensemble attains at least its SDP objective.
\end{proof}

\namedref{Theorem}{csdp:theorem-main} follows from
\namedref{Proposition}{csdp:sdp-proposition}. For channels with output or
environment dimension at most two, the identity
$C(\mathcal N)=\chi(\mathcal N)$ follows from
Ref.~\cite[Theorem~5]{AdessoFang2026} and
Ref.~\cite[Theorem~1.3]{Goel2026}. Together with the qubit grid of
\namedref{Fact}{csdp:qubit-grid-lemma}, this identity turns our Holevo bounds
into the capacity certificates in \namedref{Corollary}{csdp:capacity-corollary}.
There are $g$ positive matrices
of order $d_A$ and $J$ block inequalities of order $2d_B$, together with
linear equalities and matrix upper bounds.  These counts concern the number and dimensions of the matrices
in an explicit description of the program. They do not by themselves
give a bound on numerical running time or bit complexity.

\subsection{Operator upper bounds}
\label{csdp:operator-section}

An alternative upper certificate keeps the average-output entropy
exact. The construction uses its variational expression as a minimum
cross entropy and is related to the information-radius description
of optimal ensembles \cite{SchumacherWestmoreland2001}.

\begin{proposition}[Finite operator certificate]
\label{csdp:operator-proposition}
The entropy program satisfies
\begin{equation}
 V_{\mathcal{G}}(\mathcal{N})
 =\inf_{\substack{\sigma_B\succ0\\\operatorname{Tr}(\sigma_B)=1}}
 \max_j\lambda_{\max}\!\left(
 \mathcal{N}^\dagger(-\log_2\sigma_B)-H_{j,A}\right).
 \label{csdp:operator-dual}
\end{equation}
In particular, a normalized full-rank $\sigma_B$ and real number $r$
obeying
\begin{equation}
 \mathcal{N}^\dagger(-\log_2\sigma_B)-H_{j,A}
 \preceq r\mathbb{1}_A\qquad(1\le j\le g)
 \label{csdp:operator-feasible}
\end{equation}
certify $\chi(\mathcal{N})\le r+\delta$.
\end{proposition}

\begin{proof}
Nonnegativity of relative entropy and approximation of singular states
by full-rank states give the Gibbs variational identity
\begin{equation}
 S(\omega_B)=
 \inf_{\substack{\sigma_B\succ0\\\operatorname{Tr}(\sigma_B)=1}}
 \operatorname{Tr}\!\left(\omega_B[-\log_2\sigma_B]\right).
 \label{csdp:gibbs-variational}
\end{equation}
Insert \namedeqref{Eq.}{csdp:gibbs-variational} into
\namedeqref{Eq.}{csdp:entropy-program}.  The resulting function is affine
in the tuple $X$ and convex and continuous in $\sigma_B$ on the
full-rank state space; convexity follows from operator convexity of
$-\log$. The $X$ domain is compact and convex, so Sion's
minimax theorem \cite{Sion1958} exchanges its maximum with the
infimum over $\sigma_B$.  For fixed $\sigma_B$, the resulting maximum
is
\begin{equation}
 \max_{\substack{X_{j,A}\succeq0\\\sum_j\operatorname{Tr}(X_{j,A})=1}}
 \sum_j\operatorname{Tr}\!\left(
 X_{j,A}\bigl(\mathcal{N}^\dagger(-\log_2\sigma_B)-H_{j,A}\bigr)
 \right)
 =\max_j\lambda_{\max}\!\left(
 \mathcal{N}^\dagger(-\log_2\sigma_B)-H_{j,A}\right).
 \label{csdp:eigenvalue-max}
\end{equation}
Indeed, the upper bound follows by bounding each expectation by its
largest eigenvalue; equality follows by putting all trace weight into a
top eigenvector of an index attaining the largest such eigenvalue.
This proves \namedeqref{Eq.}{csdp:operator-dual}.  Conditions
\eqref{csdp:operator-feasible} give $V_{\mathcal{G}}(\mathcal{N})\le r$,
and \namedref{Fact}{csdp:decomposition-lemma} supplies the remaining $\delta$.
\end{proof}

We write an infimum because the original output space may include
directions that no channel output occupies. A minimizing reference
state may then be singular on that larger space. One may either
restrict $B$ to the effective output support
$\operatorname{supp}(\mathcal N(\mathbb{1}_A))$ or retain the
infimum over full-rank states as written. No full-rank assumption
on an optimal input average is used.

\subsection{Reference grids in fixed dimension}
\label{csdp:fixed-k-section}

The positive-operator program and the entropy approximation do not
require a qubit system. Only the explicit grid construction above
used that assumption. We now construct a grid in any fixed finite
dimension.

\begin{proposition}[Reference grids in fixed dimension]
\label{csdp:fixed-k-proposition}
Suppose either $d_B\le k$ or $\mathcal{N}$ admits a complementary
channel with output dimension at most $k$, for a fixed integer $k\ge2$.
For every $0<\delta\le1$, a grid satisfying
\namedeqref{Eq.}{csdp:grid-condition} exists with
\begin{equation}
 g=O_k\!\left(
 \delta^{-(k^2-1)/2}\log^{k^2-1}(1/\delta)\right)
 \quad\text{as }\delta\downarrow0.
 \label{csdp:fixed-k-grid-count}
\end{equation}
\namedeqref{Equations}{csdp:full-sdp} and \eqref{csdp:sdp-chi-bound} then
give certified approximations to $\chi(\mathcal N)$ whose matrix
description size is polynomial in the channel dimensions and inverse
accuracy when $k$ is fixed. These are bounds on classical capacity
only when a separate theorem establishes $C(\mathcal N)=\chi(\mathcal N)$.
\end{proposition}

\begin{proof}
Padding $Q$ if necessary, take its dimension to be $k$.
Let $q=k^2-1$ and let $F_1,\ldots,F_q$ be a Hilbert--Schmidt
orthonormal basis of traceless Hermitian operators on $Q$.
For a traceless Hermitian $H$, define
$\tau_H=e^H/\operatorname{Tr}(e^H)$.
Given a state $\omega_Q$, regularize it to
\begin{equation}
 \omega_{\eta,Q}=(1-\eta)\omega_Q+\frac{\eta}{k}\mathbb{1}_Q,
 \qquad 0<\eta<1.
 \label{csdp:regularized-state}
\end{equation}
These states commute, and the scalar inequality for their eigenvalues
gives
\begin{equation}
 D(\omega_Q\Vert\omega_{\eta,Q})\le-\log_2(1-\eta).
 \label{csdp:regularization-error}
\end{equation}
The traceless logarithm
\begin{equation}
 H=\ln\omega_{\eta,Q}
       -\frac{\operatorname{Tr}(\ln\omega_{\eta,Q})}{k}\mathbb{1}_Q
 \label{csdp:centered-log}
\end{equation}
satisfies $\tau_H=\omega_{\eta,Q}$.  Orthogonal projection onto
traceless operators contracts the Hilbert--Schmidt norm, so
\begin{equation}
 \|H\|_2\le\|\ln\omega_{\eta,Q}\|_2
 \le\sqrt{k}\ln(k/\eta)=:R.
 \label{csdp:centered-log-bound}
\end{equation}
Its coordinates in the $F_a$ basis therefore lie in $[-R,R]^q$.

To control rounding of these coordinates, define
$a(H)=\ln\operatorname{Tr}(e^H)$ and
$\rho_Q=e^H/\operatorname{Tr}(e^H)$. The second directional
derivative of $a$ in a Hermitian direction $Z$ is
\begin{align}
 D^2a(H)[Z,Z]
 &=\int_0^1\operatorname{Tr}\!\left(
       \rho_Q^t Z\rho_Q^{1-t}Z\right)\,dt
       -\bigl(\operatorname{Tr}(\rho_QZ)\bigr)^2\nonumber\\
 &\le\operatorname{Tr}(\rho_QZ^2)\le\|Z\|_2^2.
 \label{csdp:partition-hessian}
\end{align}
For the first inequality, diagonalize $\rho_Q$ with eigenvalues $p_i$.
The coefficient of $|Z_{ij}|^2$ in the integral is
$\int_0^1p_i^t p_j^{1-t}\,dt\le(p_i+p_j)/2$ by the weighted
arithmetic--geometric mean inequality.  Summing and using $Z=Z^\dagger$
gives the displayed bound.  The bound holds for every Hermitian $H$ and does not depend on
the smallest eigenvalue of $\rho_Q$.

Use a Cartesian grid in $[-R,R]^q$ with maximum coordinate spacing
$h$ and both endpoints included in each coordinate. For every grid
operator $K$, include the density operator $\tau_K$ in the reference
set $\mathcal G$. Round each coordinate of $H$ randomly to its
two adjacent grid coordinates,
with probabilities preserving its mean, and denote the resulting grid
operator by $K$.  Orthonormality gives
$\mathbb E(K-H)=0$ and
$\mathbb E\|K-H\|_2^2\le qh^2/4$.
The second-order Taylor bound following from
\namedeqref{Eq.}{csdp:partition-hessian} therefore implies
\begin{equation}
 \mathbb E D(\omega_Q\Vert\tau_K)
 \le D(\omega_Q\Vert\tau_H)+\frac{qh^2}{8\ln2}.
 \label{csdp:gibbs-rounding}
\end{equation}
Here all linear terms in $K-H$ have zero expectation, including the
linear cross-entropy term $-\operatorname{Tr}(\omega_Q(K-H))$.
At least one grid operator gives a relative entropy no larger than
this expectation.  Combining
\namedeqref{Eqs.}{csdp:regularization-error} and \eqref{csdp:gibbs-rounding}
proves the uniform bound
\begin{equation}
 \min_{\tau_Q\in\mathcal{G}}D(\omega_Q\Vert\tau_Q)
 \le-\log_2(1-\eta)+\frac{qh^2}{8\ln2}.
 \label{csdp:fixed-k-grid-error}
\end{equation}
Choose $\eta=1-2^{-\delta/2}$ and
$h=\sqrt{4\delta\ln2/q}$.
The right side is at most $\delta$, and the grid has at most
$(\lceil2R/h\rceil+1)^q$ points.  For fixed $k$, this gives
\namedeqref{Eq.}{csdp:fixed-k-grid-count}. Applying the preceding
approximation bounds and semidefinite formulation completes the proof.
\end{proof}

The case $k=1$ is immediate and needs no grid approximation.  The
precision exponent in \namedeqref{Eq.}{csdp:fixed-k-grid-count} depends on
$k$.  Accordingly, a polynomial-size statement for each fixed $k$ is
not a fixed-parameter running-time guarantee in $k$ alone.

\subsection{Signal alphabet size}
\label{csdp:recovery-section}

The spectral construction yields at most $gd_A$ pure input signals.
A finite linear program can reduce their number while preserving
the average output. This is the standard supporting-face reduction
used for convex roofs. We give its fixed-output, retained-subset
form below to specify how an ensemble can be extracted from a
feasible SDP point. In particular, four signals suffice when the
output is a qubit.

\begin{fact}[Alphabet reduction by linear programming;
cf.~{\cite[Sec.~3.1, proof of Proposition~3.5]{Uhlmann2010}}]
\label{csdp:alphabet-proposition}
From any finite pure-input ensemble for $\mathcal{N}_{A\to B}$, one can
retain at most $d_B^2$ of its signals, with new probabilities, preserving
the average output and not decreasing the Holevo information.  For a
qubit output, at most four signals suffice.
\end{fact}

\begin{proof}
Let $\omega_{x,B}=\mathcal{N}(\psi_{x,A})$ and
$\bar\omega_B=\sum_xp_x\omega_{x,B}$.
Minimize the linear objective
$\sum_xq_xS(\omega_{x,B})$ under
$q_x\ge0$ and $\sum_xq_x\omega_{x,B}=\bar\omega_B$.
The trace of the operator equality already implies $\sum_xq_x=1$.
There are at most $d_B^2$ independent real equality constraints.
An extreme optimum of this finite linear program therefore has at most
$d_B^2$ positive coefficients: with more positive coefficients, a
nonzero real linear dependence among their output matrices gives a
feasible perturbation in both directions, contradicting extremality.
The new ensemble keeps $S(\bar\omega_B)$ unchanged and cannot increase
the average individual entropy.  Its Holevo information consequently
cannot decrease.
\end{proof}

This reduction preserves the average output, not necessarily the average
input.  If one also needs to preserve $s$ specified real linear input
costs, include those equalities in the linear program; the same argument
gives at most $d_B^2+s$ signals.  No full-rank hypothesis is involved.

\subsection{Numerical precision and program size}
\label{csdp:precision-section}

The preceding bounds separate the grid error from the error in
approximating the average entropy. A numerical implementation also
introduces errors in matrix coefficients and optimization. To turn
a computed value into a certificate, one must verify the stated
primal or dual inequalities, or bound any residual violations.
The following estimate accounts for errors in the cross-entropy
operators.

For example, suppose $H_{j,A}$ is replaced by a computed Hermitian
$\widetilde H_{j,A}$ satisfying
\begin{equation}
 \max_j\|\widetilde H_{j,A}-H_{j,A}\|_\infty\le\zeta.
 \label{csdp:coefficient-error}
\end{equation}
For every feasible tuple, positivity and the total-trace constraint give
\begin{equation}
 \left|\sum_j\operatorname{Tr}\!\left(
 [\widetilde H_{j,A}-H_{j,A}]X_{j,A}\right)\right|
 \le\zeta.
 \label{csdp:coefficient-objective-error}
\end{equation}
Thus certified feasible values $\widetilde p,\widetilde d_{\mathrm u}$ for this
perturbed objective imply
\begin{equation}
 \widetilde p-\zeta\le\chi(\mathcal{N})
 \le\widetilde d_{\mathrm u}+\zeta+\delta+\frac{d_B}{J\ln2}.
 \label{csdp:rounded-certificate}
\end{equation}
Uniform errors in other objective coefficients can be budgeted in the
same manner.  Errors in the channel map or in constraint feasibility
require their own bounds and are not absorbed automatically by
\namedeqref{Eq.}{csdp:coefficient-error}.

For a channel supplied by explicit matrices and fixed $\dim Q$,
the construction bounds the number and dimensions of the required
matrices by polynomials in the channel dimensions and inverse
accuracy. A bit-complexity theorem would additionally require an
encoding of the channel data, rational enclosures of transcendental
coefficients, and a certified optimization algorithm. We make only
the matrix-description-size claim here.
Finally, when $\dim Q>2$, the certificates control only
$\chi(\mathcal{N})$ unless a separate additivity theorem applies.  A
finite computation of that quantity does not bound the regularization
gap by itself.

\section{The capacity-optimal output average}
\label{sec:centers}

Fix a Stinespring isometry $V_{A\to BE}$ for the channel
$\mathcal N_{A\to B}$. We use the functions
$e_{\rm C}(\rho_A)=E_{\rm C}(V\rho_AV^\dagger)$ and
$K_{\mathcal N}(\rho_A)=S(\mathcal N(\rho_A))-e_{\rm C}(\rho_A)$,
where the entanglement cost is evaluated across $B:E$.
Schmitt's formula gives
$C(\mathcal N)=\max_{\rho_A}K_{\mathcal N}(\rho_A)$
\cite[Theorem~2.1]{Schmitt2026}. We combine this formula with
convexity of entanglement cost and the equality
$E_{\rm C}(\omega_{BE}^{\otimes n})=nE_{\rm C}(\omega_{BE})$.
The resulting statements concern the structure of optimizing states.
They do not provide a finite evaluation of $E_{\rm C}$ or of capacity.

We call the output of an input maximizing $K_{\mathcal N}$ a
\emph{capacity-optimal output average}. The theorem below shows
that this output state is unique, although the maximizing input need
not be unique. This state is defined by the entanglement-cost
variational formula. It may differ from the average output of a
one-use Holevo-optimal ensemble. Throughout this section, the
effective output space is $\operatorname{supp}(\mathcal N(\mathbb{1}_A))$;
it is the span of the supports of all channel outputs.

\begin{theorem}[Unique optimal output and a relative-entropy bound]
\label{center:budget}
There is a state $\sigma_{\infty,B}$ such that every input maximizing
$K_{\mathcal N}$ has output $\sigma_{\infty,B}$. For every input state
$\rho_A$,
\begin{equation}
 D(\mathcal N(\rho_A)\Vert\sigma_{\infty,B})
 \le C(\mathcal N)-K_{\mathcal N}(\rho_A).
 \label{center:one}
\end{equation}
The state $\sigma_{\infty,B}$ is faithful on the effective output
support. For every ensemble of inputs to $n$ uses, let $I_n$ be its output
Holevo information and let $\Omega_{B^n}$ be its average output. Then
\begin{equation}
 D(\Omega_{B^n}\Vert\sigma_{\infty,B}^{\otimes n})
 \le nC(\mathcal N)-I_n.
 \label{center:block}
\end{equation}
\end{theorem}

\begin{proof}
Choose a maximizer $\rho_{\infty,A}$, and write
$\sigma_{\infty,B}=\mathcal N(\rho_{\infty,A})$,
$\rho_{t,A}=(1-t)\rho_{\infty,A}+t\rho_A$, and
$\sigma_{t,B}=(1-t)\sigma_{\infty,B}+t\mathcal N(\rho_A)$.
Convexity of $e_{\rm C}$ and the entropy mixing identity give
\begin{align*}
 C(\mathcal N)\ge K_{\mathcal N}(\rho_{t,A})
 \ge{}&(1-t)C(\mathcal N)+tK_{\mathcal N}(\rho_A)\\
 &+(1-t)D(\sigma_{\infty,B}\Vert\sigma_{t,B})
       +tD(\mathcal N(\rho_A)\Vert\sigma_{t,B}).
\end{align*}
Take $0<t<1$, subtract $(1-t)C(\mathcal N)$, and divide by $t$.
After dropping the nonnegative term
$\frac{1-t}{t}D(\sigma_{\infty,B}\Vert\sigma_{t,B})$,
we obtain $D(\mathcal N(\rho_A)\Vert\sigma_{t,B})
\le C(\mathcal N)-K_{\mathcal N}(\rho_A)$.
Lower semicontinuity of relative entropy as $t\downarrow0$ gives
\namedeqref{Eq.}{center:one}. Its right side is finite. Hence every
channel output is supported on $\operatorname{supp}(\sigma_{\infty,B})$, so
$\sigma_{\infty,B}$ is faithful on the effective output space. If $\rho_A$ is
another maximizer, the right side is zero and
$\mathcal N(\rho_A)=\sigma_{\infty,B}$. This proves uniqueness.

Weak additivity of entanglement cost gives
$K_{\mathcal N^{\otimes n}}(\rho_{\infty,A}^{\otimes n})
=nK_{\mathcal N}(\rho_{\infty,A})=nC(\mathcal N)$.
The regularized definition of classical capacity implies
$C(\mathcal N^{\otimes n})=nC(\mathcal N)$. Thus
$\rho_{\infty,A}^{\otimes n}$ maximizes the cost functional of the
block channel, and its unique optimal output is
$\sigma_{\infty,B}^{\otimes n}$.

Now let $\rho_n$ be the average input of the given ensemble.
Refine any mixed signals into pure states. This preserves the average
input and can only decrease the mean output entropy. The resulting
pure Stinespring states form a decomposition of
$V^{\otimes n}\rho_n(V^\dagger)^{\otimes n}$. Its mean
entanglement entropy is at least the entanglement of formation of
that state, which in turn is at least its entanglement cost. Therefore
$I_n\le K_{\mathcal N^{\otimes n}}(\rho_n)$. Applying
\namedeqref{Eq.}{center:one} to the block channel proves
\namedeqref{Eq.}{center:block}.
\end{proof}

\begin{corollary}[A dual formula with a unique minimizer]
\label{center:dual}
With the minimization over states on the effective output space,
\begin{equation}
 C(\mathcal N)=\min_{\sigma_B}\max_{\rho_A}
 \{-\operatorname{Tr}(\mathcal N(\rho_A)\log_2\sigma_B)
                          -e_{\rm C}(\rho_A)\},
 \label{center:minimax}
\end{equation}
with unique minimizing state $\sigma_B=\sigma_{\infty,B}$. If a trial
state $\sigma_B$ is singular, cross entropy is interpreted as
$+\infty$ for outputs not supported on $\operatorname{supp}\sigma_B$.
\end{corollary}

\begin{proof}
At $\sigma_B=\sigma_{\infty,B}$, \namedeqref{Eq.}{center:one} bounds
the expression by $C(\mathcal N)$, and $\rho_{\infty,A}$ attains it.
For arbitrary $\sigma_B$, evaluation at $\rho_{\infty,A}$ gives
$C(\mathcal N)+D(\sigma_{\infty,B}\Vert\sigma_B)$.
This proves the value, attainment, and uniqueness directly.
\end{proof}

\begin{corollary}[Comparison with the one-use optimal output]
\label{center:motion}
Let $\rho_{\ast,A}$ be a one-use Holevo-optimal input average and
$\sigma_{\ast,B}=\mathcal N(\rho_{\ast,A})$. Set
$\delta=E_{\rm F}(V\rho_{\ast,A}V^\dagger)-E_{\rm C}(V\rho_{\ast,A}V^\dagger)$,
and $\Delta=C(\mathcal N)-\chi(\mathcal N)$. Then
\[
 D(\sigma_{\ast,B}\Vert\sigma_{\infty,B})\le\Delta-\delta,
 \qquad
 \|\sigma_{\ast,B}-\sigma_{\infty,B}\|_1
 \le\sqrt{2\ln2\,(\Delta-\delta)}.
\]
If $\mathcal N$ is injective on Hermitian operators,
$\sigma_{\ast,B}=\sigma_{\infty,B}$ holds exactly when $\Delta=\delta$.
\end{corollary}

\begin{proof}
The constrained Holevo identity \cite{MSW2004} gives
$K_{\mathcal N}(\rho_{\ast,A})=\chi(\mathcal N)+\delta$.
\namedeqref{Equation}{center:one} gives the relative-entropy bound, and
Pinsker's inequality gives the trace-norm bound. If $\Delta=\delta$,
then $K_{\mathcal N}(\rho_{\ast,A})=C(\mathcal N)$, so its output is
$\sigma_{\infty,B}$. Conversely, suppose the channel is injective and the
outputs coincide. An input maximizing $K_{\mathcal N}$ also has
output $\sigma_{\infty,B}$; injectivity forces that input to equal $\rho_{\ast,A}$.
Thus $K_{\mathcal N}(\rho_{\ast,A})=C(\mathcal N)$ and $\Delta=\delta$.
\end{proof}

\subsection{Local limits of ensemble averages}
\label{local:section}

The Holevo-optimal output average of a tensor-product channel need
not be the product of the one-use optimal averages
\cite{ChakrabortyEtAl2026Barycenter}. Aytekin \emph{et al.}\ compare
the output average of a good code with the Holevo-optimal output
average of the same block channel \cite{AytekinEtAl2026}.
\namedeqref{Equation}{center:block} uses the fixed product state
$\sigma_{\infty,B}^{\otimes n}$ as its reference, for any channel.
The following local bounds combine that inequality with the quantum
Shearer inequality \cite[Lemma~6.1]{MullerHermesFrancaWolf2016}.

\begin{theorem}[Local limits of capacity-achieving averages]
\label{local:theorem}
For an $n$-use ensemble with Holevo information $I_n$ and
average output $\Omega_{B^n}^{(n)}$, set
$d_n=nC(\mathcal N)-I_n$ and use the state $\sigma_{\infty,B}$ from \namedref{Theorem}{center:budget}.
For $1\le r\le n$, choose an $r$-element subset
$T\subseteq\{1,\ldots,n\}$ uniformly,
and identify its output registers with $B^r$ in increasing order.
Then
\begin{align}
 \mathbb E_TD(\Omega_{B_T}^{(n)}\Vert\sigma_{\infty,B}^{\otimes r})
 &\le\frac{rd_n}{n},
 \label{local:sample-relative}\\
 \mathbb E_T\|\Omega_{B_T}^{(n)}-\sigma_{\infty,B}^{\otimes r}\|_1^2
 &\le\frac{2\ln2\,rd_n}{n}.
 \label{local:sample-square}
\end{align}
Consequently, for every $\varepsilon>0$,
\begin{equation}
 \Pr_T\{\|\Omega_{B_T}^{(n)}-\sigma_{\infty,B}^{\otimes r}\|_1
                         >\varepsilon\}
 \le\frac{2\ln2\,rd_n}{n\varepsilon^2}.
 \label{local:sample-probability}
\end{equation}
If $\overline\Omega_{B^r}^{(n)}$ is the first $r$-system marginal
after permutation averaging the full state, then
\begin{align}
 D(\overline\Omega_{B^r}^{(n)}\Vert\sigma_{\infty,B}^{\otimes r})
 &\le\frac{rd_n}{n},
 \label{local:relative}\\
 \|\overline\Omega_{B^r}^{(n)}-\sigma_{\infty,B}^{\otimes r}\|_1
 &\le\sqrt{\frac{2\ln2\,rd_n}{n}}.
 \label{local:trace}
\end{align}
If $I_n/n\to C(\mathcal N)$ and $r$ is fixed, the sampled
marginal converges to $\sigma_{\infty,B}^{\otimes r}$ in trace norm in
probability over $T$. The permutation-averaged marginal converges
in trace norm as well. The conclusions also hold for a growing
number $r=r_n$ of sampled positions when $r_nd_n/n\to0$.
For Holevo-optimal block ensembles, the average output is unique
and permutation invariant. In that case the same bounds hold for
every choice of $r$ positions, without sampling.
\end{theorem}

\begin{proof}
The center theorem gives
\begin{equation}
 D(\Omega_{B^n}^{(n)}\Vert\sigma_{\infty,B}^{\otimes n})\le d_n.
 \label{local:global-budget}
\end{equation}
For any state $\Omega_{B^n}$, expand $S(B_T)_\Omega$ by the
chain rule in increasing order of the indices in $T$. Strong
subadditivity allows us to add the missing earlier systems to each
conditioning register, which can only decrease conditional entropy. Thus
\[
 S(B_T)_\Omega
 \ge\sum_{i\in T}S(B_i|B_1\cdots B_{i-1})_\Omega.
\]
Every site is included with probability $r/n$, so averaging yields
the uniform-subset quantum Shearer bound
\begin{equation}
 \mathbb E_TS(\Omega_{B_T})\ge\frac rnS(\Omega_{B^n}).
 \label{local:shearer}
\end{equation}
The equal inclusion probability $r/n$ is essential here: it gives
an equality when we average the right side, even though quantum
conditional entropies can be negative. The cross entropy against the
product reference is a sum of one-site terms and therefore satisfies
\[
 \mathbb E_T[-\operatorname{Tr}(\Omega_{B_T}
                          \log_2\sigma_{\infty,B}^{\otimes r})]
 =\frac rn[-\operatorname{Tr}(\Omega_{B^n}
                          \log_2\sigma_{\infty,B}^{\otimes n})].
\]
Subtract \namedeqref{Eq.}{local:shearer} and use
\namedeqref{Eq.}{local:global-budget}. This proves
\namedeqref{Eq.}{local:sample-relative}. Applying Pinsker's inequality
to each sampled marginal gives \namedeqref{Eq.}{local:sample-square};
Markov's inequality gives \namedeqref{Eq.}{local:sample-probability}.
Permutation averaging also averages over the order of the selected
registers. Since the reference is invariant under these permutations,
convexity of relative entropy proves \namedeqref{Eq.}{local:relative}.
A second application of Pinsker proves \namedeqref{Eq.}{local:trace}.

Finally, combine two optimal ensembles with positive mixing weights.
The Holevo information of the combined ensemble equals the optimal
value plus the Holevo information of the two average output states.
The latter term must vanish, because no ensemble can exceed the
optimum. Strict concavity of entropy then forces the two averages
to coincide. This is the usual uniqueness argument for the
Holevo-optimal output average \cite{SchumacherWestmoreland2001}.
Permuting the uses preserves the optimum, so uniqueness makes the
average permutation invariant. Its deficit is
$d_n=nC(\mathcal N)-\chi(\mathcal N^{\otimes n})=o(n)$.
\end{proof}

\begin{corollary}[Code averages and total correlation]
\label{local:codes}
For a uniform $M_n$-message code with average error $\epsilon_n$,
\begin{equation}
 D(\Omega_{B^n}^{(n)}\Vert\sigma_{\infty,B}^{\otimes n})
 \le nC(\mathcal N)-(1-\epsilon_n)\log_2M_n+h_2(\epsilon_n).
 \label{local:code-budget}
\end{equation}
In particular, if $\epsilon_n\to0$ and
$n^{-1}\log_2M_n\to C(\mathcal N)$, the bounds of
\namedref{Theorem}{local:theorem} imply the stated local limits.
More generally, every sequence of ensembles with
$I_n/n\to C(\mathcal N)$ obeys
\begin{equation}
 \sum_iS(\Omega_{B_i}^{(n)})-S(\Omega_{B^n}^{(n)})
 +\sum_iD(\Omega_{B_i}^{(n)}\Vert\sigma_{\infty,B})
 \le nC(\mathcal N)-I_n=o(n).
 \label{local:correlation}
\end{equation}
\end{corollary}

\begin{proof}
The code's Holevo information is at least
$(1-\epsilon_n)\log_2M_n-h_2(\epsilon_n)$ by Fano and the Holevo
bound. Apply \namedeqref{Eq.}{center:block}. The identity
\[
 D(\Omega_{B^n}\Vert\sigma_{\infty,B}^{\otimes n})
 =\sum_iS(\Omega_{B_i})-S(\Omega_{B^n})
       +\sum_iD(\Omega_{B_i}\Vert\sigma_{\infty,B})
\]
proves \namedeqref{Eq.}{local:correlation}.
\end{proof}

These are statements about ensemble averages. They do not constrain
the entanglement of each individual signal. They also explain why
sampling cannot be omitted for arbitrary near-capacity codes.
Consider a noiseless qubit channel and the uniform code consisting
of all binary strings whose first bit is zero. Its Holevo deficit is
one bit, but its first output marginal remains pure. A random
$r$-subset contains that position with probability $r/n$, and this
example saturates \namedeqref{Eq.}{local:sample-relative}.

Local convergence also does not imply convergence of the full output
average in trace norm. For the uniform even-parity binary code, the
deficit is one bit and every proper marginal is maximally mixed.
Nevertheless, the trace-norm distance of the full average from the
maximally mixed product state is exactly one for every blocklength.

\begin{corollary}[Entropy and entanglement rates]
\label{local:entropy-rates}
If $I_n/n\to C(\mathcal N)$, then
\begin{align}
 \frac1nS(\Omega_{B^n}^{(n)})&\longrightarrow S(\sigma_{\infty,B}),
 \label{local:output-entropy-rate}\\
 \frac1n\sum_xp_x^{(n)}S(\mathcal N^{\otimes n}
                                  (\rho_x^{(n)}))
 &\longrightarrow S(\sigma_{\infty,B})-C(\mathcal N).
 \label{local:signal-entropy-rate}
\end{align}
For any input $\rho_{\infty,A}$ maximizing $K_{\mathcal N}$,
the second limit equals $E_{\rm C}(V\rho_{\infty,A}V^\dagger)$.
When all signals are pure, each Stinespring output is pure on
$B^nE^n$. In that case the same limit is the mean entanglement
entropy between receiver and environment, divided by the number
of channel uses.
\end{corollary}

\begin{proof}
For $r=1$, the permutation-averaged marginal is
$\overline\Omega_B^{(n)}=\frac1n\sum_i\Omega_{B_i}^{(n)}$,
with each output copy identified with $B$.
The one-site bound gives
$D(\overline\Omega_B^{(n)}\Vert\sigma_{\infty,B})\le d_n/n$.
On the effective support let $\ell=\|\log_2\sigma_{\infty,B}\|_\infty$.
Write the relative entropy in \namedeqref{Eq.}{local:global-budget} as
$-S(\Omega_{B^n}^{(n)})-n\operatorname{Tr}(\overline\Omega_B^{(n)}\log_2\sigma_{\infty,B})$.
The difference between its cross-entropy term per use and
$S(\sigma_{\infty,B})$ is at most
$\ell\|\overline\Omega_B^{(n)}-\sigma_{\infty,B}\|_1$. Pinsker's inequality
therefore gives
\begin{equation}
 \left|\frac1nS(\Omega_{B^n}^{(n)})-S(\sigma_{\infty,B})\right|
 \le\ell\sqrt{\frac{2\ln2\,d_n}{n}}+\frac{d_n}{n}.
 \label{local:entropy-rate-bound}
\end{equation}
This proves the first limit; subtract $I_n/n$ for the second.
The cost identity follows from the variational formula at
$\rho_\infty$. Pure Stinespring outputs have entanglement entropy
equal to their receiver entropy.
\end{proof}

\subsection{Conditions for exact finite attainment}
\label{fbr:criteria}

The direct-sum construction proves nonattainment for a particular
family. For a general channel, exact attainment at a prescribed
blocklength is characterized by the two conditions below. In the following
definition, $\log_2\sigma_{\infty,B}$ is evaluated on the effective output support
$\operatorname{supp}\mathcal N(\mathbb{1}_A)$ and extended by zero
on its orthogonal complement. Define
\[
 H_{C,A}=-\mathcal N^\dagger(\log_2\sigma_{\infty,B})
                  -C(\mathcal N)\mathbb{1}_A,
 \qquad H_{C,A^k}=\sum_{i=1}^kH_{C,A_i},
\]
where identities on the other factors are implicit, and put
$f_k(\tau)=E_{\rm F}(V^{\otimes k}\tau V^{\dagger\otimes k})$.

\begin{proposition}[Decomposition of the finite-block deficit]
\label{fbr:center}
For every input average $\tau_{A^k}$ on $k$ uses,
\begin{align}
 kC(\mathcal N)-\chi_{\mathcal N^{\otimes k}}(\tau)
 ={}&D(\mathcal N^{\otimes k}(\tau)\Vert\sigma_{\infty,B}^{\otimes k})
       +f_k(\tau)-\operatorname{Tr}(H_{C,A^k}\tau).
 \label{fbr:two-deficits}
\end{align}
The relative entropy and the difference
$f_k(\tau)-\operatorname{Tr}(H_{C,A^k}\tau)$ are both nonnegative. Hence
$\chi(\mathcal N^{\otimes k})=kC(\mathcal N)$ if and only if
some $\tau$ obeys
\begin{equation}
 \mathcal N^{\otimes k}(\tau)=\sigma_{\infty,B}^{\otimes k},\qquad
 f_k(\tau)=\operatorname{Tr}(H_{C,A^k}\tau).
 \label{fbr:exact-conditions}
\end{equation}
\end{proposition}

\begin{proof}
Apply \namedeqref{Eq.}{center:one} to the block channel, whose
capacity-optimal output average is $\sigma_{\infty,B}^{\otimes k}$.
Expanding the relative entropy cancels the output entropy and gives
$E_{\rm C}(V^{\otimes k}\tau V^{\dagger\otimes k})
\ge\operatorname{Tr}(H_{C,A^k}\tau)$.
Since formation dominates cost, the second deficit is nonnegative.
Expanding relative entropy and using the constrained identity
$\chi_{\mathcal N^{\otimes k}}(\tau)
=S(\mathcal N^{\otimes k}(\tau))-f_k(\tau)$
\cite{MSW2004} proves \namedeqref{Eq.}{fbr:two-deficits}.
Compactness gives an attaining average input for the finite-block
Holevo optimization, so the stated equivalence follows.
\end{proof}

\begin{corollary}[Exact finite attainment for injective channels]
\label{fbr:injective}
Suppose $\mathcal N$ is injective on Hermitian operators:
$\mathcal N(X_A)=0$ and $X_A=X_A^\dagger$ imply $X_A=0$.
Then the input $\rho_\infty$ maximizing $K_{\mathcal N}$ is unique.
For $\omega_\infty=V\rho_\infty V^\dagger$,
\begin{equation}
 \chi(\mathcal N^{\otimes k})=kC(\mathcal N)
 \quad\Longleftrightarrow\quad
 E_{\rm F}(\omega_\infty^{\otimes k})
       =kE_{\rm C}(\omega_\infty).
 \label{fbr:injective-equivalence}
\end{equation}
No full-rank assumption on $\rho_\infty$ is needed.
\end{corollary}

\begin{proof}
Output uniqueness and injectivity give input uniqueness.
Injectivity on Hermitian operators implies injectivity on all
operators by separating Hermitian and anti-Hermitian parts.
Tensor powers of an injective finite-dimensional linear map are
injective. Since both $\tau$ and $\rho_\infty^{\otimes k}$
then have output $\sigma_{\infty,B}^{\otimes k}$, the first condition in
\namedeqref{Eq.}{fbr:exact-conditions} forces
$\tau=\rho_\infty^{\otimes k}$.
The variational formula gives
$\operatorname{Tr}(H_{C,A}\rho_\infty)
=S(\sigma_{\infty,B})-C(\mathcal N)=E_{\rm C}(\omega_\infty)$.
Consequently,
$\operatorname{Tr}(H_{C,A^k}\rho_\infty^{\otimes k})
=kE_{\rm C}(\omega_\infty)$. Substituting this identity into
the second condition in \namedeqref{Eq.}{fbr:exact-conditions} proves
the equivalence.
\end{proof}

The state $\rho_\infty$ maximizes $K_{\mathcal N}$ and may
differ from every one-use Holevo-optimal input average. Injectivity
is needed to infer a product input from the product output
condition. These criteria allow one to test exact attainment when
the relevant formation equality can be determined. They neither
construct nor exclude a channel whose capacity is first attained
at exactly two or three uses.

\end{document}